\pdfoutput=1
\newif\ifanonymized
\anonymizedfalse
\newif\ifsubmit
\submittrue

\documentclass[manuscript,nonacm]{acmart}

\usepackage{fancyhdr}

\usepackage{url}

\usepackage{color}

\usepackage[mmddyyyy,hhmmss]{datetime}

\usepackage{xspace}

\usepackage{graphicx}
\DeclareGraphicsExtensions{.pdf,.png,.eps,.ps,.jpg}

\usepackage{tabularx}
\usepackage{xltabular}

\usepackage{needspace}

\newcommand{\seclabel}[1]{\label{sec:#1}}

\usepackage{xspace}
\usepackage{xcolor}

\definecolor{bluebg}{HTML}{DFEDF5}
\definecolor{redbg}{HTML}{FBE7D9}
\definecolor{greenbg}{HTML}{E3F0E3}
\definecolor{purplebg}{HTML}{EBE6F4}
\definecolor{yellowbg}{HTML}{F6EED6}
\definecolor{graybg}{HTML}{E8E8E8}

\newcommand{\agent}[1]{\textsf{#1}}

\usepackage{colortbl}
\definecolor{unitsbase}{HTML}{5B3E9E}

\definecolor{tealbg}{HTML}{DDF0EE}
\definecolor{pinkbg}{HTML}{F8E1EC}
\usepackage{listings}
\lstdefinestyle{prompt}{basicstyle=\ttfamily\scriptsize, breaklines=true,
  breakatwhitespace=true, columns=fullflexible, keepspaces=true,
  frame=single, framerule=0.3pt, xleftmargin=2pt, xrightmargin=2pt}

\usepackage{soul}

\DeclareRobustCommand{\circled}[1]{\raisebox{0.15ex}{\scalebox{1.2}{\textcircled{\raisebox{-0.05ex}{\scalebox{0.72}{\small #1}}}}}}

\newcommand{\sysname}{StressTalk\xspace}

\begin{document}

\title[StressTalk: Designing and Evaluating a Sensing-Guided Conversational System for Understanding Daily Stress]{\sysname: Designing and Evaluating a Sensing-Guided Conversational System for Understanding Daily Stress}
\date{}

\author{Shihan Fu}
\email{fu.shiha@northeastern.edu}
\affiliation{%
  \institution{Northeastern University}
  \city{Boston}
  \state{Massachusetts}
  \country{United States}}
\author{Ha Le}
\email{le.ha1@northeastern.edu}
\affiliation{%
  \institution{Northeastern University}
  \city{Boston}
  \state{Massachusetts}
  \country{United States}}
\author{Akshat Choube}
\email{choube.a@northeastern.edu}
\affiliation{%
  \institution{Northeastern University}
  \city{Boston}
  \state{Massachusetts}
  \country{United States}}
\author{Srinidhi Rajaraman}
\email{rajaraman.sr@northeastern.edu}
\affiliation{%
  \institution{Northeastern University}
  \city{Boston}
  \state{Massachusetts}
  \country{United States}}
\author{Jiachen Li}
\email{li.jiachen4@northeastern.edu}
\affiliation{%
  \institution{Northeastern University}
  \city{Boston}
  \state{Massachusetts}
  \country{United States}}
\author{Jixin Li}
\email{li.jix@northeastern.edu}
\affiliation{%
  \institution{Northeastern University}
  \city{Boston}
  \state{Massachusetts}
  \country{United States}}
\author{Vedant Das Swain}
\email{v.das.swain@nyu.edu}
\affiliation{%
  \institution{Tandon School of Engineering, New York University}
  \city{New York}
  \state{New York}
  \country{United States}}
\author{Varun Mishra}
\email{v.mishra@northeastern.edu}
\affiliation{%
  \institution{Northeastern University}
  \city{Boston}
  \state{Massachusetts}
  \country{United States}}

\begin{abstract}
Wearable devices can detect potential stress episodes from physiological signals, but understanding subjective stress requires people's accounts of what happened and how they felt.
We present StressTalk, a system combining passive sensing, multi-agent sensemaking, and conversational check-ins to understand people's daily stress experiences.
A start-of-day prospective check-in captures users' plans and expectations; an end-of-day
retrospective check-in uses inferred context to revisit sensor-detected potential stress episodes and even periods without any detected episodes.
In a six-week within-subjects deployment with 21 participants, we found that StressTalk captured similar kinds of activities and stressors as time-contingent ecological momentary assessment (EMA), but, with StressTalk, participants more often described appraisals, changing feelings, and coping responses.
We also found that participants reported stress or uncertainty even during physiologically quiet periods, when the watch recorded data but the system detected no episode, highlighting the limits of sensing alone for understanding subjective stress.
Although StressTalk required more time and imposed a higher workload, 15 of 21 participants preferred it for long-term reporting.
Six domain experts valued participants' explanations but emphasized the need to scrutinize inferred context.
Our findings highlight the role of ongoing human input in interpreting ambiguous sensing data while balancing reporting detail and effort.
\end{abstract}



\begin{teaserfigure}
  \includegraphics[width=\textwidth]{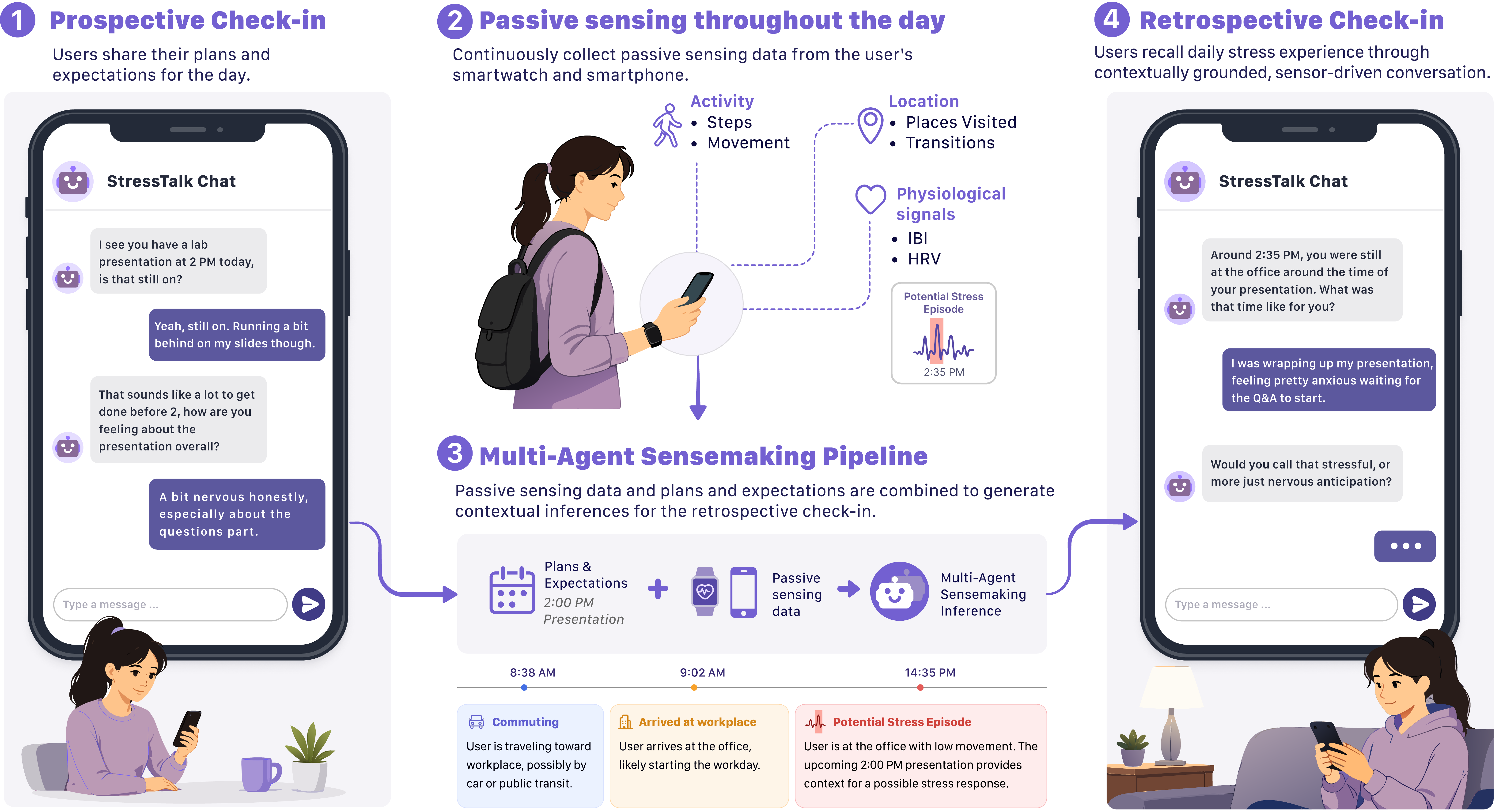}
  \caption{Example of a day using \sysname.
  \circled{1}~A prospective check-in captures the user's plans and
  expectations.
  \circled{2}~Passive sensing identifies potential stress episodes.
  \circled{3}~The multi-agent sensemaking pipeline infers daily activities
  and the context of each episode.
  \circled{4}~A retrospective check-in uses these inferences as recall cues,
  asking about selected episodes so that the user can describe their
  stress experiences in their own words.}
  \Description{Four-step overview of StressTalk across a day: a morning
  prospective check-in with the conversational agent, passive sensing from a
  smartwatch and smartphone during the day, a multi-agent pipeline that
  infers daily activities and the context of potential stress episodes, and
  an evening retrospective check-in that uses these inferences to help the
  user describe their stress experiences.}
  \label{fig:teaser}
\end{teaserfigure}
\maketitle

\section{Introduction}
\seclabel{introduction}

Mobile and wearable devices allow researchers to continuously collect
physiological, behavioral, and contextual data through passive sensing to
understand people's stress in everyday life~\cite{hovsepian_cstress_2015}.
Stress, however, is not a single physiological state that sensors can
directly measure.
It depends on how a person appraises a situation and the resources
available to cope with it~\cite{lazarus1984stress}, so the same event can
be experienced differently across individuals or by the same person at
different times.
Wearables measure signals such as heart rate variability and electrodermal
activity, which reflect autonomic nervous system activity and may indicate
physiological responses to
stress~\cite{gjoreski_continuous_2016, schmidt_introducing_2018, sano_stress_2013, mishra_evaluating_2020, mishra:continuous-stress}.
Interpreting these signals is further complicated by confounding factors
in daily life.
Exercise, caffeine consumption, and emotional states such as excitement
can produce physiological responses similar to those associated with
stress~\cite{dunn_building_2025, wright_cardiovascular_2003, siegel_emotion_2018}. Conversely, a person may also experience stress without a detectable physiological
response~\cite{weber_physiological_2022}.
Behavioral and contextual data, such as activity and location, can help
address some of these confounding factors~\cite{mishra_investigating_2018}, but
cannot reliably establish whether a person felt stressed or why.
Understanding people's stress thus requires combining passive
sensing with their subjective accounts of what happened and how they
felt.

Researchers commonly collect these accounts through ecological momentary assessment (EMA) by prompting individuals several times a day to report their
in-the-moment experiences~\cite{shiffman_ecological_2008, yang_methodological_2019, choi_utilizing_2024, mengelkoch_using_2023}.
In mobile and wearable stress research, these self-reports also provide
labels for training and evaluating stress-detection
models~\cite{dai_comparing_2021, king_machine_2025}.
Understanding subjective stress, however, requires more than labels
indicating whether or how much a person is stressed: it also requires
accounts of what made an experience stressful and how the person felt and
responded~\cite{lazarus1984stress}.
Brief EMA surveys help limit interruptions~\cite{intille_ema_2016} but
typically ask people only to rate their stress and identify potential
stressors, providing limited opportunities to elaborate on their
appraisals, changing feelings, or coping
responses~\cite{ponnada_intensive_2022, doherty_design_2020}.
Time-contingent prompts, delivered at fixed or random times, also may not
coincide with stressful moments, leaving some of the experiences
researchers seek to understand unreported.

To capture these moments, researchers have used passive sensing to decide when to deliver EMA prompts.
Sensor-triggered EMA, such as MOODS~\cite{neupane_momentary_2024},
prompts people when a potential stress episode is detected from
physiological signals, rather than at fixed or random times.
This approach faces two challenges: first, these prompts may arrive when people are stressed and least able to
respond~\cite{murray_prompt-level_2023, tate_momentary_2024}, risking
missed responses at the moments the system aims to capture; second, stress experiences that do not produce a detectable physiological response may go unreported, because no episode is detected to trigger a prompt.
These challenges motivate approaches that consider both which experiences
to revisit and how to elicit people's accounts of those experiences.

Retrospective self-report, often collected at the end of the day,
offers an opportunity to revisit specific experiences and elaborate on
what made them stressful.
Passive sensing can provide recall cues for these accounts, while
follow-up questions can explore how people appraised and responded to the
experiences they recall.
Existing retrospective approaches, however, have their own limitations.
Semi-structured interviews, such as the Daily Inventory of Stressful
Events (DISE)~\cite{almeida_daily_2002}, collect detailed accounts of
daily stressors but require trained interviewers, making them difficult to
administer frequently at scale.
End-of-day surveys~\cite{preston_end--day_2018} are easier to administer
but often ask broad questions about the day, making it difficult to recall
specific experiences.
Prior work such as ReVibe~\cite{rabbi_revibe_2019} has shown that
sensor-derived context can help people recall earlier
moments~\cite{rahman_towards_2014, le_context-assisted_2025}, but uses
predefined questions to collect their responses.
More recently, systems such as MindScape~\cite{nepal_mindscape_2024,
nepal_contextual_2024} have combined passive sensing with large language
models (LLMs) to generate personalized journaling prompts that support
reflection and well-being, rather than to collect stress self-reports
about specific moments of the day.
There is thus a need to explore how passive sensing, inferred context, and
LLM-based conversations can be combined to collect detailed accounts of
daily stress, including experiences that physiological stress detection
may not identify.

To this end, we present \sysname, a continuous human-in-the-loop system that combines passive
sensing with LLM-based conversational check-ins to collect daily stress
self-reports (Figure~\ref{fig:teaser}).
Each morning, in a prospective check-in, an LLM-based conversational agent
(CA) asks users about their plans and expectations for the day, eliciting
information about anticipated activities and emotions that sensing alone cannot capture
(Figure~\ref{fig:teaser},\circled{1}).
Throughout the day, \sysname collects passive sensing data from users'
smartwatches and smartphones, including physiological signals, physical
activity, and location, and detects potential stress episodes from these signals (Figure~\ref{fig:teaser},\circled{2}).
A multi-agent sensemaking pipeline~\cite{choube_gloss_2025} combines these data with past stress self-reports and users' plans and expectations to infer daily activities and the context surrounding these episodes (Figure~\ref{fig:teaser},\circled{3}).
In the evening, through a retrospective check-in, the CA uses these inferences as recall cues (Figure~\ref{fig:teaser},\circled{4}) to ask about selected episodes and periods without detected episodes.
We refer to such periods in which the watch recorded data but the system
detected no potential stress episode as \textit{physiologically quiet
periods}.
Rather than treating detected episodes or the inferred context as
definitive descriptions of users' experiences, the CA asks users what happened,
whether they felt stressed, and how they responded.
Their accounts then provide additional information to guide subsequent
inferences and check-ins.

We conducted two studies to evaluate \sysname as a sensing-guided approach
to understanding people's daily stress experiences.
Study~1 was a six-week within-subjects deployment with 21 participants,
who used \sysname and conventional time-contingent EMA (hereafter, EMA)
for three weeks each in counterbalanced order.
We chose time-contingent EMA because it is widely used in stress and broader behavioral/mental health
self-reporting research~\cite{yang_methodological_2019, choi_utilizing_2024,
mengelkoch_using_2023}, while sensor-triggered EMA protocols vary in how
and when they prompt participants.
We examined the stress experiences participants reported, how they engaged
with each approach, and their perceptions of the reporting process.
In Study~2, we interviewed six domain experts to understand how they
interpreted the stress self-reports alongside passive sensing data and
inferred context.
Specifically, we asked:
\begin{itemize}
    \item RQ1: What stress experiences do participants report through \sysname's
    sensing-guided conversations,
    and how do these stress self-reports differ in content and detail from EMA self-reports?

    \item RQ2: How do participants engage with and perceive \sysname
    and EMA for daily stress self-reporting?

    \item RQ3: How do participants experience conversational check-ins,
    and what expectations do they have for these check-ins?

    \item RQ4: How do domain experts assess the richness and
    usefulness of \sysname and EMA self-reports for understanding
    daily stress experiences?
\end{itemize}

Our findings show that sensing-guided conversations
about both detected potential stress episodes and
periods without detected episodes provided opportunities to
collect stress self-reports.
In the \sysname condition, 50.8\% of stressful events (those in which
participants reported stress or were unsure) came from conversations
about detected potential stress episodes,
while another 34.4\% came from periods without detected episodes.
Most stressful events discussed during these parts of the retrospective
check-in involved stressors that participants had not mentioned in their opening reflection on the day.
Compared with EMA, \sysname captured similar kinds of
activities and stressors, while participants more often
described their appraisals, changes in feelings, and coping responses.
These richer accounts came with additional effort: \sysname required more time and imposed a higher workload, yet 15 of 21 participants preferred it for long-term stress self-reporting.
Domain experts also found these richer stress self-reports useful for
understanding stressors and changing appraisals, while noting that sensing
data were hard to interpret with EMA alone and that inferred context
required careful review.

\medskip
\noindent
In this paper, we make the following \textbf{contributions}:
    \begin{itemize}
    \item \sysname, an end-to-end system that integrates continuous
    physiological stress detection, a multi-agent sensemaking pipeline
    for smartphone and wearable sensing data, and LLM-based conversational
    check-ins to understand people's daily stress experiences.
    The system combines passive sensing with users' plans, expectations,
    and past stress self-reports to identify and provide context for
    potential stress episodes and periods without detected episodes,
    guiding retrospective conversations about daily stress experiences.
    \item Empirical insights into what sensing-guided conversations
    add to daily stress self-reporting, drawn from a six-week
    within-subjects deployment with 21 participants.
    Participants also reported stress during physiologically quiet periods,
    suggesting that stress may not always be reflected in physiological
    signals and highlighting the need for a continuous human-in-the-loop
    approach.
    We also examine differences in reporting content, engagement,
    and workload.
    \item Design implications grounded in participants' experiences
    and interviews with six domain experts for combining passive
    sensing and conversational check-ins to collect and interpret
    subjective stress experiences, accounting for the limitations
    of physiological detection and the trade-offs between detailed
    reporting, recall, and participant effort.
\end{itemize}

To support future work, we will release the relevant code, along with
sample data from members of the research team, upon publication (link
anonymized for review).

\section{Related work}  \seclabel{related}

In this section, we first review passive sensing for daily stress
(Section~\ref{sec:rw-sensing}) and approaches to daily stress
self-reporting, including time-contingent EMA, sensor-triggered EMA, and
retrospective self-report (Section~\ref{sec:rw-self-report}).
We then review LLM-based conversational agents (CAs) and passive sensing
(Section~\ref{sec:rw-llm}).

\subsection{Passive Sensing for Daily Stress}\label{sec:rw-sensing}

Daily stress refers to the stress people experience in response to
events in everyday life such as work deadlines and interpersonal
conflicts~\cite{bolger_effects_nodate, frison_impact_2015}.
How stressful such an event feels depends on how a person appraises it
and the resources available to cope with it~\cite{lazarus1984stress}.
HCI and ubicomp research has sought to understand when such stress
occurs, what triggers it, and how people feel about and respond to
it~\cite{meegahapola_stress_2026, neupane_wearable_2025, saha2026wearable, neupane_momentary_2024, hoddo_bakas_dual_2025, kim_when_2026},
relying primarily on passive sensing~\cite{hovsepian_cstress_2015}
and self-report~\cite{shiffman_ecological_2008}.

Passive sensing infers stress from physiological signals
captured by wearables such as heart
rate variability (HRV) and electrodermal activity~\cite{choi_using_2009, setz_discriminating_2010},  an approach
that has moved from laboratory tasks into everyday
life~\cite{gjoreski_continuous_2016, schmidt_introducing_2018, sano_stress_2013, mishra_evaluating_2020, mishra:continuous-stress}
and into commercial smartwatches such as those from Garmin and Fitbit.
These detection models are commonly trained and evaluated against
participants' self-reports~\cite{dai_comparing_2021, king_machine_2025}.
Physiological stress responses, however, vary across
individuals~\cite{dart2002gender, moodithaya_gender_2012}, and similar
fluctuations can arise from physical activity, emotions, sleep, or
medications~\cite{dunn_building_2025, wright_cardiovascular_2003, siegel_emotion_2018}.
Subjective stress also does not always produce a detectable
physiological response~\cite{weber_physiological_2022}.
Behavioral and contextual data, such as activity and location, can help
address some of these confounding factors~\cite{mishra_investigating_2018},
but cannot reliably establish whether a person felt stressed or why.
Interpreting these signals therefore requires people's subjective
perception of stress.

\subsection{Approaches to Daily Stress Self-Reporting}\label{sec:rw-self-report}

Stress self-report methods address the limits of passive sensing by
asking people directly about their stress experiences, and have been
widely adopted in stress
research~\cite{shiffman_ecological_2008, almeida_resilience_2005, cohen_global_1983}.
Among self-report methods, EMA is the most widely used in stress
research~\cite{yang_methodological_2019, choi_utilizing_2024, mengelkoch_using_2023}.
In time-contingent EMA, prompts arrive at fixed or random times several
times a day~\cite{shiffman_ecological_2008}.
To limit interruption, EMA surveys typically consist of a few
rating-scale items, such as a current stress rating and a stress source
selected from a predefined list~\cite{intille_ema_2016, murray_psychometric_2023},
which requires people to fit reflective, subjective experiences into
fixed categories~\cite{pryss_exploring_2019}.
Such items provide limited opportunities to elaborate on appraisals,
changing feelings, or coping
responses~\cite{ponnada_intensive_2022, doherty_design_2020}.
Prompts at fixed or random times may also miss stressful
moments, and over weeks of repeated prompting, the
responses people give can become
habitual~\cite{pihlajamaki_investigation_2025, cook_understanding_2025}.

Sensor-triggered EMA instead uses passive sensing to decide when to
prompt, asking people to report when physiological signals suggest
possible stress~\cite{neupane_momentary_2024, saha2026wearable}.
Related context-aware approaches time prompts by the predicted
likelihood of a response, which may narrow the range of emotions
collected~\cite{king_machine_2025}.
Reporting of these protocols is not yet
standardized~\cite{king_machine_2025, delobelle_sensor-triggered_2025},
and few studies have directly compared sensor-triggered EMA with
time-contingent EMA~\cite{king_machine_2025}.
Sensor-triggered prompts may arrive when people are stressed and least
able to respond~\cite{murray_prompt-level_2023, tate_momentary_2024},
leaving gaps at the moments researchers most want to capture.
Stress experiences that do not produce a detectable physiological
response~\cite{weber_physiological_2022} may also go unreported, because
no potential stress episode is detected to trigger a prompt.
Sensor-triggered EMA therefore never prompts during periods without
detected episodes, including periods when the watch records no data.

Retrospective self-report instead asks people to recall their stress at
the end of the day, when they have time to
reflect~\cite{rabbi_revibe_2019}.
By then, a full day of passive sensing data is available, so a
retrospective method can ask about both potential stress episodes and the
periods between them.
Existing retrospective methods, however, trade depth for scale.
Interview protocols such as DISE~\cite{almeida_daily_2002} probe each
event's timing, duration, and severity, but depend on trained
interviewers.
End-of-day surveys scale
easily~\cite{preston_end--day_2018} but rarely
elicit descriptions of specific events.
Context-assisted recall anchors responses to sensor-derived cues such as
location and physical activity~\cite{rahman_towards_2014, rabbi_revibe_2019, le_context-assisted_2025}.
For example, ReVibe~\cite{rabbi_revibe_2019} asks people in the evening
about a moment earlier in the day, showing contextual information
collected around that moment, such as location, physical activity, and
ambient sounds, and found that this assistance improved recall accuracy
compared with unassisted recall.
These approaches, however, still limit people to predefined questions,
leaving little room to explain what happened or why it felt stressful.
These limitations motivate a retrospective self-report method that
anchors reports to specific moments, including periods without detected
episodes, and lets people explain, in their own words, what made those
moments stressful, without a trained interviewer.

\subsection{LLM-Based Conversational Agents and Passive Sensing}\label{sec:rw-llm}

CAs have been increasingly used to collect self-reports as an
alternative to surveys and questionnaires, in domains such as health
tracking, mental health, and clinical intake~\cite{wei_leveraging_2024, lim_exploring_2024, li_comparative_2025}.
Compared with forms, a conversational format lets people answer in
their own words and can elicit more informative and specific
responses than a web survey asking the same
questions~\cite{xiao_tell_2020}.
Early CAs for self-report followed rule-based flows, either asking a
fixed sequence of questions about stress, mood, and
activity~\cite{bemmann_chatbots_nodate} or triggering scripted follow-up
probes when responses were vague~\cite{xiao_tell_2020}, and could not
adapt to a user's specific situation.

With recent advances in LLMs, CAs are now able to interpret open-ended
responses and generate follow-up questions on the fly, eliciting
richer details~\cite{wei_leveraging_2024, jacobsen_chatbots_2025}.
For example,~\citet{wei_leveraging_2024} used an LLM-based chatbot to
collect self-reported data such as sleep, food, and exercise through
multi-turn conversations, and~\citet{jacobsen_chatbots_2025} used
targeted LLM follow-up questions to help participants explain their
open-ended survey responses in more detail.
Other work has used LLMs to vary questions across repeated
questionnaires~\cite{yun_keeping_2024}, conduct survey
interviews~\cite{wuttke_ai_nodate}, and help people complete health
forms~\cite{cuadra_digital_2024}.
Together, this work suggests that LLM-based CAs can offer some of the
probing depth of a trained interviewer without requiring one, the
combination that existing retrospective stress self-report methods
lack.

Most LLM-based CAs for self-report still follow a predefined prompt that
guides users through a set of questions~\cite{wei_leveraging_2024, li_beyond_2024, cuadra_digital_2024, yun_keeping_2024, jacobsen_chatbots_2025, wuttke_ai_nodate}.
Their follow-up questions build on the questionnaire and on what users
have already reported, rather than on recall cues from passive sensing
data about the user's day.

Passive sensing data are dense and difficult for non-experts to
interpret~\cite{xu_understanding_2021, felix_mobile_2019}.
LLMs can help make sense of these data, from recognizing activities in
raw inertial readings~\cite{ji_hargpt_2024} and reasoning over long sensor
traces~\cite{ouyang_llmsense_2024} to triangulating multimodal data, such
as heart rate, sleep, and physical activity, to infer context about
people's daily
experiences~\cite{yang_drhouse_2024, fang_physiollm_2024, merrill_transforming_2026, kim_health-llm_2024}.
Multi-agent sensemaking approaches such as GLOSS coordinate multiple LLM
agents to infer a person's activities and behavior from their sensing
data~\cite{choube_gloss_2025}.

Beyond interpretation, a growing body of work uses these capabilities
in user-facing applications, such as delivering personalized health
insights~\cite{fang_physiollm_2024} and just-in-time
interventions~\cite{wu_mindshift_2024, haag_last_2025} from passive sensing
data.
Two systems are closest to our work.
MindScape~\cite{nepal_mindscape_2024, nepal_contextual_2024} combines
passive sensing with LLMs to generate personalized journaling
prompts that encourage self-reflection.
Its prompts draw on passively collected behavioral patterns such as
conversational engagement, sleep, and location, and an eight-week study
with 20 college students reported increased positive affect and decreased
negative affect, loneliness, anxiety, and
depression~\cite{nepal_mindscape_2024}.
MindScape, however, uses sensing to support reflection and well-being
rather than to collect stress self-reports about specific moments of the
day.
\citet{neupane_wearable_2025} combined smartwatch-detected stress events
with LLM-based chatbots: in a 22-day duoethnography, two researchers
responded to wearable-triggered prompts by recording brief stressor
descriptions, which their chatbots used to tailor interventions, and these
tailored interventions were more effective than generic ones.
These conversations start from wearable-detected events, so, like
sensor-triggered EMA, they depend on detection to decide when to ask, and
they use stressor descriptions to tailor interventions rather than to
collect stress self-reports.
These systems focus on reflection, health insights, or intervention
delivery rather than daily stress self-reporting.

Together, these studies establish opportunities for LLM-based CAs to
elicit detailed self-reports and for passive sensing to provide context
about daily experiences.
An open question is how these capabilities can support retrospective
stress self-reporting: using context inferred from passive sensing data
to help people recall specific experiences, while allowing them to
explain what those experiences meant to them.
\sysname explores this approach through sensing-guided conversational
check-ins.
It uses inferred context as recall cues for discussing both detected
potential stress episodes and periods without detected episodes, extending
the conversation beyond experiences selected by physiological detection.
The CA then asks follow-up questions about what happened, whether users
felt stressed, and how they responded.

\section{StressTalk: System Design and Rationale}

\begin{figure*}[!htb]
  \centering
  \includegraphics[width=\textwidth]{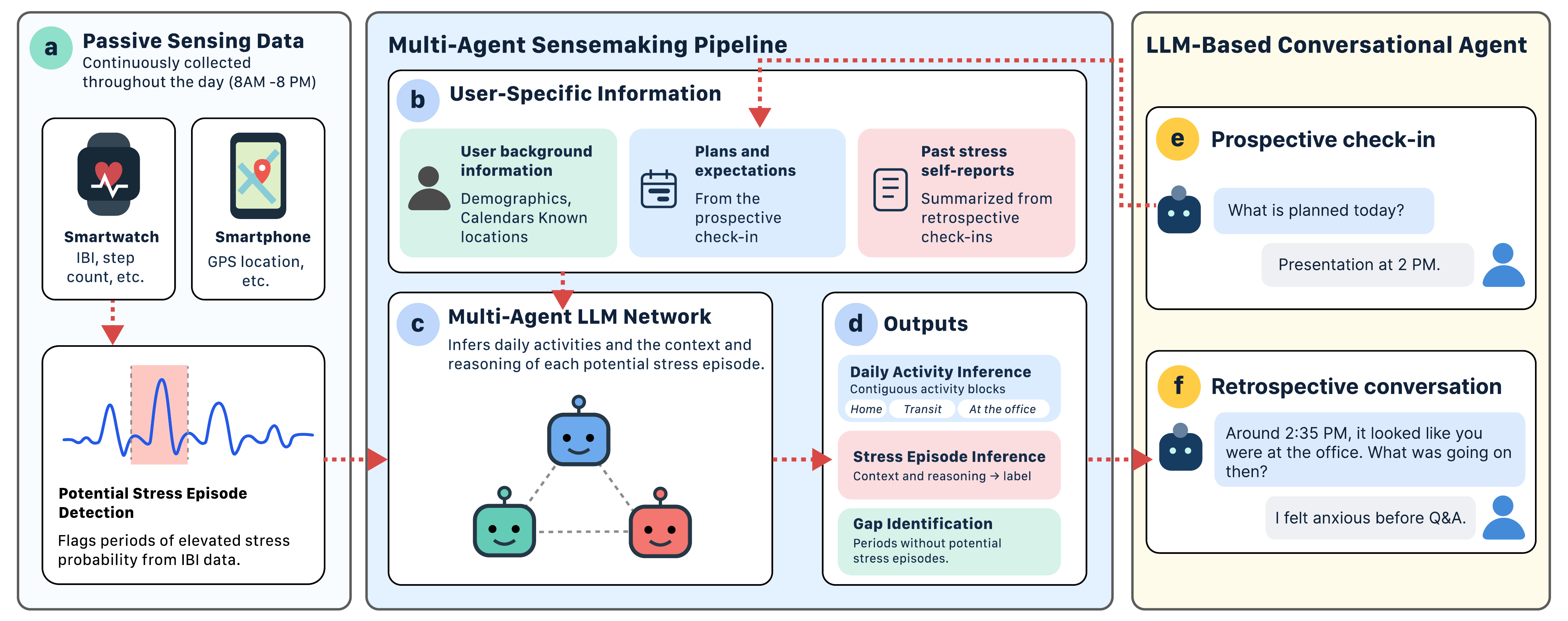}
  \caption{The \sysname system.
    \circled{a}~Passive sensing data and potential stress episodes and
    \circled{b}~user-specific information feed
    \circled{c}~a multi-agent sensemaking pipeline, whose
    \circled{d}~outputs provide recall cues for
    \circled{f}~the retrospective check-in;
    \circled{e}~the prospective check-in supplies plans and expectations.}
  \Description{Diagram of the StressTalk system with three columns: passive
    sensing data and potential stress episode detection on the left,
    the multi-agent sensemaking pipeline with user-specific
    information, a multi-agent LLM network, and its outputs in the
    middle, and the LLM-based conversational agent with the prospective
    and retrospective check-ins on the right.}
  \label{fig:architecture}
\end{figure*}

\sysname is designed to help people recall specific moments from their
day and describe whether they felt stressed, what contributed to that
stress, and how they coped with it.
It combines passive sensing and user-provided information to guide
retrospective check-ins about both detected potential stress episodes
and periods without detected episodes.
\sysname consists of potential stress episode detection, a
\textbf{multi-agent sensemaking pipeline}, and an \textbf{LLM-based
conversational agent (CA)} (Figure~\ref{fig:architecture}); we describe
each component and its design rationale below.
Implementation details and data security measures are provided in the
Supplementary Material (Section~S1).

\subsection{Potential Stress Episode Detection}\label{potential_stress}
We detected potential stress episodes using existing open-source tools
for smartwatch-based stress detection.
Following recent work~\cite{neupane_momentary_2024, saha2026wearable, meegahapola_stress_2026,mishra:continuous-stress},
we collected inter-beat interval (IBI) data, a well-established
physiological indicator of
stress~\cite{electrophysiology1996heart, kim_stress_2018}, from a
smartwatch worn continuously by each user.
Since baseline physiology varies across
individuals~\cite{dart2002gender, moodithaya_gender_2012}, we
z-score normalized each user's IBI stream against a 7-day rolling
baseline and fed it into an open-source stress detection
model~\cite{mishra_evaluating_2020}, which outputs a stress probability
every 15~s from the preceding 60~s of IBI data.
We converted these probabilities into episodes using a user-specific
threshold derived through unsupervised
clustering~\cite{mishra_evaluating_2020}, merged closely spaced
episodes, and removed episodes that were brief or overlapped with
moderate-to-vigorous physical activity, which can produce
cardiovascular changes similar to those of psychological
stress~\cite{sarker_finding_2016}
(post-processing parameters in Supplementary Material, Section~S1).
This process yields a set of potential stress episodes, each defined by a
start time, end time, and duration.
Episodes associated with light physical activity may remain after this
filtering.
The \agent{stress classification agent} in the multi-agent sensemaking
pipeline (Section~\ref{gloss}) therefore labels each episode, for example
as \textit{Likely Not Stressed} when physical exertion plausibly explains
the episode.

\subsection{Multi-Agent Sensemaking Pipeline for Inferring Daily Activities
and Episode Context}\label{sec:sensing}

\begin{figure*}[t]
  \centering
  \includegraphics[width=\textwidth]{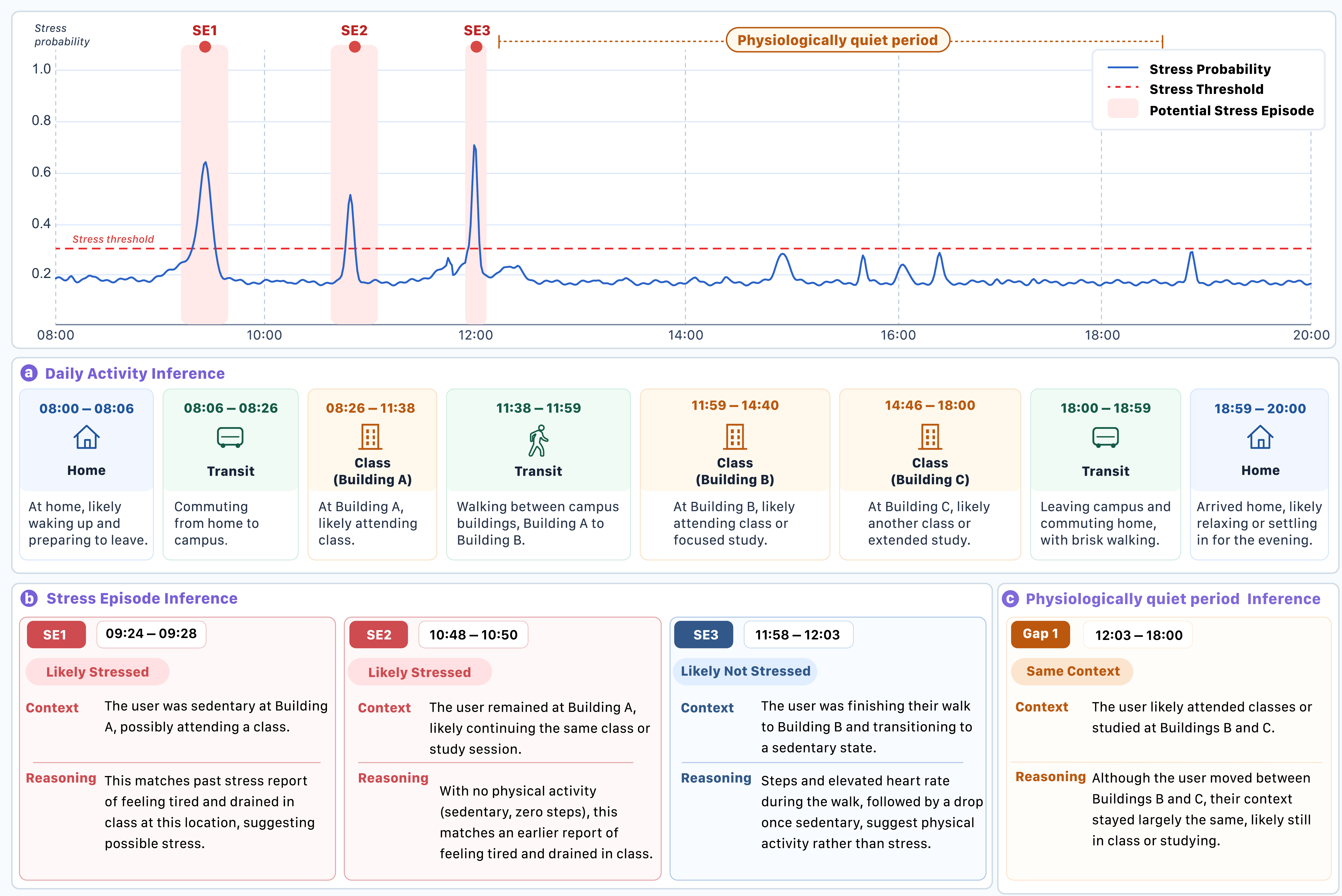}
  \caption{Example output of the multi-agent sensemaking pipeline for one
    participant-day.
    The top panel shows the stress probability, three potential stress
    episodes (SE1--SE3), and one period without detected episodes (Gap~1).
    \circled{a}~Inferred daily activities.
    \circled{b}~Context and reasoning for each potential stress episode,
    which distinguish possible stressors from physical activity.
    \circled{c}~A period without potential stress episodes, grouped by
    inferred daily activities to provide an additional recall cue.}
  \label{fig:example-llm-inference}
\end{figure*}

A detected potential stress episode from physiological signals alone provides limited information
about what the person was doing or how they experienced the situation.
The multi-agent sensemaking pipeline therefore combines physiological,
behavioral, and contextual data with user-provided information to infer
daily activities and the context surrounding these episodes.
It also determines which moments of the day the CA asks about in the
retrospective check-in, and the CA uses the inferred context to support
recall and tailor its questions.
Given the potential stress episodes
(Section~\ref{potential_stress}; top panel of
Figure~\ref{fig:example-llm-inference}), the pipeline operates in two
stages.
First, GLOSS~\cite{choube_gloss_2025}, a multi-agent LLM network, infers users' daily
activities (Figure~\ref{fig:example-llm-inference}\,\circled{a}) and the
context of each potential stress episode (\textit{episode context}), and
assigns each episode a stress label
(Figure~\ref{fig:example-llm-inference}\,\circled{b}).
Second, because subjective stress does not always manifest physiologically~\cite{weber_physiological_2022},
users may experience stress even when we cannot identify a potential stress episode from the physiological signal.
To capture such stress experience, we divide the time between potential
stress episodes into periods without detected episodes, each a continuous
stretch with the same inferred activity (e.g., working at the office)
(Figure~\ref{fig:example-llm-inference}\,\circled{c}).
These periods serve as recall cues during the retrospective check-in (Section~\ref{quiet_periods}).

\subsubsection{Adapting GLOSS to Infer Daily Activities and Episode Context}\label{gloss}

GLOSS is an open-source, multi-agent LLM system that iteratively makes sense
of multimodal passive sensing data, mimicking human sensemaking
processes~\cite{choube_gloss_2025}.
We leverage GLOSS to infer daily activities and episode context from
multiple data streams.
GLOSS was originally designed as a query-based system for answering
open-ended questions about passive sensing data.
We adapted GLOSS in three areas: adding agents and data streams for
personalization, formulating queries for daily activities and episode
context, and adapting temporal processing to \sysname's data streams.

\paragraph{\textbf{Adding Agents and Data Streams for Personalization.}}
Differences in personal backgrounds, daily plans, and individual
stress patterns shape how people experience and appraise stressful
events, so accounting for these individual differences helps
produce personalized inferences~\cite{luo_dynamic_2024, ringwald_characterizing_2024}.
We added two new agents to GLOSS to
support this personalization: a \agent{user context agent} and a
\agent{stress classification agent}. Both run after the existing
\agent{sensemaking agent} and before the \agent{presentation agent};
the \agent{stress classification agent} is invoked only for two-hour
windows that contain a potential stress episode.

We provided the \agent{user context agent} with user background information
(e.g., demographics, calendars,
and user-provided known locations) and same-day \textit{plans
and expectations} gathered through prospective check-ins.
We also provided the \agent{stress classification agent} with users'
\textit{past stress self-reports}, which are continuously aggregated and
summarized across their retrospective check-ins.
While the context of each potential stress episode is inferred by other
agents, the \agent{stress classification agent} generates its reasoning and
assigns a label based on passive sensing data, user background information,
and past stress self-reports.
The agent labels episodes as \textit{Likely Stressed} when the data
suggest a cognitive or emotional stressor; \textit{Likely Not Stressed} when
physiological changes are plausibly explained by physical exertion (e.g.,
movement indicated by human activity recognition (HAR) or step counts) and no contextual evidence
suggests a stressor; or \textit{Uncertain} when the available evidence is
insufficient or conflicting.

\paragraph{\textbf{Formulating Queries for Daily Activities and Episode Context.}}
We run GLOSS over six consecutive two-hour windows from 8~AM to 8~PM.
Each run infers high-level daily activities, such as commuting or working in the office, from the available data streams.
For windows that contain a potential stress episode, the query also asks for the episode context and a stress label from the \agent{stress
classification agent}.
Each window's inferences carry over to the next through the temporal
processing described below.
For an episode that spans two windows, we include it in both windows'
queries, and each run infers the context of the part within its window.

\paragraph{\textbf{Adapting Temporal Processing to \sysname's Data Streams.}}

Following Le et al.~\cite{le_multi-agent_2025}, who adapted GLOSS to
suggest likely activities for annotating human activity data, we reuse a
single action plan across consecutive windows, pass each window's
inferences to the next, and use predefined change-detection
functions~\cite{goldstein_comparative_2016} to support temporal
segmentation.
We adapt this processing to \sysname's activity and location data.
For activity data, we identify contiguous segments of the same
HAR-predicted class (Supplementary Material, Section~S1).
For location data, we first map GPS coordinates to user-provided known
locations, allowing agents to reason over meaningful place labels, and
then identify location stays~\cite{rehman_dbscan_2014}.
We provide implementation details and parameters in the Supplementary
Material (Section~S1).

\subsubsection{Identifying Periods Without Detected Episodes}\label{quiet_periods}
Periods without detected episodes are stretches of the day without
potential stress episodes, each with a consistent activity and location
context (Figure~\ref{fig:example-llm-inference}\,\circled{c}).
Beyond detected episodes, the retrospective check-in covers two types of
periods, each lasting at least 90 minutes: \textit{physiologically quiet
periods}, in which the watch recorded data but the system detected no
potential stress episode, and \textit{periods with missing watch data}.
For periods with missing watch data, available phone-derived location and
activity data, together with users' plans and expectations, can still
provide contextual recall cues.
\sysname also asks about these periods so that opportunities to report
stress do not depend solely on detected potential stress episodes or on
whether the watch recorded data.
We identify them from the daily activities inferred by GLOSS
(Section~\ref{gloss}) in three stages.

We align potential stress episodes with the activity segments inferred by
GLOSS, splitting each day's timeline at all potential stress episodes.
For each resulting interval, an LLM uses location and activity context to
merge brief transitions or split intervals spanning distinct contexts.
We discard intervals shorter than 90 minutes.
We classify each remaining interval as a period with missing watch data if
it overlaps a stretch of more than five minutes without valid heart-rate
data from the watch, and as a physiologically quiet period otherwise.

\subsection{LLM-Based Conversational Agent}\label{sec:checkins}

The CA collects daily stress self-reports through a
\textbf{\textit{prospective check-in}} and a \textbf{\textit{retrospective check-in}}.

\subsubsection{Prospective Check-In}
\begin{figure}
    \centering
    \includegraphics[width=\linewidth]{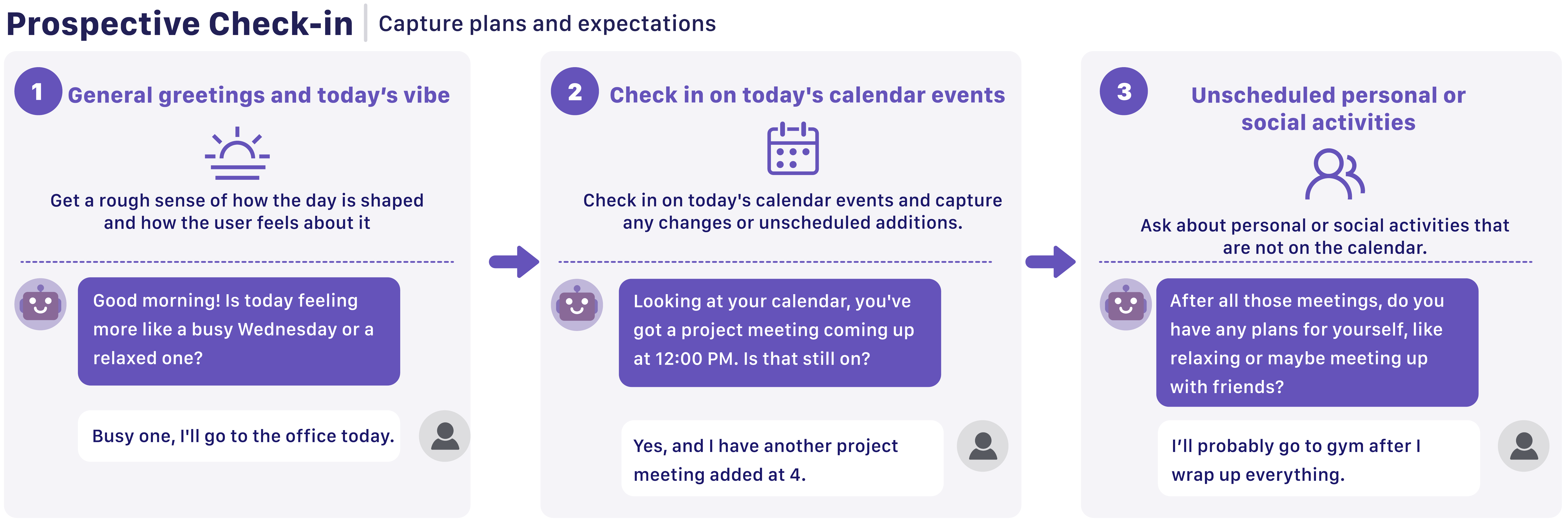}
    \caption{Prospective check-in conversation flow design. The CA
    progresses through three stages: \circled{1}~greeting the user and getting
    a sense of their day, \circled{2}~double-checking scheduled events on the
    user's calendar, and \circled{3}~asking about unscheduled personal or social
    activities planned for the evening.}
    \label{fig:morning_checkin}
\end{figure}

The prospective check-in asks users about their plans and expectations
for the day, providing information about anticipated activities and
emotions that passive sensing cannot capture directly.
This information helps the multi-agent sensemaking pipeline infer daily
activities and episode context (Section~\ref{sec:sensing}).
In a semi-structured conversation that draws on users' calendars
(Figure~\ref{fig:morning_checkin}), the CA asks about scheduled and
unscheduled activities and, for each activity, about anticipated emotions
rather than stress, because people often have limited insight into what
will be stressful before it occurs~\cite{wang_antecedents_2021}.
\sysname records these anticipated emotions as part of users' daily plans
and expectations.

\subsubsection{Retrospective Check-In}

\begin{figure}
    \centering
    \includegraphics[width=\linewidth]{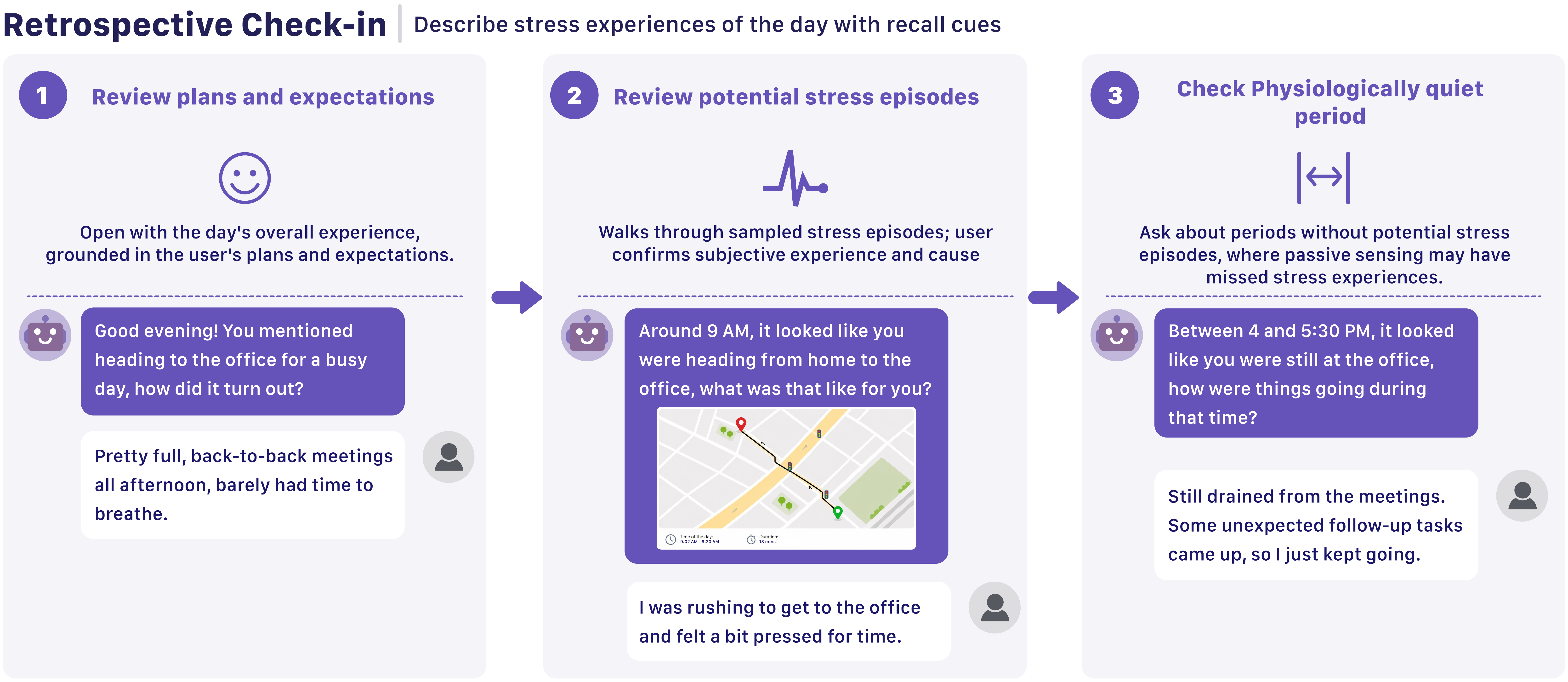}
    \caption{Retrospective check-in conversation flow design. The CA
    progresses through three stages: \circled{1}~reviewing the user's plans
    and expectations from the prospective check-in, \circled{2}~reviewing selected potential stress
    episodes, and \circled{3}~asking about periods without detected episodes,
    where passive sensing may have
    missed stress experiences.}
    \label{fig:evening_checkin}
\end{figure}

The retrospective check-in collects users' descriptions of their stress
experiences during the day.
Rather than asking users to report on potential stress episodes when they
occur or are detected, \sysname revisits these moments in the evening,
when users may have more time and availability to respond.
The CA uses detected potential stress episodes, inferred context from the
multi-agent sensemaking pipeline (Section~\ref{sec:sensing}), and plans
and expectations from the prospective check-in as recall cues, asking
users what happened, whether they felt stressed, and how they responded.
Follow-up questions allow users to clarify the context and elaborate on
their experiences.
The CA opens with a reflection on the day
(Figure~\ref{fig:evening_checkin}\,\circled{1}), and then
asks about potential
stress episodes (Figure~\ref{fig:evening_checkin}\,\circled{2})
and periods without detected episodes
(Figure~\ref{fig:evening_checkin}\,\circled{3}).
This design follows three principles: using inferred context to
support recall~\cite{rabbi_revibe_2019, kahana2012foundations, carter_when_2005}, asking about selected moments rather
than reconstructing the entire day to reduce burden,
and using conversation instead of fixed-response Likert items to let
users describe their emotions and stressors in their own words.
To avoid leaving stress to interpretation, we instruct the LLM to
explicitly ask whether users felt stressed whenever their description
of their emotions suggests even mild stress.

To limit burden, the CA does not ask about every potential stress episode.
When the retrospective check-in starts, \sysname uses the labels assigned by
the multi-agent sensemaking pipeline to select up to six potential stress
episodes per day.
On days with three or fewer episodes, it selects all of them.
Otherwise, it selects all \textit{Uncertain} episodes, half of the
\textit{Likely Stressed} episodes, and a fifth of the \textit{Likely Not
Stressed} episodes at random, rounding up; it selects fewer
\textit{Likely Not Stressed} episodes because physical activity often
explains them.
If this yields fewer than three episodes, it instead selects all
\textit{Uncertain} episodes, two \textit{Likely Stressed} episodes, and one
\textit{Likely Not Stressed} episode (or as many as are available), then
fills the remaining slots up to three at random from the unselected
episodes.
If it yields more than six, it keeps at most two \textit{Likely Stressed}
and two \textit{Likely Not Stressed} episodes and fills the remaining slots
with randomly chosen \textit{Uncertain} episodes.
Periods without detected episodes are neither capped nor sampled: the CA's
prompt lists every period identified for that day
(Section~\ref{quiet_periods}) and instructs the CA to ask about each.

For selected stress episodes, the CA presents the episode context and GPS
trajectory on a map, then asks what happened and how the user felt.
For periods without detected episodes, it verbally describes the time and
inferred activities and asks whether anything stressful occurred.
Users' responses about selected episodes and these periods
are summarized into past stress self-reports, which the
\agent{stress classification agent} uses to inform subsequent stress
labels (Section~\ref{gloss}).
We examined how removing check-in information changes these labels in an
ablation study (Section~\ref{sec:ablation}).
The CA does not retain previous days' conversations as dialogue history.

\subsection{Example User Scenario}\label{sec:scenario}
Figure~\ref{fig:teaser} illustrates a day for Alex, a graduate student using
\sysname.
In the morning, Alex mentions a 2~PM lab presentation to the CA and says she
feels nervous about the Q\&A (Figure~\ref{fig:teaser},\circled{1}).
Throughout the day, her smartwatch and smartphone passively collect sensing
data, which the multi-agent sensemaking pipeline combines with her plans and
expectations to infer activities and a potential stress episode around
2:35~PM (Figure~\ref{fig:teaser},\circled{2}--\circled{3}).
The \agent{stress classification agent} labels the episode \textit{Likely
Stressed}.
During the retrospective check-in, the CA presents the episode context and asks
what happened; Alex explains that she felt anxious waiting for the Q\&A.
The CA then asks about the day's periods without detected episodes, and her
responses are summarized into past stress self-reports to inform later stress labels
(Figure~\ref{fig:teaser},\circled{4}).

\section{Study 1: A Six-Week Field Deployment Study Comparing StressTalk and EMA}\seclabel{study1}

We employed a within-subjects design to compare \sysname with
time-contingent EMA.
After an onboarding session, each participant spent three weeks in each
condition, in counterbalanced order.

\subsection{Study Condition Design}\label{sec:condition-design}
\begin{figure}[t]
    \centering
    \includegraphics[width=1\linewidth]{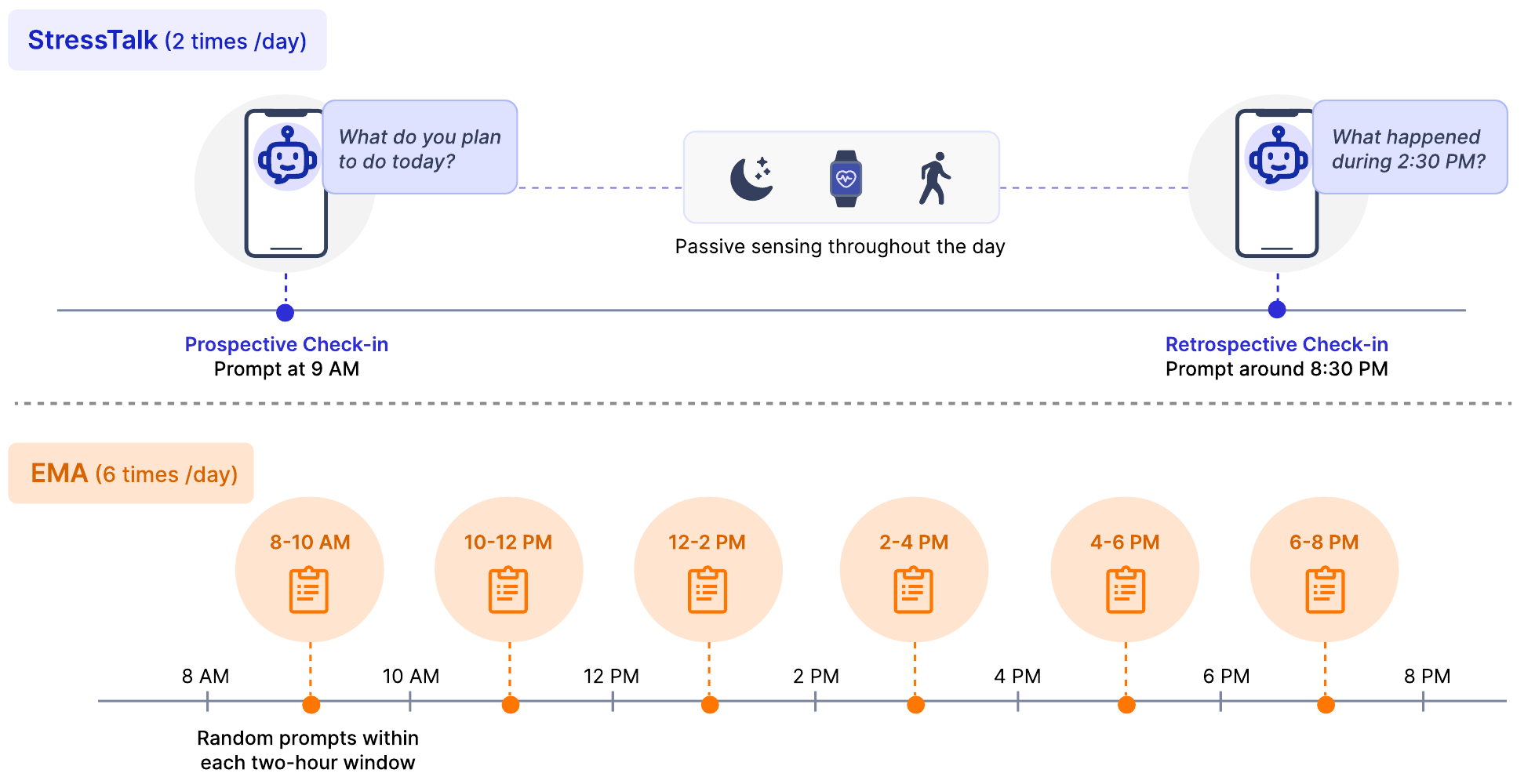}
    \Description{Study design diagram showing onboarding followed by three
    weeks of StressTalk and three weeks of EMA,
    with the two conditions counterbalanced across participants.}
    \caption{The \sysname and EMA conditions in the six-week
    within-subjects study.}
    \label{fig:study-conditions}
\end{figure}

As shown in Figure~\ref{fig:study-conditions},
participants alternated between StressTalk and EMA, both delivered
through a custom iOS app on participants' personal phones that showed
only the interface of the current condition (Supplementary Material,
Section~S3).

In the StressTalk condition,
participants interacted with the CA (Section~\ref{sec:checkins})
through two daily check-ins:
a prospective check-in, notified at 9~AM, about their plans and expectations for the day,
and a retrospective check-in around 8:30~PM that revisited potential
stress episodes, selected using labels from the multi-agent sensemaking
pipeline, as well as periods without detected episodes
(Section~\ref{sec:sensing}).
In the EMA condition,
participants received six daily prompts,
each at a random time within one of six
consecutive two-hour windows between 8~AM and 8~PM.
We chose this time-contingent protocol as the baseline because it is
widely used in stress research~\cite{yang_methodological_2019, choi_utilizing_2024, mengelkoch_using_2023}
and more broadly in mental and behavioral sensing research~\cite{degroote_content_2020}.
Prior EMA studies commonly use multiple prompts distributed throughout the day, including protocols with six daily prompts~\cite{degroote_content_2020, toledo_exploring_2024};
our six-prompt schedule is consistent with this practice.

We did not use sensor-triggered EMA (Section~\ref{sec:rw-self-report})
because its protocols remain exploratory: researchers use different
detection thresholds and prompting quotas, so participants' experiences
can vary with the protocol selected~\cite{king_machine_2025,
delobelle_sensor-triggered_2025, neupane_momentary_2024}, and few studies
have compared it directly with time-contingent EMA~\cite{king_machine_2025}.
Sensor-triggered prompts may also arrive while participants are stressed
or recently stressed and less likely to
respond~\cite{murray_prompt-level_2023, tate_momentary_2024}.

\subsection{Participants and Recruitment}
We recruited participants through university mailing lists, social media,
and campus flyers.
The eligibility criteria were (1) being at least 18 years old, (2) owning
an iPhone, (3) being willing to wear the provided Garmin watch continuously
for six weeks, and (4) not being currently diagnosed with or treated for a
psychiatric condition (e.g., depression, anxiety disorder, PTSD), because
repeated reflection on stress could pose undue risk to them.
This study was approved by the Institutional Review Board at <anonymized> institution.

After screening with a questionnaire and a Zoom intake session, we enrolled
22 participants, whom we refer to as P1--P22.
One participant (P13) withdrew halfway through the study because of
international travel and was excluded from all analyses, leaving 21
participants.
The final sample included 14 women and 7 men, aged 19--32 years
($M = 24.7$); 57\% identified as Asian, 29\% as Black or African American,
10\% as White, and 5\% as Other.
We provide additional demographic information in the Supplementary
Material (Section~S4).

\subsection{Study Procedures}\label{sec:procedures}
During an in-person onboarding session, participants gave consent,
installed the study app, learned to use both conditions, received a Garmin
watch, and completed a demographic questionnaire; they were asked to wear
the watch and carry their phones throughout the study.

\paragraph{\textbf{Passive sensing data.}}
We developed a custom iOS application to collect the passive sensing data. The app recorded phone sensing data such as location, activity, and device usage (call logs and phone lock/unlock). Our app also paired with the Garmin v\'{i}vosmart~5 watch to record physiological and activity data,
including heart rate, inter-beat intervals, and step counts. We provide more details on the implementation in Supplementary Material, Section~S1.

\paragraph{\textbf{Stress self-reports.}}
In the \sysname condition, stress self-reports consisted of the full
conversation histories of the prospective and retrospective check-ins.
In the EMA condition, they consisted of participants' responses to the
EMA prompts.
We provide screenshots of the EMA interface in the Supplementary Material
(Section~S3).
Each prompt asked participants to select their current activities from
predefined options, such as \textit{Working}, \textit{Studying}, and
\textit{Meeting or class}, with a free-text field when they chose
\textit{Other}, and to rate how stressed they had felt over the past two
hours on a five-point scale.
Participants who rated themselves as stressed, probably stressed, or
unsure then selected the stressors that contributed to how they felt
(\textit{Work or academic demands}, \textit{Time pressure},
\textit{Health issues}, \textit{Interpersonal conflict},
\textit{Financial concerns}, \textit{Daily hassles}, or \textit{Other})
and briefly described what caused their stress in free text.
The activity and stressor options align with categories used in prior
work~\cite{yao_where_2024, hernandez_understanding_2021}.
The predefined stressor options did not include a category for inner
states such as self-doubt or social anxiety.

EMA included free-text fields so that participants could describe
activities and stressors beyond the predefined response options.

\paragraph{\textbf{Post-condition surveys.}}
After each condition, participants completed
the System Usability Scale (SUS)~\cite{bangor2008empirical} for perceived usability
and the unweighted NASA Task Load Index (Raw TLX)~\cite{hart2006nasa} for
perceived workload.
After both conditions, a comparative questionnaire asked which method
participants would prefer for long-term stress self-reporting and which
performed better on eight aspects:
naturalness, completeness, accuracy, level of detail,
stress episode recall,
fit into the daily routine, support for reflection, and effort.
Each item was rated from 1 (EMA was much better) to 5 (StressTalk was
much better), with 3 (about the same) as the midpoint.

\paragraph{\textbf{Weekly interviews.}}
Weekly interviews covered each participant's interaction logs (e.g.,
missed prompts), perceptions of the condition, and technical issues; the
final one was an exit interview about both conditions.

\subsection{Data Analysis}
\label{sec:data-analysis}

When several tests addressed the same family of outcomes, we applied Holm
correction within that family~\cite{holm_simple_1979}; all reported $p$-values for
these tests are Holm-adjusted, and the remaining $p$-values come from single
tests.

\needspace{4\baselineskip}
\subsubsection{Content of Stress Self-Reports (RQ1)}
\label{sec:analysis-rq1}

\paragraph{\textbf{Coding stress self-reports into events.}}
We coded each retrospective check-in into \textit{events},
time periods of the day that the participant discussed with the CA, and
labeled each event \textit{Stressed}, \textit{Not Sure}, or \textit{Not
Stressed} from the participant's own description; each completed EMA
prompt was treated as one event (coding rules in Supplementary Material,
Section~S5).
Two researchers first independently coded all retrospective check-ins from
one participant, discussed disagreements, and refined the coding rules.
After the second researcher revised their coding based on feedback,
agreement on stress labels for this calibration participant reached
Cohen's $\kappa = 0.90$.
After calibration, the researchers divided the remaining participants
between them and coded their retrospective check-ins using the shared
coding rules.
This yielded 1,807 events from 354 retrospective check-ins.

\paragraph{\textbf{Coding themes.}}
We developed a shared codebook from EMA's preset options and free-text
responses and refined it through pilot coding and team discussion (Supplementary
Material, Section~S5).
\textit{Activity and stressor themes} described what participants were
doing and what caused their stress, whereas
\textit{experience-of-stress themes} captured appraisal, accompanying
emotions, changes over time, coping, and effects of stress.
Stressor and experience-of-stress themes were counted only in
\textit{stressful events}, in which participants reported stress or
were unsure (\sysname events labeled \textit{Stressed} or \textit{Not
Sure}; EMA prompts rated as stressed, probably stressed, or unsure).
We report pooled theme counts descriptively.
Condition comparisons used two participant-level measures.
For activity and stressor themes, we calculated for each participant and
condition:
\[
\textit{Mean daily theme count} =
\frac{\sum_{\textit{reporting days}}
\textit{Number of distinct themes that day}}
{\textit{Number of reporting days}},
\]
where reporting days were days with a retrospective check-in for \sysname
or at least one completed EMA prompt.
This measure describes the range of reported activity or stressor themes,
rather than event frequency or level of detail.
For stressor and experience-of-stress themes, we also calculated for each
participant and condition:
\[
\textit{Theme percentage} =
\frac{\textit{Stressful events mentioning the theme}}
{\textit{All stressful events}}
\times 100\%.
\]
We compared theme percentages using paired Wilcoxon signed-rank
tests~\cite{wilcoxon_individual_1945}, with Holm correction within each
theme family.
Table~\ref{tab:theme-participant-means} reports the participant-level means
and standard deviations.

\paragraph{\textbf{Locating stress reports in the retrospective check-in.}}
Within \sysname, we assigned each event to the part of the retrospective
check-in in which it was raised: the opening reflection, a potential stress
episode, a physiologically quiet period, a period with missing watch
data, or the closing question.
We describe how we identified these parts from system logs, and how many
episodes and periods the CA asked about, in the Supplementary Material
(Section~S5).
For each part, we calculated the percentage of times it was discussed in
which the participant reported stress, that is, in which at least one
event was \textit{Stressed} or \textit{Not Sure}; times when the participant did not reply were excluded.
We excluded replies that did not address the stress question.
We broke down potential stress episodes by the label the multi-agent
sensemaking pipeline had assigned.
For stressful events raised at episodes or periods without detected
episodes, we also checked
whether their stressor subthemes had already appeared among that day's
stressful events in the opening reflection.

\needspace{4\baselineskip}
\subsubsection{Engagement and Perception (RQ2)}
\label{sec:analysis-rq2}

\paragraph{\textbf{Engagement.}}
From system logs, we calculated \textit{completion rates} and mean daily
\textit{interaction time} for each participant.
A conversational check-in counted as completed when the participant reached
the end of the agent-guided conversation.
Check-ins in which participants exchanged messages with the CA but did not
reach the end of the conversation were counted as incomplete.
An EMA prompt counted as completed when the participant submitted the
questionnaire.
EMA records were available only for submitted or explicitly discarded
questionnaires, so we could not distinguish prompts that participants opened but did not submit from prompts they did not even open.
For each participant and condition, we calculated:
\[
\textit{Completion rate} =
\frac{\textit{Completed sessions}}{\textit{Scheduled sessions}}
\times 100\%.
\]
For each conversational check-in, interaction time was the sum of the
intervals between consecutive messages.
For each EMA prompt, interaction time was the recorded time from opening the
questionnaire to submitting it.
We reviewed all message intervals and EMA durations longer than 5~mins and
found that they reflected time away from the interaction rather than actively
responding, so we excluded them (including 54 of 1,654 EMA prompts).
Daily interaction time summed a participant's sessions on each day and was
averaged over days with at least one session, then across participants.
Both measures approximate interaction time: they include pauses for reading
and thinking and cannot distinguish an open but idle screen from active use
(Supplementary Material, Section~S7).
We estimated waiting time from the intervals between participant messages
and the subsequent CA replies, applying the same five-minute exclusion rule.
The two conditions scheduled different numbers of reports per day (two
conversational check-ins vs.\ six EMA prompts), so we report their overall
completion rates descriptively rather than treating them as a direct
inferential comparison between conditions.
To examine how completion changed over the three weeks, we fit a linear
mixed-effects model of daily completion with day, condition, their
interaction, and period (first or second condition) as fixed effects and
participant-specific random intercepts and random slopes for day and
condition~\cite{seabold_statsmodels_2010}; the full model is reported in
the Supplementary Material (Section~S7).

\paragraph{\textbf{Perception.}}
We compared SUS and Raw TLX scores using two-sided paired $t$-tests, with
Holm correction across the Raw TLX overall score and six
dimensions~\cite{holm_simple_1979}.
We report $d_z$ effect sizes, calculated as the mean paired difference
divided by the standard deviation of the paired differences, and summarize comparative ratings and preferences descriptively
(test results in Supplementary Material, Section~S7).
We also explored whether preference for \sysname differed by condition
order using a two-sided Fisher's exact test.

\subsubsection{Interview Analysis (RQ3)}
\label{sec:analysis-rq3}

Weekly and exit interviews were audio-recorded and transcribed.
We analyzed the transcripts using thematic analysis~\cite{braun_using_2006},
combining deductive codes based on the interview guide with inductive
codes for other issues
participants raised.
The first author developed an initial codebook from a subset of
transcripts, coded all interviews, and discussed the codes and emerging
themes with the research team; through this iterative review, related
codes were grouped into subthemes and merged into four main themes.

\section{Study 1 Results}
In this section, we report findings from our field deployment on the
content of participants' stress self-reports
(Section~\ref{sec:RQ1}), their engagement with and perception of the two
methods (Section~\ref{sec:RQ2}), and their experience with and
expectations of conversational check-ins (Section~\ref{sec:RQ3}).
We also report a post-deployment ablation analysis of the
sensemaking pipeline (Section~\ref{sec:ablation}).

\subsection{Sensing-Guided Conversations Captured Detailed Accounts of Daily Stress (RQ1)}\seclabel{RQ1}

\noindent\fbox{%
  \begin{minipage}{\dimexpr\linewidth-2\fboxsep-2\fboxrule\relax}
    \textbf{Sensing-guided conversations about both detected potential
    stress episodes and periods without detected episodes elicited stress
    self-reports. Most stressful events discussed in these conversations
    involved stressors participants had not mentioned in their opening
    reflection.
    Participants reported similar kinds of activities and stressors
    in \sysname and EMA, but \sysname reports more often captured how
    they appraised, felt about, and coped with stress.}

    \begin{itemize}
      \item Participants' reports of stress were not limited to periods
      flagged by passive sensing. When asked about detected potential
      stress episodes, participants reported stress or were unsure
      whether they felt stressed in 22\% of cases. The proportions were 21\% for physiologically quiet periods and
      17\% for periods with missing watch data.
      \item Participants more often described appraisals, accompanying
      emotions, changes in stress over time, and coping in \sysname
      than in EMA. For example, on average, appraisals appeared in
      27\% of a participant's stressful events in \sysname, compared
      with 2\% in EMA.
    \end{itemize}
  \end{minipage}%
}
\\

\paragraph{\textbf{Sensing-guided conversations elicited stress self-reports
from both detected potential stress episodes and physiologically quiet
periods.}}
The retrospective check-in began with an opening reflection on the day as
a whole.
The CA then used inferred context as recall cues, asking about specific
moments: potential stress episodes detected from physiological signals and
the periods between them.
Across 354 retrospective check-ins, the CA asked about 760 potential
stress episodes, 219 physiologically quiet periods, and 428 periods with
missing watch data.
Excluding periods without a reply to the stress question, participants
reported
stress or were unsure (replies coded \textit{Stressed} or \textit{Not
Sure}) in 22\% of episodes, 21\% of physiologically quiet periods, and 17\% of
periods with missing watch data (Table~\ref{tab:report-sources}).
Of the 331 stressful events in \sysname, 168 (50.8\%) came from
discussions of potential stress episodes and 114 (34.4\%) from
physiologically quiet periods (45) and periods with missing watch data
(69).
Among the 273 stressful events from these discussions
that named a stressor subtheme, 241 (88\%) included at least one subtheme
not mentioned in that day's opening reflection.
P5, for example, answered the opening question of whether the day had felt
as good as expected with \textit{``Yes, it was''}.
P5 did not mention helping a friend move in the opening reflection, but
when asked about the midday period, said \textit{``I was helping a friend
because he is moving out. It was really stressful.''}

\begin{table}[!t]
\centering
\caption{Stress self-reports elicited during retrospective check-ins.
Discussions of physiologically quiet periods and periods with missing
watch data contributed \textbf{34.4\% (114/331)} of all events classified
as \textit{Stressed} or \textit{Not Sure}.}
\label{tab:report-sources}
\small
\begin{tabular}{@{}lrrrrr@{}}
\toprule
Period identified by sensing
& \begin{tabular}[b]{@{}r@{}}Stress\\self-reports, $N$\end{tabular}
& \begin{tabular}[b]{@{}r@{}}\textit{Stressed},\\$n$ (\%)\end{tabular}
& \begin{tabular}[b]{@{}r@{}}\textit{Not Sure},\\$n$ (\%)\end{tabular}
& \begin{tabular}[b]{@{}r@{}}\textit{Not Stressed},\\$n$ (\%)\end{tabular}
& \begin{tabular}[b]{@{}r@{}}Contribution to all\\stressful events (\%)\end{tabular} \\
\midrule
Detected potential stress episodes & 755 & 136 (18.0) & 32 (4.2) & 587 (77.7) & 50.8 \\
\quad\textit{Likely Stressed} & 153 & 39 (25.5) & 4 (2.6) & 110 (71.9) & 13.0 \\
\quad\textit{Uncertain} & 141 & 16 (11.3) & 9 (6.4) & 116 (82.3) & 7.6 \\
\quad\textit{Likely Not Stressed} & 461 & 81 (17.6) & 19 (4.1) & 361 (78.3) & 30.2 \\
Physiologically quiet periods & 216 & 40 (18.5) & 5 (2.3) & 171 (79.2) & 13.6 \\
Periods with missing watch data & 411 & 54 (13.1) & 15 (3.6) & 342 (83.2) & 20.8 \\
\bottomrule
\end{tabular}
\par\smallskip
\begin{minipage}{\linewidth}\footnotesize
\textit{Note.} Response percentages use the row's $N$. The final column uses all 331
\textit{Stressed} or \textit{Not Sure} events, including 49 from the opening
reflection and the closing question. Indented rows subdivide detected
episodes by the pipeline's label.
\end{minipage}
\end{table}

Participants' retrospective reports did not always align with
physiological detections: many detected episodes were not reported as
stressful, while some physiologically quiet periods elicited reports of
stress, supporting a continuous human-in-the-loop approach to interpreting
sensing data.
Participants reported stress or were unsure in 21\% of physiologically
quiet periods, where the watch recorded data but the system detected no episode, close
to the
22\% for potential stress episodes.
P14, for example, described an afternoon at home as \textit{``Stressful.
[\ldots] The fact that I am behind schedule on the study packages''}.
Participants did not report stress or uncertainty in 78\% of the
discussed episodes, yet they described stress at episodes of all three
labels, including ones the pipeline attributed to physical activity and
labeled \textit{Likely Not Stressed}, such as P5's midday episode of
helping a friend move.

\paragraph{\textbf{Participants reported similar kinds of activities and
stressors in both conditions.}}
In both conditions, stress self-reports covered three aspects: what
participants were doing, whether they felt stressed, and what caused the
stress.
Participants reported stress or were unsure in 24\% of EMA events (402 of
1,654) and 18\% of \sysname events (331 of 1,807).
We grouped these reports into 11 activity themes with 42 subthemes and 8
stressor themes with 25 subthemes (both listed with subthemes and
examples in Supplementary Material, Section~S6, Tables~S9 and~S10).
A single retrospective check-in covered about as many distinct activity and
stressor themes per day as the multiple EMA prompts across the day.
Participants reported about three activity themes per day in both
conditions (EMA vs.\ \sysname: 2.9 vs.\ 3.2), most often work and study,
personal care and rest, and leisure and social activities.
The two methods differed more in what they captured within an activity
theme.
For work and study, EMA activity information came almost entirely from
preset selections (473 of 478 reports), such as \textit{Working} or
\textit{Studying}.
Conversational check-ins, by contrast, preserved participants'
descriptions of what they were doing within that category.
P4, for example, described their work as \textit{``I was running a few
experiments and logging them into the computer''}.
Participants also reported about one stressor theme per day in both
conditions (1.0 vs.\ 1.0), most often work and academics and time pressure.
Conversational check-ins also gave participants room to describe stressors
that did not fit EMA's preset response options.
Time pressure, which was available as an EMA option, made up a larger share
of stressful events in EMA than in \sysname (39\% vs.\ 26\%; higher in EMA
for 15 of 21 participants).
Inner states such as self-doubt or social anxiety, which had no
corresponding preset option and could appear in EMA only in free text,
made up a larger share in \sysname (9\% vs.\
4\%; higher in \sysname for 11 of 21 participants).
Neither difference remained significant after Holm correction.
For example, P21 described feeling anxious in the lab, worrying that they
had talked too much and that others were getting annoyed: \textit{``I had
anxiety in lab, i think i talked too much [\ldots] I thought the other
people were getting annoyed''}.

\begin{table*}[!tp]
\centering
\caption{Themes describing participants' \textbf{experiences of stress}
in stressful EMA prompts and \sysname events.}
\label{tab:experience-themes}
\scriptsize
\setlength{\tabcolsep}{3pt}
\setlength{\aboverulesep}{0pt}\setlength{\belowrulesep}{0pt}
\renewcommand{\arraystretch}{1.1}
\begin{tabularx}{\textwidth}{>{\raggedright\arraybackslash}p{0.22\textwidth}|rr|rr|>{\raggedright\arraybackslash\hsize=0.7\hsize}X>{\raggedright\arraybackslash\hsize=1.3\hsize}X}
\toprule
 & \multicolumn{2}{c|}{\textbf{EMA}} & \multicolumn{2}{c|}{\textbf{\sysname}} & & \\
\cmidrule(lr){2-3}\cmidrule(lr){4-5}
\textbf{Theme / subtheme} & \textbf{Events} & \textbf{P\#} & \textbf{Events} & \textbf{P\#} & \textbf{Example from EMA} & \textbf{Example from \sysname} \\
\midrule
\textbf{Stress appraisal} & \textbf{8 (2\%)} & 4 & \textbf{93 (28\%)} & 20 & & \\
\quad Annoying rather than stressful & 0 (0\%) & 0 & 2 (1\%) & 2 & -- & \textit{``Was annoying but I hooked it back quickly''} -- P22 \\
\quad Mixed with positive engagement & 1 (0\%) & 1 & 10 (3\%) & 7 & \textit{``so its a 50/50 now''} -- P4 & \textit{``It was mixed. I felt i have to prepare more for that kind of interviews''} -- P12 \\
\quad Manageable or mild & 7 (2\%) & 4 & 82 (25\%) & 19 & \textit{``I have a lot of errands to run so a little bit stressed''} -- P10 & \textit{``A little bit, but minimally since it was a simple task''} -- P9 \\
\quad Physical rather than mental strain & 0 (0\%) & 0 & 4 (1\%) & 4 & -- & \textit{``Annoying because my nose kept running, and I was standing up the whole times that my head hurt it was quite physically exhausting''} -- P9 \\
\textbf{Accompanying emotions} & \textbf{21 (5\%)} & 13 & \textbf{80 (24\%)} & 21 & & \\
\quad Worry and anxiety & 12 (3\%) & 8 & 45 (14\%) & 17 & \textit{``scared on the plane''} -- P8 & \textit{``Closer to the appointment i got a bit anxious with my laptop acting up on the sound output''} -- P11 \\
\quad Frustration and irritation & 2 (0\%) & 2 & 19 (6\%) & 11 & \textit{``I'm pissed about it''} -- P20 & \textit{``It was so annoying and my actual commute time is 10mins. But ut took me 1:20mins to reach my home''} -- P18 \\
\quad Overwhelm & 4 (1\%) & 4 & 9 (3\%) & 6 & \textit{``it felt overwhelming''} -- P6 & \textit{``It started off as a bit overwhelming but i got to breakdown a bit of things and it soon got orderly and i sailed through''} -- P4 \\
\quad Disappointment and defeat & 2 (0\%) & 2 & 7 (2\%) & 6 & \textit{``I am unhappy about the results''} -- P15 & \textit{``Suddenly awake and then the regret of not starting earlier hit me like a brick''} -- P9 \\
\quad Grief and sadness & 1 (0\%) & 1 & 2 (1\%) & 2 & \textit{``Just a bit of grief''} -- P11 & \textit{``I was a little sad''} -- P22 \\
\textbf{Coping and recovery} & \textbf{4 (1\%)} & 3 & \textbf{40 (12\%)} & 13 & & \\
\quad Distraction & 0 (0\%) & 0 & 5 (2\%) & 3 & -- & \textit{``Whenever i was watching videos it really helped distract myself and take my mind off''} -- P12 \\
\quad Social and professional support & 0 (0\%) & 0 & 5 (2\%) & 5 & -- & \textit{``I had to submit an application i didnt know how to do so i was looking for someone to assist but i got it''} -- P4 \\
\quad Rest and retreat & 1 (0\%) & 1 & 6 (2\%) & 6 & \textit{``Trying to nap off back hurting''} -- P1 & \textit{``Yes, it did But it was quite nice to be distracted for a little bit. Just have a period where it's like you can rest.''} -- P9 \\
\quad Self-talk and reframing & 1 (0\%) & 1 & 14 (4\%) & 8 & \textit{``I will be okay''} -- P1 & \textit{``I was very stressed but i had to lean on a bit of bravado to get things done''} -- P11 \\
\quad Problem-solving and replanning & 1 (0\%) & 1 & 9 (3\%) & 4 & \textit{``found a workaround''} -- P6 & \textit{``A little anxious about finishing on time but i later adjusted the goals for the day and i was able to move''} -- P4 \\
\quad Exercise, movement, and breathing & 1 (0\%) & 1 & 2 (1\%) & 2 & \textit{``trying to get the negative feelings out by working out''} -- P14 & \textit{``It felt okay! I felt prepared but still anxious. The walk to/from class always makes me feel a little better, I like to exercise''} -- P20 \\
\textbf{Stress trajectory} & \textbf{41 (10\%)} & 11 & \textbf{100 (30\%)} & 20 & & \\
\quad Easing over time & 1 (0\%) & 1 & 15 (5\%) & 11 & \textit{``Once the interview started i was able manage my anxiety''} -- P12 & \textit{``I was a lil stressed yk cause I already had so much on my plate but after getting things one by one I feel better''} -- P22 \\
\quad Lingering or building up & 8 (2\%) & 7 & 32 (10\%) & 12 & \textit{``and still not resolved''} -- P1 & \textit{``The stress of work perhaps picking up from yesterday's busy day''} -- P11 \\
\quad Anticipatory & 29 (7\%) & 10 & 45 (14\%) & 15 & \textit{``Just thinking of whats comming next''} -- P4 & \textit{``It's just that what if ours is the first one for the day n I reach late!''} -- P3 \\
\quad Relief after resolution & 3 (1\%) & 2 & 14 (4\%) & 10 & \textit{``so nolonger stressed''} -- P4 & \textit{``but turned out as i wanted and that was good''} -- P4 \\
\textbf{Effects of stress} & \textbf{2 (0\%)} & 2 & \textbf{9 (3\%)} & 5 & & \\
\quad On focus and productivity & 1 (0\%) & 1 & 3 (1\%) & 3 & \textit{``was feeling anxious and couldn't prepare properly''} -- P12 & \textit{``It was hard. I couldn't concentrate even i tried to. So switched to watching so videos to relax myself before trying again to study''} -- P12 \\
\quad On mood and behavior & 1 (0\%) & 1 & 3 (1\%) & 2 & \textit{``I snapped at my mom''} -- P9 & \textit{``that took away a lot of my peace for the day because I was guilty that I didn't speak up for myself''} -- P9 \\
\quad On plans and activities & 0 (0\%) & 0 & 4 (1\%) & 3 & -- & \textit{``Nothing man! I really hope I get good tomorrow! Cannot afford to lose another day at work''} -- P3 \\
\bottomrule
\end{tabularx}
\par\smallskip
\begin{minipage}{\textwidth}\scriptsize
\textit{Note.} EMA: 402 stressful prompts; \sysname: 331 stressful events.
Events is the number (\%) of stressful events that mentioned a theme; P\# is
the number of participants who mentioned it. Events can carry several
(sub)themes. EMA themes were coded from free text.
Table percentages are calculated across pooled stressful events, whereas
percentages reported in the text are means of participant-level
proportions. Statistical tests use paired participant-level proportions.
\end{minipage}
\end{table*}

\paragraph{\textbf{Participants more often described their appraisals,
emotions, and coping in \sysname.}}
Beyond these three aspects, stress self-reports could also describe how
participants experienced the stress: how they appraised it, which emotions
came with it, how it changed over time, and how they coped
(Table~\ref{tab:experience-themes}).
EMA did not explicitly ask about these aspects, so EMA reports of them came
only from free-text descriptions.
Participants described each of these more often in \sysname than in EMA,
in mean participant-level percentages of stressful events (\sysname{} vs.\
EMA):
appraisals, such as calling the stress manageable or mild
(26.8\% vs.\ 2.3\%; $W = 0$, $p < .001$),
accompanying emotions
(24.0\% vs.\ 7.3\%; $W = 0$, $p < .001$), changes over time
(29.2\% vs.\ 10.8\%; $W = 13.5$, $p = .002$), and coping
(11.3\% vs.\ 0.6\%; $W = 0$, $p = .003$).
Effects of stress, such as on focus or plans, were rare in both conditions
but also more frequent in \sysname (2.5\% vs.\ 0.8\%; $W = 0$,
$p = .043$).
Participants sometimes described several of these in one response.
For example, P4 described both anxiety and adjusting their goals:
\textit{``A little anxious about finishing on time but i later adjusted the
goals for the day and i was able to move''}.
The detected episode boundaries provided a temporal reference for
retrospective questions, rather than verified onset and offset times of
participants' subjective stress.
Participants could describe whether and how their stress changed within
the referenced period.
When asked about a detected midday episode, P6 described it as
\textit{``pretty relaxing but right before the meeting i was stressed
because i didn't know what to expect going in''}.

\begin{table}[!t]
\centering
\caption{Mean participant-level percentages of stressful events
mentioning each stressor and experience-of-stress theme ($n = 21$).}
\label{tab:theme-participant-means}
\small
\begin{tabular}{lrr}
\toprule
Theme & \sysname{} $M$ ($SD$) & EMA $M$ ($SD$) \\
\midrule
\multicolumn{3}{l}{\textit{Sources of stress}} \\
\quad Work and academics & 41.5 (22.4) & 45.3 (22.5) \\
\quad Home and living & 13.5 (13.8) & 12.0 (14.2) \\
\quad Everyday logistics & 18.6 (12.3) & 9.9 (12.2) \\
\quad Time pressure and task management & 26.4 (12.2) & 38.6 (21.2) \\
\quad Relationships & 8.1 (10.9) & 10.8 (12.4) \\
\quad Health and body & 16.4 (14.0) & 14.7 (17.5) \\
\quad Financial concerns & 1.4 (2.6) & 6.0 (10.5) \\
\quad Inner states & 8.9 (9.0) & 4.0 (5.8) \\
\multicolumn{3}{l}{\textit{Experience of stress}} \\
\quad Stress appraisal & 26.8 (17.7) & 2.3 (5.5) \\
\quad Accompanying emotions & 24.0 (11.6) & 7.3 (9.0) \\
\quad Coping and recovery & 11.3 (11.0) & 0.6 (1.7) \\
\quad Stress trajectory & 29.2 (14.2) & 10.8 (16.9) \\
\quad Effects of stress & 2.5 (5.1) & 0.8 (2.5) \\
\bottomrule
\end{tabular}
\par\smallskip
\begin{minipage}{0.8\linewidth}\footnotesize
\textit{Note.} For each participant, the percentage of their stressful
events that mentioned a theme was computed per condition; the table reports
the mean and standard deviation of these percentages across participants.
Unlike Table~\ref{tab:experience-themes} and Supplementary Table~S10,
which pool stressful events across participants, these
summarize the participant-level percentages that the Wilcoxon tests
use.
\end{minipage}
\end{table}

Participants did not always describe negative emotions as stress.
Some named a negative emotion but were unsure whether the experience had
been stressful, for example, \textit{``i was so nervous to tell my roommate
but it ended up going well''} (P8).

\subsection{Participants Preferred Conversational Check-Ins Despite Higher Workload (RQ2)}\seclabel{RQ2}

\noindent\fbox{%
  \begin{minipage}{\dimexpr\linewidth-2\fboxsep-2\fboxrule\relax}
    \textbf{\sysname took more time and imposed a higher workload than EMA,
    but participants rated it as better at capturing their stressful
    experiences accurately and in detail, and most preferred it for
    long-term stress self-reporting.}

    \begin{itemize}
      \item Participants spent more time per day interacting with \sysname
      than with EMA (6.3 vs.\ 1.2~mins, summed across each day's sessions)
      and completed 73.7\% of scheduled
      check-ins and 62.5\% of scheduled EMA prompts.
      \item Perceived workload (measured by NASA-TLX) was higher for \sysname ($M = 42.9$) than for EMA
      ($M = 30.0$; $p = .026$), with frustration the only dimension that
      differed significantly, while system usability (measured by SUS scale) did not differ
      significantly (\sysname: $M = 75.6$; EMA: $M = 78.5$; $p > .05$).
      \item 15 of 21 participants preferred \sysname for long-term stress
      self-reporting, and 17 of 21 rated it as better at capturing their
      stressful experiences accurately.
    \end{itemize}
  \end{minipage}%
}
\\

On average, participants spent 6.3~mins per day interacting with \sysname
($SD = 2.3$) and 1.2~mins interacting with EMA ($SD = 0.4$), summed across
the check-ins they responded to and the EMA prompts they completed that
day (per-session times in Supplementary Material, Section~S7).
Recorded waits for CA replies accounted for 0.75~mins per day.
After subtracting these intervals, mean daily interaction time was
5.6~mins ($SD = 2.2$).
This estimate excludes waiting for requests that received no reply.
Participants completed
73.7\% (650/882) of scheduled conversational check-ins and 62.5\%
(1,654/2,646) of scheduled EMA prompts.
In another 64 conversational check-ins (7.3\%), participants responded to
the CA but did not complete the conversation.
Participants explicitly discarded two EMA prompts.
Participants described the two predictable daily check-ins as fitting
more easily into their routines: \textit{``I think it's because it's only twice a
day, like morning and evening versus the every two-hour survey''} (P2).
EMA prompts, in contrast, could arrive during classes or meetings and
expired if not answered in time: \textit{``by the time I had the time to,
like, pick up my phone and click on the notification and go to the survey,
it was already expired''} (P16).

EMA completion declined over the three weeks by 0.59 percentage points per
day (95\% CI [$-1.09$, $-0.09$], $p = .021$).
Completion for \sysname showed a smaller, non-significant decline of 0.34
percentage points per day (95\% CI [$-0.84$, $0.16$], $p = .19$), and the
two slopes did not differ significantly ($p > .05$).
Completion was also lower in whichever condition participants completed
second ($p < .001$; full model and daily completion in
Supplementary Material, Section~S7, Figure~S5).

A paired $t$-test showed higher overall Raw TLX workload with
\sysname than with EMA ($M = 42.9$ vs.\ $30.0$; $t(20) = 3.22$,
$p_{\text{Holm}} = .026$, $d_z = 0.70$).
Of the six dimensions, only frustration remained significantly higher for
\sysname than for EMA after Holm correction ($M = 38.6$ vs.\ $18.3$;
$t(20) = 4.03$, $p_{\text{Holm}} = .005$, $d_z = 0.88$).
Usability did not differ significantly between conditions ($p > .05$).
We looked for explanations for these ratings in qualitative results from the semi-structured interviews.
Participants attributed the higher workload of \sysname to recalling
earlier moments and answering follow-up questions rather than to typing:
\textit{``the more harder thing is to think about what actually happened
than to, you know, the time required to actually type it out''} (P3).
Their frustration came from waiting for the CA to reply, which could lead
them to abandon a check-in: \textit{``when I sent the message, it, like,
didn't immediately, like, you know, send a message back [\ldots] That's why
I didn't finish this one''} (P4), and from follow-up questions about
moments they considered unimportant (P6).
EMA had friction of its own, which may explain why usability did not
differ: participants had to find the right response option, especially on
the move (P21).

\begin{figure}
    \centering
    \includegraphics[width=1\linewidth]{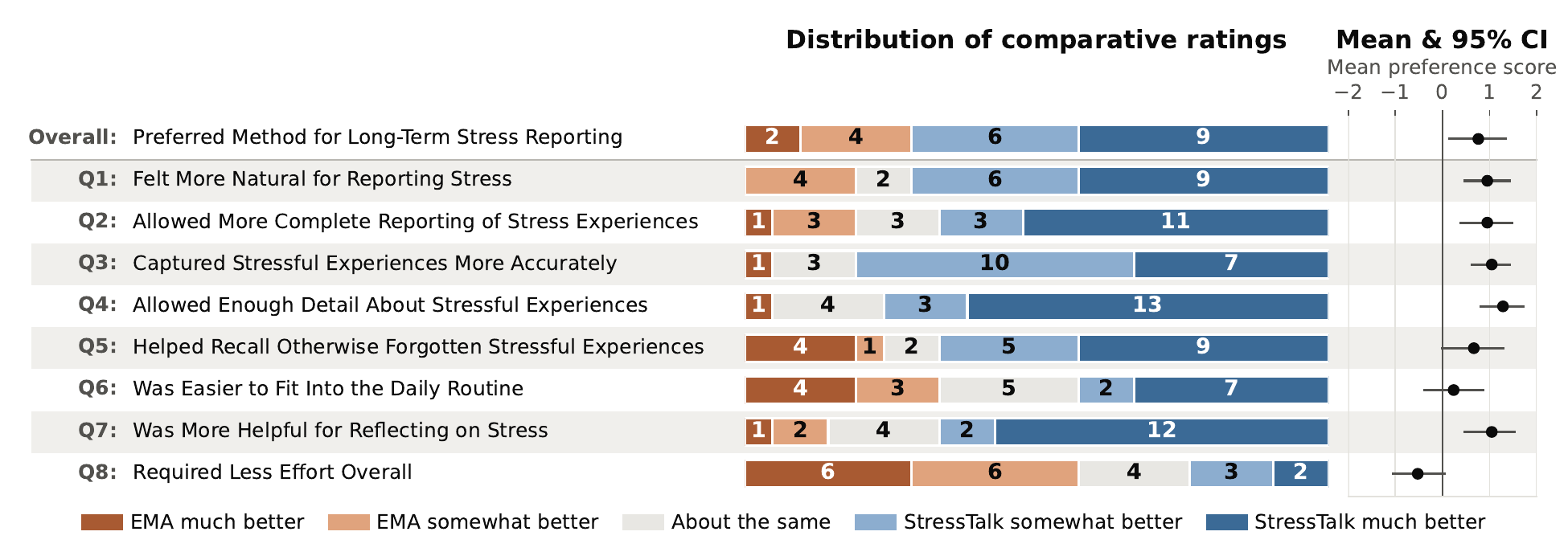}
    \caption{Exit-questionnaire comparisons of \sysname and EMA
    ($n = 21$).
    \textit{Overall} is preference for long-term stress self-reporting; the
    remaining items compare specific aspects of the two methods.
    \textbf{Left:} Five-point response distributions, with participant
    counts shown within segments.
    \textbf{Right:} Mean ratings on a $-2$ to $+2$ scale (positive values
    favor \sysname), with percentile bootstrap 95\% confidence intervals
    over participants (10,000 resamples).}
    \label{fig:comparative-ratings}
\end{figure}

In the exit questionnaire, 15 of 21 participants preferred \sysname for
long-term stress self-reporting, and most rated it as better for capturing
stressful experiences accurately (17 of 21) and in enough detail
(Figure~\ref{fig:comparative-ratings}).
Participants explained that the conversation let them report what had actually
happened, whereas with EMA they sometimes selected their usual response
even when it did not reflect their experience: \textit{``with the survey [...]
I would simply press the button that I usually press [...] even if I had a
stressful day, even if I had a stressful moment [...] But with the chatbot, I
could tell it more honestly''} (P12).
Most participants (14 of 21) rated \sysname as more helpful for recalling
stressful experiences they might otherwise have forgotten, although four
rated EMA as much better.
Twelve of 21 participants rated
EMA as requiring less effort.
Participants were more divided on which method fit better into their daily
routine: 9 of 21 favored \sysname, 7 favored EMA, and 5 rated them about
the same.
Preference for \sysname was numerically higher among participants who used
it second (9/11) than first (6/10), but this difference was not
statistically significant (exploratory two-sided Fisher's exact test,
$p = .36$).
The small sample does not rule out an order effect.

\subsection{Participants Felt Heard but Expected More from Conversational
Check-Ins (RQ3)}\seclabel{RQ3}

\noindent\fbox{%
  \begin{minipage}{\dimexpr\linewidth-2\fboxsep-2\fboxrule\relax}
    \textbf{Participants valued feeling heard and reflecting on their day,
    but wanted more control over the conversation and something useful
    in return for sharing.}

    \begin{itemize}
      \item Participants differed in how much conversation they wanted.
      Some found extended questioning tiring when already stressed,
      while others felt cut off when the CA ended the conversation.
      They wanted the option to keep check-ins brief or explore an
      experience further.
      \item Remembering and responding to what participants shared
      mattered to their willingness to elaborate. Some said that
      expecting the CA to forget discouraged fuller answers, or that
      receiving useful support or feedback would make them more
      willing to engage.
    \end{itemize}
  \end{minipage}%
}
\\

In this section, we present findings from the weekly interviews and exit
interviews, organized into four themes.

\subsubsection{Feeling heard and reflecting on daily experiences}

Most participants valued being able to describe what happened in their own
words, rather than mapping their experiences onto fixed response options EMA offered.
Many also described feeling heard and contrasted the CA's warmth with the
mechanical feel of EMA: \textit{``It was more like somebody was listening to
me from the other end [...] Like, the survey was much more robotical,
mechanical''} (P3).

Participants described reflecting on their daily experiences in both
conditions.
In conversational check-ins, reflection sometimes arose through the routine
of reviewing the day and sometimes through sensing-based cues that prompted
recall.
For some, conversational check-ins created a regular opportunity to
consider how the day had affected them.
P9, who did not journal, described the prospective and retrospective
check-ins as an exercise in reviewing plans and revisiting experiences:
\textit{``at the beginning of the day, I review what's going to happen,
and at the end of the day, I re-think about what happened and how it
affected me''}.
Reflection also involved articulating feelings that participants had
noticed but not fully expressed (P10), and attending to positive moments
alongside stressors (P9).

Sensing-based cues, such as the GPS trajectory map and the timestamps of
potential stress episodes, anchored reflection to specific experiences by
helping participants reconstruct what they had been doing and how they had
felt.
As P9 explained, the map was \textit{``like showing me a picture that I
recognize, and I can be like, oh, I was doing this at this time, and it
made me feel this and this''}.
Some described insights extending beyond individual events: P12 began
associating visits to the study hall with feeling stressed.
These effects varied: some participants reported little reflective benefit,
and for P1, reflection depended more on available time than on the
reporting method.

\subsubsection{Finding conversations formulaic, mentally taxing, or too personal}

Not all conversations felt like being heard.
Many participants felt the CA's responses were formulaic or found its
follow-up questions too many and too long.
P12 described the mismatch between her effort and the CA's response:
\textit{``I was trying to, like, explain my emotion more in detail, but it was
[...] just a standard answer instead of, like, being it very human-like. [...]
It's just sort of like a thing that collected all the information.''}
When participants were stressed, sick, or tired, extended follow-up questions
felt mentally taxing, and some withdrew or gave minimal answers.
As P18 explained, \textit{``whenever I talk about my stress, it was kind of
very long, and I\ldots{} as I'm already stretched, I don't want a long
conversation [...] so that was kind of annoying.''}
Many participants also set limits on what they disclosed, withholding topics
that felt too personal, such as family or romantic relationships (e.g., P4).
These boundaries also reflected the perceived audience: P4 felt more
identifiable to a small research team than to a general-purpose LLM.

\subsubsection{Mental models of the CA shaped expectations and responses to its limitations}

Most participants described a mental model of the CA, ranging from a
data-entry tool to a friend they could vent to.
Some formed these mental models by comparison with general-purpose LLMs;
P4, for example, found Claude more engaging and described the CA as more
like an interview.
These mental models shaped what participants expected from the CA and how
they responded to its limitations.
Many who saw the CA as a chatbot or data-collection tool accepted its
limitations: \textit{``I was not expecting the sort of empathy
Aspect, because I know I'm talking to a chatbot, but if I was, then I
would\ldots{} that would be disappointing for me''} (P9).
Others, whose mental models were closer to a companion or a
general-purpose LLM, were disappointed when the CA did not provide the
engagement or support they expected.
P12, who already shared her feelings with general-purpose LLMs, wanted to
continue discussing her experiences, but the CA ended the conversation:
\textit{``I tried to have more conversation with the chatbot, but it just
abruptly cut my conversation, so it was like, oh, it was, like, in your face
[...] I understand that it is programmed that way [...] but still, it was,
like, to my face, it was not very well received by me.''}

\subsubsection{Wanting check-ins that remember, adapt, and give back}

Participants requested better memory and more control over check-ins.
Some valued continuity between the prospective and retrospective check-ins
(P11), but many reported repeated questions or felt that the CA had
forgotten information they had already provided, and some explicitly asked
for better memory.
For P1, anticipated forgetting reduced the reason to elaborate:
\textit{``I feel like it's not gonna remember it anyway, so I'm just
[...] short''}.
Many wanted to initiate check-ins or adjust their timing, and others
reported stress that went unreported between prompts.
Many also wanted lower-effort input, such as voice or quick reactions, or
adjustable conversation depth, ranging from brief exchanges to
closer exploration of a salient event; P4, for example, suggested that
check-ins be short, \textit{``but with an option to like extend it if you
want''}.

Many participants also wanted support or advice in return for
reporting.
Requests also included feedback on participants' own experiences, such as
weekly summaries and comparisons of stress across settings (P1, P8).
P3 linked this directly to willingness to engage: \textit{``If the AI is
gonna, like, tell me how to navigate stuffs, then I would talk to it more,
because at the end of the day, I'm getting something back from it,
right?''}

\subsection{Post-Deployment Ablation Analysis of the Sensemaking Pipeline}\seclabel{ablation}
We conducted an offline ablation to examine how information from the prospective and retrospective check-ins influenced the multi-agent sensemaking pipeline.
Using 94 participant-days from 20 participants (454 potential stress episodes), we re-ran the pipeline after removing users' plans and expectations, past stress self-reports, or both (Supplementary Material, Section~S2).

With both sources of information, the pipeline labeled 17.4\% of episodes as \emph{Likely Stressed}, compared with 12.1\% without past stress self-reports, 6.2\% without plans and expectations, and 0\% with sensing data alone.
The absence of \emph{Likely Stressed} labels with sensing alone is consistent with the classification rule requiring evidence of a cognitive or emotional stressor.

On the subset of 39 participant-days with repeated runs,
removing check-in information changed 17.2--23.9\% of episode
labels, compared with 10.0--11.7\% between repeated runs of
the full pipeline with the same inputs.
These changes also affected the composition of episodes selected for retrospective review, although the expected number selected remained approximately three per day.
These findings show that information from both check-ins influenced the pipeline's stress labels and simulated episode selection. The ablation, however, does not establish whether these changes improve inference accuracy or the relevance of selected episodes. We provide the full evaluation, including additional analyses controlling for upstream agent outputs, in the Supplementary Material (Section~S2).

\section{Study 2: Expert Evaluation}\seclabel{study2}

To understand how stress self-reports collected through \sysname and EMA
support the interpretation of daily stress (RQ4), we interviewed six
domain experts who collect or analyze stress data in their research,
recruited through snowball sampling~\cite{noy_sampling_2008}.
We refer to the experts as E1--E6.
Three had backgrounds in psychological and clinical research, using life
stress interviews, structured diagnostic interviews, and EMA (E1, E3, E5), and three in sensing and modeling, working on
wearable stress detection, ubiquitous sensing for mental health, and
foundation models for sensing data (E2, E4, E6).
Each interview was conducted remotely over Zoom, lasted about an hour,
and was recorded and transcribed with the expert's consent.
After asking about their current practices for collecting and interpreting
stress data, we showed a dashboard with one EMA day and one \sysname day
from each of two Study~1 participants, together with sensing data and, for
the \sysname days, inferred activities and episode context
(Section~\ref{gloss}).
We selected participants whose two days each had at least six hours of
watch wear and included reports of a similar kind of stressor.
Experts then discussed how each format supported their understanding of
participants' stress experiences.
The first author inductively coded all six interview transcripts, and a
second researcher independently coded the same transcripts.
They then reviewed the codes together, resolving disagreements through
discussion until reaching consensus, to develop a shared codebook and
identify broader themes.
We report the themes related to self-reports and agent inferences.

\section{Study 2 Results}\seclabel{RQ4}

\noindent\fbox{%
  \begin{minipage}{\dimexpr\linewidth-2\fboxsep-2\fboxrule\relax}
    \textbf{Conversational reports helped experts understand how
    participants experienced stress, although experts sometimes interpreted
    the same description differently. Agent inference provided additional
    context but required careful review.}

    \begin{itemize}
      \item Participants' descriptions helped experts explain why stress
      changed even when an activity continued. Experts nevertheless
      differed on whether annoyance counted as stress and how to interpret
      momentary versus retrospective reports.
      \item Agent inference helped organize the day's context, but experts
      wanted its claims grounded in specific evidence. They noted that
      checking inferences that went beyond the evidence added work.
    \end{itemize}
  \end{minipage}%
}
\\

\subsection{Conversational Reports Gave Experts Context for Interpreting
Stress}

Experts valued conversational self-reports for supplying details they
otherwise had to infer: what had happened, what the participant found
stressful, and how the experience developed.
With EMA alone, interpreting the sensing data \textit{``requires, like, a
lot of guessing''} (E1).
E2 noted that the conversation was \textit{``moving to stressor as
well''}, which \textit{``will give us much more richer data to look at the
stress experience''}.
E1 found that the conversation added information even for the Case~2
participant, whose EMA responses were already detailed.

The reports also described how participants experienced stress.
E6 noted that the CA could \textit{``ask questions that are really specific
on what's the activities and what's their mood''}, which helped her
understand \textit{``Emotion change, and, like, surrounding context''}.
E1 valued learning that a participant had been moving around the office
while also feeling worried, and E4 found that the check-ins gave
\textit{``more fine-grained information about what this person was doing
at different points of the day''}.
E6 also felt that the exchanges offered insight into the participant's
\textit{``personality''}, pointing to how the participant described feeling
annoyed rather than stressed.
Her reading extended beyond reconstructing events to understanding how the
participant characterized their own experience.

E5 questioned how this richness arose.
She saw the CA's ability to probe \textit{``why they're feeling that
way''} as an advantage but considered validating a participant
\textit{``an active intervention for their feeling''}, and cautioned that a
follow-up using the word relaxing could make participants \textit{``more
likely to, like, respond with that exact word''}.

\subsection{Participants' Appraisals Helped Experts Interpret Changes in
Stress}

Experts used participants' descriptions to interpret why stress changed
even when the activity continued.
In one case, the participant set up experiments throughout the day and
reported stress in the morning but not later, after writing that they had
to compromise and work with what was working.
E1 read this as a change in appraisal rather than in the task:
\textit{``There definitely was like some sort of like. psychological or,
like, perceptual switch, like, when they accepted that, you know, they just
had to work with what was working, maybe the situation became less
stressful''}.
The accounts also exposed changes that a single episode-level label could
obscure.
When a participant reported feeling overwhelmed at the start of a task but
later felt okay, E6 asked whether the whole episode should carry one
label: \textit{``should we really label this as a stress?''}

The same description could also be interpreted differently by different
experts.
When a participant called an episode annoying rather than stressful, E2
deferred to that distinction (\textit{``ultimately, we have to go to with
what participants say''}), whereas E6 agreed with the pipeline's
\textit{Likely Stressed} label because annoyance is \textit{``also,
like\ldots{} negative emotion''}.
E2 illustrated why such judgments depend on the person: some people
\textit{``really enjoy working on''} deadlines, which is \textit{``highly
individually different, as well as even within person''}.

When participants reported also shaped how experts read their appraisals.
E3 favored EMA because participants answer \textit{``in the moment''},
whereas E4 would \textit{``trust a retrospective survey a little more than
even EMAs sometimes''}, because \textit{``That's when they would have had
some time to reflect''}.
E1 noted that appraisals may change once the outcome is known:
\textit{``If it works out, then it's fine. But in the moment, like, you
probably were experiencing some sort of stress''}.

\subsection{Agent Inference Helped Organize Daily Context but Required
Evidence and Review}\label{sec:rq4-inference}

Experts valued the agent's ability to bring multiple data streams into an
account of the day, while scrutinizing the evidence behind its activity
and stress inferences.
E1 appreciated that it reconstructed what might have happened during the
day, especially for students with variable schedules, and E5 valued how it
combined different data streams.
For E4, knowing \textit{``where they were at and what they were doing''}
exposed an assumption in his own reading of the data: \textit{``in the EMA,
I had implicitly tuned out all the points where they were doing physical
activity''}.

Experts were more cautious about inferences that went beyond the data.
E2 questioned inferring afternoon stress from a participant's morning
dread, because \textit{``Maybe their work turned out to be really
good''}.
E6 distinguished locations inferred from GPS, which she considered
reliable, from specific activities and well-being, which remained
\textit{``still really challenging''}, and wanted reasoning
\textit{``grounded to the specific evidence''}.
Such inferences also shifted work back to researchers: E5 saw
\textit{``likely focused on the heavy workload''} as \textit{``a jump''}
and noted that catching such inferences \textit{``takes more work from my
end''}, and E1 wanted someone to review the agent's reasoning even though
the agent reduced the manual labor of combining the data.

\subsection{Experts Saw Uses in Follow-Up Interviews, Context Extraction,
and Longer-Term Analysis}\label{sec:rq4-uses}

What experts found useful depended on how they conduct research.
Some saw the reports as material for follow-up.
E1, who interviews adolescents monthly, could use a log of stressful events
\textit{``to anchor, like, my conversation or interview with the
participant''}, and E3 wanted to follow up on EMA \textit{``to get more of
that contextual information''}.

Others saw the inferences as a way to organize and analyze data.
E4 envisioned using the output to inspect possible false positives and
false negatives, whereas E5 \textit{``wouldn't really need this information
in a dashboard''} but saw value in \textit{``data extraction''}, keeping the
inferred context, stress, and qualitative information as separate
variables.
E2 and E6 looked beyond single days: E2 wanted to see weekly routines,
such as a meeting on \textit{``Mondays at this time''}, and E6 was
interested in emotion and context at a \textit{``daily and weekly''} level
rather than at the level of individual episodes.

Experts also proposed combining brief assessments with conversation, such
as EMA prompts during the day followed by an evening check-in (E3) or a
conversational check-in triggered when sensing detects stress (E2).
E1 and E4 wanted the retrospective check-in to follow up on what
participants had anticipated in the morning, treating morning expectations
as topics for follow-up rather than as evidence of how the day unfolded.

\section{Discussion and Implications for Future Work}\seclabel{discussion}

Our findings highlight the value of participants' explanations for
interpreting daily stress, alongside the effort and expectations involved
in eliciting these accounts through conversation.
We discuss implications for incorporating ongoing human input
into sensing-based approaches to understanding daily stress,
balancing reporting detail with participant effort, and setting
expectations for conversational self-reporting.

\subsection{Ongoing Human Input for Understanding Daily
Stress}\seclabel{disc-understanding}

Sensing-guided conversations elicited stressors that participants had not
mentioned in their opening reflections.
Participants also reported stress during physiologically quiet periods
and periods with missing watch data, while many detected episodes were not
described as stressful (Section~\ref{sec:RQ1}).
Physiological responses that resemble stress can arise from physical
activity, emotions, sleep, or
medications~\cite{dunn_building_2025, wright_cardiovascular_2003, siegel_emotion_2018},
and subjective stress does not always show up in these
signals~\cite{weber_physiological_2022}.
These findings highlight the difficulty of understanding subjective stress
from sensing data alone.
In mobile sensing research, self-reports are commonly used to train and
evaluate stress-detection models~\cite{dai_comparing_2021, king_machine_2025}.
Given the ambiguity in physiological signals and differences in how people
experience stress across contexts and over time, however, human input may
also need to remain part of the sensing process after models are deployed.
Rather than relying on model predictions alone, systems that aim to
understand people's stress over time may need ongoing opportunities for
people to explain whether they felt stressed and what contributed to their
experiences.

Our findings also show why this input needs to go beyond confirming
whether an episode was stressful.
Participants reported similar kinds of activities and stressors in both
conditions, but conversational self-reports more often described their
appraisals, emotions, changes in stress over time, and coping
(Section~\ref{sec:RQ1}).
This difference is consistent with prior work showing that conversational
surveys and chatbot-based self-reporting elicit more informative responses
than form-based
surveys~\cite{xiao_tell_2020, wei_leveraging_2024, jacobsen_chatbots_2025}.
What conversational check-ins added lay less in which activities and
stressors participants reported than in \emph{how} they described the
stress.
This pattern fits the transactional model of stress, in which stress
depends on how people appraise a situation and their resources for coping,
and these appraisals can change as the situation unfolds~\cite{lazarus1984stress}.
Experts drew on these descriptions to identify what made an event
stressful, and participants' wording, distinctions between emotions such
as annoyance and stress, and accounts of changing appraisals gave experts
context for interpreting their responses (Section~\ref{sec:RQ4}).
Individual differences may thus appear not only in stress ratings but also
in how people name and explain their experiences.
Such information could also be useful for systems that aim to provide
personalized stress-management support, where understanding how someone
appraised and coped with a situation may help determine what support to
offer.
We did not evaluate whether these accounts improve stress-management
decisions or outcomes, however.
Greater descriptive richness should not be taken as evidence of greater
measurement accuracy: differences may also stem from response length,
follow-up questions, and how reports were coded~\cite{schwarz1999self}.

The need for ongoing human input also raises questions about which
experiences systems should ask about.
Our findings support using sensing to identify experiences to revisit
while retaining opportunities to report stress outside detected episodes.
This use of potential stress episodes as recall cues rather than stress
labels is consistent with context-assisted recall~\cite{rabbi_revibe_2019}
and day reconstruction methods~\cite{kahneman2004survey}.
Episode selection also determines which experiences receive attention in
the conversation.
Our heuristic selected episodes across three inferred stress labels, and
participants reported stress within each label (Section~\ref{sec:RQ1}).
\sysname also uses users' plans, expectations, and past self-reports to
inform subsequent inferences and check-ins.
Our post-deployment analysis (Section~\ref{sec:ablation}) showed that
these inputs influenced the pipeline's stress labels and the simulated
selection of episodes for retrospective review, although future work needs
to evaluate whether these changes improve subsequent inferences.
Experts treated sensing data and inferred context as hypotheses, and most
gave priority to what participants said when sources disagreed
(Section~\ref{sec:RQ4}), consistent with evidence that context shapes
whether physiological changes correspond to perceived
stress~\cite{mishra_investigating_2018}.
They were more receptive to inferred context grounded in specific
evidence, such as location from GPS, than to broader inferences about
stress or well-being (Section~\ref{sec:rq4-inference}).
Whether reports about uncertain episodes improve subsequent inferences, as
in active learning~\cite{krishnakumar_active_nodate}, also remains to be
evaluated.

Which combination of methods fits depends on what a study aims to
understand.
Experts disagreed on whether in-the-moment or retrospective reports were
more valid, mirroring the contrast between the reduced recall bias of
EMA~\cite{shiffman_ecological_2008} and the reflection that retrospective
reports allow~\cite{rabbi_revibe_2019}.
Momentary states, reflective interpretations, and event logs that anchor
later interviews may each call for a different combination of EMA prompts,
evening check-ins, and follow-up interviews.
What counts as useful also depends on research practice: the same reports
could anchor follow-up interviews, supply variables for analysis, or reveal
weekly patterns (Section~\ref{sec:rq4-uses}).

\paragraph{\textbf{Design implications.}}
Future sensing systems should provide opportunities for people to
interpret their experiences as their activities and contexts change over
time, rather than relying only on self-reports collected during model
development.
Conversational self-report systems could use inferred context to
formulate questions about specific experiences, while allowing users to
correct inferred details.
Question selection should balance model uncertainty with experiences that
users consider important (Section~\ref{sec:RQ3}), and include opportunities to discuss periods without detected episodes,
including periods with missing watch data, for which phone-derived context
and users' plans can still provide cues.
Follow-up questions should invite users' own descriptions without assuming
that an experience was stressful or suggesting how they should have felt.
These implications may extend to sensing systems that aim to detect,
understand, and support people during stress, although whether ongoing
human input improves stress detection or management remains to be
evaluated.

\subsection{Balancing Reporting Detail and Participant
Effort}\seclabel{disc-effort}

Providing opportunities for ongoing human input, however, does not mean asking people to explain every physiological change. Although conversational check-ins required more time and received higher
workload ratings, consistent with prior comparisons of open-ended and
closed-ended formats~\cite{connor_desai_comparing_2019}, 15 of 21 participants preferred them
for long-term stress self-reporting.
Reflection and feeling heard (Section~\ref{sec:RQ3}) may help explain why
some participants were willing to invest this effort,
suggesting that evaluations of self-report methods should consider
perceived value alongside workload.
Our study does not show that these experiences increased completion,
however, because the two methods also differed in the number, timing, and
response windows of reporting opportunities.
Prior work has proposed context-assisted evening recall as a less
disruptive alternative to frequent in-the-moment
prompts~\cite{rabbi_revibe_2019}; our findings extend this by showing that
participants valued fewer, predictable sessions even when each session was
longer and conversational.

The same reflection and follow-up that some participants found rewarding
became mentally taxing when they were stressed or tired, mirroring findings
that people are less receptive to prompts when busy or under
strain~\cite{murray_prompt-level_2023, tate_momentary_2024}.
This reflective effort differs from interaction friction.
Frustration was the only Raw TLX dimension that remained significantly
higher after correction.
Participants associated frustration with response delays and follow-up
questions about moments they considered unimportant
(Section~\ref{sec:RQ2}).
Improving response reliability and reducing delays may help reduce
interaction friction.

\paragraph{\textbf{Design implications.}}
Conversational reporting should allow users to adjust the depth of a
check-in, for example by skipping a question, giving a brief response, or
choosing an experience to discuss in more detail (Section~\ref{sec:RQ3}).
Systems could also support brief reports, similar to microinteraction
EMA~\cite{intille_ema_2016, ponnada_intensive_2022}, followed by optional
retrospective elaboration (Section~\ref{sec:RQ4}).
Reducing response delays and unnecessary follow-up questions may help
limit interaction burden while preserving opportunities for reflection.
Longer deployments are needed to examine whether such flexibility helps
sustain participation beyond the preferences expressed in this study.

\subsection{Setting Expectations for Conversational
Self-Reporting}\seclabel{disc-expectations}

How participants understood the CA shaped what they expected from it, how
they judged its responses, and whether elaborating felt worthwhile.
Prior work has documented a gap between users' expectations of
conversational agents and their actual capabilities~\cite{luger_like_2016}, and
has shown that familiarity with existing tools constrains how people use
LLM-based systems~\cite{zamfirescu-pereira_why_2023}.
Our findings show that general-purpose LLMs have become a reference point
for these mental models: some participants understood the CA as a
data-collection tool, whereas others expected continued conversation and
support.
The same scripted response could therefore be accepted as appropriate for
a tool or experienced as dismissive by someone expecting a companion.

Memory mattered not only for avoiding repeated questions, but also for
whether elaborating felt worthwhile: for P1, expecting the CA to forget
reduced the reason to elaborate (Section~\ref{sec:RQ3}).
Continuity could connect anticipated events with later accounts and carry
relevant context across days.
Willingness to disclose also depended on the topic and on who
participants believed would read their reports, such as a small research
team.
Prior work has shown that chatbots can elicit deep
self-disclosure~\cite{lee_i_2020}; in a research context, this perceived
audience may limit what participants share.

Participants valued opportunities to learn from their reports, including
summaries and comparisons of their own stress.
Reporting itself also offered value through reviewing the day,
articulating feelings, and noticing positive moments, whereas some
participants wanted support or advice (Section~\ref{sec:RQ3}).
This echoes long-standing findings in personal informatics that people
engage with self-tracking when they gain insight from it~\cite{li_stage-based_2010},
and suggests that a self-report system need not become an advice-giving
companion to offer participants something of value.

Offering support or advice, however, creates a tension between measurement
and support, because it may change what participants report, extending
concerns about measurement reactivity in self-monitoring and
EMA~\cite{konig2022systematic}.
Validating replies and leading follow-up questions may likewise shape what
participants report (Section~\ref{sec:RQ4}).

\paragraph{\textbf{Design implications.}}
Conversational self-report systems should explain whether their role is to
collect reports, support reflection, or provide advice, and make clear what
information they retain and who can access it.
When users request support beyond the system's role, the CA should
acknowledge the request, explain its limits, and point to appropriate
resources.
Summaries of users' own reports could provide value in return for their
effort; presenting them after report collection is one way to limit their
influence on later responses.

\section{Limitations}\seclabel{limitations}

Our study has several limitations.
First, our 21 participants were mostly young, technology-familiar
students, and more than half identified as Asian.
We also excluded people receiving psychiatric treatment.
These characteristics limit generalizability to other populations.

Second, each condition lasted three weeks, so novelty may have
influenced engagement and preferences.
Completion declined in the second condition, and we cannot clearly
separate fatigue from carryover effects.
Preferences for long-term reporting do not establish sustained use.

Third, the conditions differed in reporting frequency, timing, and
format, and EMA offered free text only in certain situations.
Researchers also encouraged some participants to elaborate during
weekly interviews, which may have increased how much they shared.
The comparison therefore does not isolate the effects of conversation,
retrospective timing, or sensing-derived cues.
Likewise, stressors reported after the opening reflection may reflect
additional questioning as well as recall cues.
Retrospective accounts may also be shaped by recall and by the CA's
wording.
Richer accounts do not necessarily indicate greater accuracy.
Future comparisons should include sensor-triggered EMA and other
context-assisted retrospective approaches.

Fourth, episode detection, inferred activities, and stress labels
have not undergone systematic, independent validation.
Errors may affect recall cues and episode selection.
Reports from physiologically quiet periods do not by themselves establish
detection failures.

Finally, six experts reviewed two cases, each pairing EMA and
\sysname self-reports from different dates.
The \sysname self-reports always appeared second and were the only ones
with inferred context.
We also inaccurately described the stress probability to three experts.
These factors may have influenced their assessments; the findings
describe interpretations and envisioned uses of the cases shown,
rather than use in practice.

\section{Conclusion}
\seclabel{conclusion}

We presented \sysname, a system that combines passive sensing,
inferred context, and LLM-based conversational check-ins for daily
stress self-reporting.
In a six-week deployment with 21 participants, conversational
check-ins captured similar kinds of activities and stressors as EMA
but more often described how participants appraised, felt about,
and coped with stress.
Despite requiring more time and imposing a higher workload, most
participants preferred conversational check-ins for long-term
self-reporting.
Our findings suggest that future conversational self-report systems
should use sensing-derived context to guide questions about specific
experiences, include opportunities to discuss periods without
detected episodes, and let users clarify the context and choose
how much to elaborate.

\bibliographystyle{ACM-Reference-Format}
\bibliography{bibs/local, bibs/stresstalk}


\begin{thebibliography}{101}

%%% the Web address.

\ifx \showCODEN    \undefined \def \showCODEN     #1{\unskip}     \fi
\ifx \showISBNx    \undefined \def \showISBNx     #1{\unskip}     \fi
\ifx \showISBNxiii \undefined \def \showISBNxiii  #1{\unskip}     \fi
\ifx \showISSN     \undefined \def \showISSN      #1{\unskip}     \fi
\ifx \showLCCN     \undefined \def \showLCCN      #1{\unskip}     \fi
\ifx \shownote     \undefined \def \shownote      #1{#1}          \fi
\ifx \showarticletitle \undefined \def \showarticletitle #1{#1}   \fi
\ifx \showURL      \undefined \def \showURL       {\relax}        \fi
% invisible to TeX
\providecommand\bibfield[2]{#2}
\providecommand\bibinfo[2]{#2}
\providecommand\natexlab[1]{#1}
\providecommand\showeprint[2][]{arXiv:#2}

\bibitem[Almeida(2005)]%
        {almeida_resilience_2005}
\bibfield{author}{\bibinfo{person}{David~M. Almeida}.}
  \bibinfo{year}{2005}\natexlab{}.
\newblock \showarticletitle{Resilience and {Vulnerability} to {Daily}
  {Stressors} {Assessed} via {Diary} {Methods}}.
\newblock \bibinfo{journal}{\emph{Current Directions in Psychological Science}}
  \bibinfo{volume}{14}, \bibinfo{number}{2} (\bibinfo{date}{April}
  \bibinfo{year}{2005}), \bibinfo{pages}{64--68}.
\newblock
\showISSN{0963-7214, 1467-8721}
\href{https://doi.org/10.1111/j.0963-7214.2005.00336.x}{doi:\nolinkurl{10.1111/j.0963-7214.2005.00336.x}}


\bibitem[Almeida et~al\mbox{.}(2002)]%
        {almeida_daily_2002}
\bibfield{author}{\bibinfo{person}{David~M. Almeida}, \bibinfo{person}{Elaine
  Wethington}, {and} \bibinfo{person}{Ronald~C. Kessler}.}
  \bibinfo{year}{2002}\natexlab{}.
\newblock \showarticletitle{The {Daily} {Inventory} of {Stressful} {Events}:
  {An} {Interview}-{Based} {Approach} for {Measuring} {Daily} {Stressors}}.
\newblock \bibinfo{journal}{\emph{Assessment}} \bibinfo{volume}{9},
  \bibinfo{number}{1} (\bibinfo{date}{March} \bibinfo{year}{2002}),
  \bibinfo{pages}{41--55}.
\newblock
\showISSN{1073-1911, 1552-3489}
\href{https://doi.org/10.1177/1073191102091006}{doi:\nolinkurl{10.1177/1073191102091006}}


\bibitem[Bangor et~al\mbox{.}(2008)]%
        {bangor2008empirical}
\bibfield{author}{\bibinfo{person}{Aaron Bangor}, \bibinfo{person}{Philip~T.
  Kortum}, {and} \bibinfo{person}{James~T. Miller}.}
  \bibinfo{year}{2008}\natexlab{}.
\newblock \showarticletitle{An Empirical Evaluation of the System Usability
  Scale}.
\newblock \bibinfo{journal}{\emph{International Journal of Human--Computer
  Interaction}} \bibinfo{volume}{24}, \bibinfo{number}{6}
  (\bibinfo{year}{2008}), \bibinfo{pages}{574--594}.
\newblock
\href{https://doi.org/10.1080/10447310802205776}{doi:\nolinkurl{10.1080/10447310802205776}}


\bibitem[Bemmann et~al\mbox{.}(2021)]%
        {bemmann_chatbots_nodate}
\bibfield{author}{\bibinfo{person}{Florian Bemmann}, \bibinfo{person}{Ramona
  Sch{\"o}del}, \bibinfo{person}{Niels Van~Berkel}, {and}
  \bibinfo{person}{Daniel Buschek}.} \bibinfo{year}{2021}\natexlab{}.
\newblock \showarticletitle{Chatbots for Experience Sampling - Initial
  Opportunities and Challenges}. In \bibinfo{booktitle}{\emph{IUI Workshops}}.
\newblock


\bibitem[Bolger et~al\mbox{.}(1989)]%
        {bolger_effects_nodate}
\bibfield{author}{\bibinfo{person}{Niall Bolger}, \bibinfo{person}{Anita
  DeLongis}, \bibinfo{person}{Ronald~C Kessler}, {and}
  \bibinfo{person}{Elizabeth~A Schilling}.} \bibinfo{year}{1989}\natexlab{}.
\newblock \showarticletitle{Effects of daily stress on negative mood}.
\newblock \bibinfo{journal}{\emph{Journal of Personality and Social
  Psychology}} \bibinfo{volume}{57}, \bibinfo{number}{5}
  (\bibinfo{year}{1989}), \bibinfo{pages}{808--818}.
\newblock


\bibitem[Braun and Clarke(2006)]%
        {braun_using_2006}
\bibfield{author}{\bibinfo{person}{Virginia Braun} {and}
  \bibinfo{person}{Victoria Clarke}.} \bibinfo{year}{2006}\natexlab{}.
\newblock \showarticletitle{Using thematic analysis in psychology}.
\newblock \bibinfo{journal}{\emph{Qualitative Research in Psychology}}
  \bibinfo{volume}{3}, \bibinfo{number}{2} (\bibinfo{date}{Jan.}
  \bibinfo{year}{2006}), \bibinfo{pages}{77--101}.
\newblock
\showISSN{1478-0887, 1478-0895}
\href{https://doi.org/10.1191/1478088706qp063oa}{doi:\nolinkurl{10.1191/1478088706qp063oa}}


\bibitem[Carter and Mankoff(2005)]%
        {carter_when_2005}
\bibfield{author}{\bibinfo{person}{Scott Carter} {and}
  \bibinfo{person}{Jennifer Mankoff}.} \bibinfo{year}{2005}\natexlab{}.
\newblock \showarticletitle{When participants do the capturing: the role of
  media in diary studies}. In \bibinfo{booktitle}{\emph{Proceedings of the
  SIGCHI Conference on Human Factors in Computing Systems}} (Portland, Oregon,
  USA) \emph{(\bibinfo{series}{CHI '05})}. \bibinfo{publisher}{Association for
  Computing Machinery}, \bibinfo{address}{New York, NY, USA},
  \bibinfo{pages}{899--908}.
\newblock
\showISBNx{1581139985}
\href{https://doi.org/10.1145/1054972.1055098}{doi:\nolinkurl{10.1145/1054972.1055098}}


\bibitem[Choi and Gutierrez-Osuna(2009)]%
        {choi_using_2009}
\bibfield{author}{\bibinfo{person}{Jongyoon Choi} {and}
  \bibinfo{person}{Ricardo Gutierrez-Osuna}.} \bibinfo{year}{2009}\natexlab{}.
\newblock \showarticletitle{Using {Heart} {Rate} {Monitors} to {Detect}
  {Mental} {Stress}}. In \bibinfo{booktitle}{\emph{2009 {Sixth} {International}
  {Workshop} on {Wearable} and {Implantable} {Body} {Sensor} {Networks}}}.
  \bibinfo{publisher}{IEEE}, \bibinfo{address}{Berkeley, CA},
  \bibinfo{pages}{219--223}.
\newblock
\showISBNx{978-0-7695-3644-6}
\href{https://doi.org/10.1109/BSN.2009.13}{doi:\nolinkurl{10.1109/BSN.2009.13}}


\bibitem[Choi(2024)]%
        {choi_utilizing_2024}
\bibfield{author}{\bibinfo{person}{Mona Choi}.}
  \bibinfo{year}{2024}\natexlab{}.
\newblock \showarticletitle{Utilizing ecological momentary assessment in
  nursing research}.
\newblock \bibinfo{journal}{\emph{Women's Health Nursing}}
  \bibinfo{volume}{30}, \bibinfo{number}{4} (\bibinfo{date}{Dec.}
  \bibinfo{year}{2024}), \bibinfo{pages}{259--264}.
\newblock
\showISSN{3022-7666, 3022-8247}
\href{https://doi.org/10.4069/whn.2024.12.14.1}{doi:\nolinkurl{10.4069/whn.2024.12.14.1}}


\bibitem[Choube et~al\mbox{.}(2025)]%
        {choube_gloss_2025}
\bibfield{author}{\bibinfo{person}{Akshat Choube}, \bibinfo{person}{Ha Le},
  \bibinfo{person}{Jiachen Li}, \bibinfo{person}{Kaixin Ji},
  \bibinfo{person}{Vedant~Das Swain}, {and} \bibinfo{person}{Varun Mishra}.}
  \bibinfo{year}{2025}\natexlab{}.
\newblock \showarticletitle{{GLOSS}: {Group} of {LLMs} for {Open}-ended
  {Sensemaking} of {Passive} {Sensing} {Data} for {Health} and {Wellbeing}}.
\newblock \bibinfo{journal}{\emph{Proceedings of the ACM on Interactive,
  Mobile, Wearable and Ubiquitous Technologies}} \bibinfo{volume}{9},
  \bibinfo{number}{3} (\bibinfo{date}{Sept.} \bibinfo{year}{2025}),
  \bibinfo{pages}{1--32}.
\newblock
\showISSN{2474-9567}
\href{https://doi.org/10.1145/3749474}{doi:\nolinkurl{10.1145/3749474}}


\bibitem[Cohen et~al\mbox{.}(1983)]%
        {cohen_global_1983}
\bibfield{author}{\bibinfo{person}{Sheldon Cohen}, \bibinfo{person}{Tom
  Kamarck}, {and} \bibinfo{person}{Robin Mermelstein}.}
  \bibinfo{year}{1983}\natexlab{}.
\newblock \showarticletitle{A {Global} {Measure} of {Perceived} {Stress}}.
\newblock \bibinfo{journal}{\emph{Journal of Health and Social Behavior}}
  \bibinfo{volume}{24}, \bibinfo{number}{4} (\bibinfo{date}{Dec.}
  \bibinfo{year}{1983}), \bibinfo{pages}{385}.
\newblock
\showISSN{00221465}
\href{https://doi.org/10.2307/2136404}{doi:\nolinkurl{10.2307/2136404}}


\bibitem[Connor~Desai and Reimers(2019)]%
        {connor_desai_comparing_2019}
\bibfield{author}{\bibinfo{person}{Saoirse Connor~Desai} {and}
  \bibinfo{person}{Stian Reimers}.} \bibinfo{year}{2019}\natexlab{}.
\newblock \showarticletitle{Comparing the use of open and closed questions for
  {Web}-based measures of the continued-influence effect}.
\newblock \bibinfo{journal}{\emph{Behavior Research Methods}}
  \bibinfo{volume}{51}, \bibinfo{number}{3} (\bibinfo{date}{June}
  \bibinfo{year}{2019}), \bibinfo{pages}{1426--1440}.
\newblock
\showISSN{1554-3528}
\href{https://doi.org/10.3758/s13428-018-1066-z}{doi:\nolinkurl{10.3758/s13428-018-1066-z}}


\bibitem[Cook et~al\mbox{.}(2025)]%
        {cook_understanding_2025}
\bibfield{author}{\bibinfo{person}{Diane Cook}, \bibinfo{person}{Aiden Walker},
  \bibinfo{person}{Bryan Minor}, \bibinfo{person}{Catherine Luna},
  \bibinfo{person}{Sarah Tomaszewski~Farias}, \bibinfo{person}{Lisa Wiese},
  \bibinfo{person}{Raven Weaver}, {and} \bibinfo{person}{Maureen
  Schmitter-Edgecombe}.} \bibinfo{year}{2025}\natexlab{}.
\newblock \showarticletitle{Understanding the {Relationship} {Between}
  {Ecological} {Momentary} {Assessment} {Methods}, {Sensed} {Behavior}, and
  {Responsiveness}: {Cross}-{Study} {Analysis}}.
\newblock \bibinfo{journal}{\emph{JMIR mHealth and uHealth}}
  \bibinfo{volume}{13} (\bibinfo{date}{April} \bibinfo{year}{2025}),
  \bibinfo{pages}{e57018--e57018}.
\newblock
\showISSN{2291-5222}
\href{https://doi.org/10.2196/57018}{doi:\nolinkurl{10.2196/57018}}


\bibitem[Cuadra et~al\mbox{.}(2024)]%
        {cuadra_digital_2024}
\bibfield{author}{\bibinfo{person}{Andrea Cuadra}, \bibinfo{person}{Justine
  Breuch}, \bibinfo{person}{Samantha Estrada}, \bibinfo{person}{David Ihim},
  \bibinfo{person}{Isabelle Hung}, \bibinfo{person}{Derek Askaryar},
  \bibinfo{person}{Marwan Hassanien}, \bibinfo{person}{Kristen~L. Fessele},
  {and} \bibinfo{person}{James~A. Landay}.} \bibinfo{year}{2024}\natexlab{}.
\newblock \showarticletitle{Digital {Forms} for {All}: {A} {Holistic}
  {Multimodal} {Large} {Language} {Model} {Agent} for {Health} {Data} {Entry}}.
\newblock \bibinfo{journal}{\emph{Proceedings of the ACM on Interactive,
  Mobile, Wearable and Ubiquitous Technologies}} \bibinfo{volume}{8},
  \bibinfo{number}{2} (\bibinfo{date}{May} \bibinfo{year}{2024}),
  \bibinfo{pages}{1--39}.
\newblock
\showISSN{2474-9567}
\href{https://doi.org/10.1145/3659624}{doi:\nolinkurl{10.1145/3659624}}


\bibitem[Dai et~al\mbox{.}(2021)]%
        {dai_comparing_2021}
\bibfield{author}{\bibinfo{person}{Ruixuan Dai}, \bibinfo{person}{Chenyang Lu},
  \bibinfo{person}{Linda Yun}, \bibinfo{person}{Eric Lenze},
  \bibinfo{person}{Michael Avidan}, {and} \bibinfo{person}{Thomas
  Kannampallil}.} \bibinfo{year}{2021}\natexlab{}.
\newblock \showarticletitle{Comparing stress prediction models using smartwatch
  physiological signals and participant self-reports}.
\newblock \bibinfo{journal}{\emph{Computer Methods and Programs in
  Biomedicine}}  \bibinfo{volume}{208} (\bibinfo{date}{Sept.}
  \bibinfo{year}{2021}), \bibinfo{pages}{106207}.
\newblock
\showISSN{01692607}
\href{https://doi.org/10.1016/j.cmpb.2021.106207}{doi:\nolinkurl{10.1016/j.cmpb.2021.106207}}


\bibitem[Dart et~al\mbox{.}(2002)]%
        {dart2002gender}
\bibfield{author}{\bibinfo{person}{Anthony~M Dart}, \bibinfo{person}{Xiao-Jun
  Du}, {and} \bibinfo{person}{Bronwyn~A Kingwell}.}
  \bibinfo{year}{2002}\natexlab{}.
\newblock \showarticletitle{Gender, sex hormones and autonomic nervous control
  of the cardiovascular system}.
\newblock \bibinfo{journal}{\emph{Cardiovascular Research}}
  \bibinfo{volume}{53}, \bibinfo{number}{3} (\bibinfo{year}{2002}),
  \bibinfo{pages}{678--687}.
\newblock
\showISSN{0008-6363}
\href{https://doi.org/10.1016/S0008-6363(01)00508-9}{doi:\nolinkurl{10.1016/S0008-6363(01)00508-9}}


\bibitem[Degroote et~al\mbox{.}(2020)]%
        {degroote_content_2020}
\bibfield{author}{\bibinfo{person}{L. Degroote}, \bibinfo{person}{A. DeSmet},
  \bibinfo{person}{I. De~Bourdeaudhuij}, \bibinfo{person}{D. Van~Dyck}, {and}
  \bibinfo{person}{G. Crombez}.} \bibinfo{year}{2020}\natexlab{}.
\newblock \showarticletitle{Content validity and methodological considerations
  in ecological momentary assessment studies on physical activity and sedentary
  behaviour: a systematic review}.
\newblock \bibinfo{journal}{\emph{International Journal of Behavioral Nutrition
  and Physical Activity}} \bibinfo{volume}{17}, \bibinfo{number}{1}
  (\bibinfo{date}{Dec.} \bibinfo{year}{2020}), \bibinfo{pages}{35}.
\newblock
\showISSN{1479-5868}
\href{https://doi.org/10.1186/s12966-020-00932-9}{doi:\nolinkurl{10.1186/s12966-020-00932-9}}


\bibitem[Delobelle et~al\mbox{.}(2025)]%
        {delobelle_sensor-triggered_2025}
\bibfield{author}{\bibinfo{person}{Julie Delobelle}, \bibinfo{person}{Elien
  Lebuf}, \bibinfo{person}{Sofie Compernolle}, \bibinfo{person}{Tomas
  Vetrovsky}, \bibinfo{person}{Jelle Van~Cauwenberg}, \bibinfo{person}{Richard
  Cimler}, \bibinfo{person}{Jitka Kuhnova}, {and} \bibinfo{person}{Delfien
  Van~Dyck}.} \bibinfo{year}{2025}\natexlab{}.
\newblock \showarticletitle{Sensor-triggered ecological momentary assessment in
  physical activity and sedentary behaviour research among {Belgian}
  community-dwelling elderly: lessons learnt from intensive longitudinal
  studies}.
\newblock \bibinfo{journal}{\emph{BMJ Open}} \bibinfo{volume}{15},
  \bibinfo{number}{4} (\bibinfo{date}{April} \bibinfo{year}{2025}),
  \bibinfo{pages}{e096327}.
\newblock
\showISSN{2044-6055, 2044-6055}
\href{https://doi.org/10.1136/bmjopen-2024-096327}{doi:\nolinkurl{10.1136/bmjopen-2024-096327}}


\bibitem[Doherty et~al\mbox{.}(2020)]%
        {doherty_design_2020}
\bibfield{author}{\bibinfo{person}{Kevin Doherty}, \bibinfo{person}{Andreas
  Balaskas}, {and} \bibinfo{person}{Gavin Doherty}.}
  \bibinfo{year}{2020}\natexlab{}.
\newblock \showarticletitle{The {Design} of {Ecological} {Momentary}
  {Assessment} {Technologies}}.
\newblock \bibinfo{journal}{\emph{Interacting with Computers}}
  \bibinfo{volume}{32}, \bibinfo{number}{3} (\bibinfo{date}{May}
  \bibinfo{year}{2020}), \bibinfo{pages}{257--278}.
\newblock
\showISSN{0953-5438, 1873-7951}
\href{https://doi.org/10.1093/iwcomp/iwaa019}{doi:\nolinkurl{10.1093/iwcomp/iwaa019}}


\bibitem[Dunn et~al\mbox{.}(2025)]%
        {dunn_building_2025}
\bibfield{author}{\bibinfo{person}{Jessilyn Dunn}, \bibinfo{person}{Varun
  Mishra}, \bibinfo{person}{Md~Mobashir~Hasan Shandhi},
  \bibinfo{person}{Hayoung Jeong}, \bibinfo{person}{Natasha Yamane},
  \bibinfo{person}{Yuna Watanabe}, \bibinfo{person}{Bill Chen}, {and}
  \bibinfo{person}{Matthew~S. Goodwin}.} \bibinfo{year}{2025}\natexlab{}.
\newblock \showarticletitle{Building an open-source community to enhance
  autonomic nervous system signal analysis: {DBDP}-autonomic}.
\newblock \bibinfo{journal}{\emph{Frontiers in Digital Health}}
  \bibinfo{volume}{6} (\bibinfo{date}{Jan.} \bibinfo{year}{2025}),
  \bibinfo{pages}{1467424}.
\newblock
\showISSN{2673-253X}
\href{https://doi.org/10.3389/fdgth.2024.1467424}{doi:\nolinkurl{10.3389/fdgth.2024.1467424}}


\bibitem[Fang et~al\mbox{.}(2024)]%
        {fang_physiollm_2024}
\bibfield{author}{\bibinfo{person}{Cathy~Mengying Fang},
  \bibinfo{person}{Valdemar Danry}, \bibinfo{person}{Nathan Whitmore},
  \bibinfo{person}{Andria Bao}, \bibinfo{person}{Andrew Hutchison},
  \bibinfo{person}{Cayden Pierce}, {and} \bibinfo{person}{Pattie Maes}.}
  \bibinfo{year}{2024}\natexlab{}.
\newblock \showarticletitle{{PhysioLLM}: {Supporting} {Personalized} {Health}
  {Insights} with {Wearables} and {Large} {Language} {Models}}. In
  \bibinfo{booktitle}{\emph{2024 {IEEE} {EMBS} {International} {Conference} on
  {Biomedical} and {Health} {Informatics} ({BHI})}}. \bibinfo{publisher}{IEEE},
  \bibinfo{address}{Houston, TX, USA}, \bibinfo{pages}{1--8}.
\newblock
\showISBNx{979-8-3503-5155-2}
\href{https://doi.org/10.1109/BHI62660.2024.10913781}{doi:\nolinkurl{10.1109/BHI62660.2024.10913781}}


\bibitem[Felix et~al\mbox{.}(2019)]%
        {felix_mobile_2019}
\bibfield{author}{\bibinfo{person}{Ivan~R Felix}, \bibinfo{person}{Luis~A
  Castro}, \bibinfo{person}{Luis-Felipe Rodriguez}, {and}
  \bibinfo{person}{Oresti Banos}.} \bibinfo{year}{2019}\natexlab{}.
\newblock \showarticletitle{Mobile sensing for behavioral research: {A}
  component-based approach for rapid deployment of sensing campaigns}.
\newblock \bibinfo{journal}{\emph{International Journal of Distributed Sensor
  Networks}} \bibinfo{volume}{15}, \bibinfo{number}{9} (\bibinfo{date}{Sept.}
  \bibinfo{year}{2019}), \bibinfo{pages}{155014771987418}.
\newblock
\showISSN{1550-1477, 1550-1477}
\href{https://doi.org/10.1177/1550147719874186}{doi:\nolinkurl{10.1177/1550147719874186}}


\bibitem[Frison and Eggermont(2015)]%
        {frison_impact_2015}
\bibfield{author}{\bibinfo{person}{Eline Frison} {and} \bibinfo{person}{Steven
  Eggermont}.} \bibinfo{year}{2015}\natexlab{}.
\newblock \showarticletitle{The impact of daily stress on adolescents’
  depressed mood: {The} role of social support seeking through {Facebook}}.
\newblock \bibinfo{journal}{\emph{Computers in Human Behavior}}
  \bibinfo{volume}{44} (\bibinfo{date}{March} \bibinfo{year}{2015}),
  \bibinfo{pages}{315--325}.
\newblock
\showISSN{07475632}
\href{https://doi.org/10.1016/j.chb.2014.11.070}{doi:\nolinkurl{10.1016/j.chb.2014.11.070}}


\bibitem[Gjoreski et~al\mbox{.}(2016)]%
        {gjoreski_continuous_2016}
\bibfield{author}{\bibinfo{person}{Martin Gjoreski}, \bibinfo{person}{Hristijan
  Gjoreski}, \bibinfo{person}{Mitja Luštrek}, {and} \bibinfo{person}{Matjaž
  Gams}.} \bibinfo{year}{2016}\natexlab{}.
\newblock \showarticletitle{Continuous stress detection using a wrist device:
  in laboratory and real life}. In \bibinfo{booktitle}{\emph{Proceedings of the
  2016 {ACM} {International} {Joint} {Conference} on {Pervasive} and
  {Ubiquitous} {Computing}: {Adjunct}}}. \bibinfo{publisher}{ACM},
  \bibinfo{address}{Heidelberg Germany}, \bibinfo{pages}{1185--1193}.
\newblock
\showISBNx{978-1-4503-4462-3}
\href{https://doi.org/10.1145/2968219.2968306}{doi:\nolinkurl{10.1145/2968219.2968306}}


\bibitem[Goldstein and Uchida(2016)]%
        {goldstein_comparative_2016}
\bibfield{author}{\bibinfo{person}{Markus Goldstein} {and}
  \bibinfo{person}{Seiichi Uchida}.} \bibinfo{year}{2016}\natexlab{}.
\newblock \showarticletitle{A {Comparative} {Evaluation} of {Unsupervised}
  {Anomaly} {Detection} {Algorithms} for {Multivariate} {Data}}.
\newblock \bibinfo{journal}{\emph{PLOS ONE}} \bibinfo{volume}{11},
  \bibinfo{number}{4} (\bibinfo{date}{April} \bibinfo{year}{2016}),
  \bibinfo{pages}{e0152173}.
\newblock
\showISSN{1932-6203}
\href{https://doi.org/10.1371/journal.pone.0152173}{doi:\nolinkurl{10.1371/journal.pone.0152173}}


\bibitem[Haag et~al\mbox{.}(2025)]%
        {haag_last_2025}
\bibfield{author}{\bibinfo{person}{David Haag}, \bibinfo{person}{Devender
  Kumar}, \bibinfo{person}{Sebastian Gruber}, \bibinfo{person}{Dominik~P.
  Hofer}, \bibinfo{person}{Mahdi Sareban}, \bibinfo{person}{Gunnar Treff},
  \bibinfo{person}{Josef Niebauer}, \bibinfo{person}{Christopher~N Bull},
  \bibinfo{person}{Albrecht Schmidt}, {and} \bibinfo{person}{Jan~David
  Smeddinck}.} \bibinfo{year}{2025}\natexlab{}.
\newblock \showarticletitle{The {Last} {JITAI}? {Exploring} {Large} {Language}
  {Models} for {Issuing} {Just}-in-{Time} {Adaptive} {Interventions}:
  {Fostering} {Physical} {Activity} in a {Prospective} {Cardiac}
  {Rehabilitation} {Setting}}. In \bibinfo{booktitle}{\emph{Proceedings of the
  2025 {CHI} {Conference} on {Human} {Factors} in {Computing} {Systems}}}.
  \bibinfo{publisher}{ACM}, \bibinfo{address}{Yokohama Japan},
  \bibinfo{pages}{1--18}.
\newblock
\showISBNx{979-8-4007-1394-1}
\href{https://doi.org/10.1145/3706598.3713307}{doi:\nolinkurl{10.1145/3706598.3713307}}


\bibitem[Hart(2006)]%
        {hart2006nasa}
\bibfield{author}{\bibinfo{person}{Sandra~G Hart}.}
  \bibinfo{year}{2006}\natexlab{}.
\newblock \showarticletitle{NASA-Task Load Index (NASA-TLX); 20 Years Later}.
  In \bibinfo{booktitle}{\emph{Proceedings of the Human Factors and Ergonomics
  Society Annual Meeting}}, Vol.~\bibinfo{volume}{50}. \bibinfo{publisher}{SAGE
  Publications}, \bibinfo{address}{Los Angeles, CA}, \bibinfo{pages}{904--908}.
\newblock
\href{https://doi.org/10.1177/154193120605000909}{doi:\nolinkurl{10.1177/154193120605000909}}


\bibitem[Hernandez et~al\mbox{.}(2021)]%
        {hernandez_understanding_2021}
\bibfield{author}{\bibinfo{person}{Raymond Hernandez},
  \bibinfo{person}{Elizabeth~A. Pyatak}, \bibinfo{person}{Cheryl L.~P. Vigen},
  \bibinfo{person}{Haomiao Jin}, \bibinfo{person}{Stefan Schneider},
  \bibinfo{person}{Donna Spruijt-Metz}, {and} \bibinfo{person}{Shawn~C. Roll}.}
  \bibinfo{year}{2021}\natexlab{}.
\newblock \showarticletitle{Understanding {Worker} {Well}-{Being} {Relative} to
  {High}-{Workload} and {Recovery} {Activities} across a {Whole} {Day}: {Pilot}
  {Testing} an {Ecological} {Momentary} {Assessment} {Technique}}.
\newblock \bibinfo{journal}{\emph{International Journal of Environmental
  Research and Public Health}} \bibinfo{volume}{18}, \bibinfo{number}{19}
  (\bibinfo{date}{Oct.} \bibinfo{year}{2021}), \bibinfo{pages}{10354}.
\newblock
\showISSN{1660-4601}
\href{https://doi.org/10.3390/ijerph181910354}{doi:\nolinkurl{10.3390/ijerph181910354}}


\bibitem[Hoddø~Bakås et~al\mbox{.}(2025)]%
        {hoddo_bakas_dual_2025}
\bibfield{author}{\bibinfo{person}{Sigrid Hoddø~Bakås},
  \bibinfo{person}{Mikołaj~P. Woźniak}, \bibinfo{person}{Jo Herstad},
  \bibinfo{person}{Paweł~W. Woźniak}, {and} \bibinfo{person}{Jasmin Niess}.}
  \bibinfo{year}{2025}\natexlab{}.
\newblock \showarticletitle{The {Dual} {Model} for {Everyday} {Stress}
  {Technology}: {Understanding} the {Lived} {Experience} of {Data}-{Driven}
  {Stress}}. In \bibinfo{booktitle}{\emph{Proceedings of the 2025 {CHI}
  {Conference} on {Human} {Factors} in {Computing} {Systems}}}.
  \bibinfo{publisher}{ACM}, \bibinfo{address}{Yokohama Japan},
  \bibinfo{pages}{1--18}.
\newblock
\showISBNx{979-8-4007-1394-1}
\href{https://doi.org/10.1145/3706598.3713174}{doi:\nolinkurl{10.1145/3706598.3713174}}


\bibitem[Holm(1979)]%
        {holm_simple_1979}
\bibfield{author}{\bibinfo{person}{Sture Holm}.}
  \bibinfo{year}{1979}\natexlab{}.
\newblock \showarticletitle{A {Simple} {Sequentially} {Rejective} {Multiple}
  {Test} {Procedure}}.
\newblock \bibinfo{journal}{\emph{Scandinavian Journal of Statistics}}
  \bibinfo{volume}{6}, \bibinfo{number}{2} (\bibinfo{year}{1979}),
  \bibinfo{pages}{65--70}.
\newblock
\urldef\tempurl%
\url{http://www.jstor.org/stable/4615733}
\showURL{%
\tempurl}


\bibitem[Hovsepian et~al\mbox{.}(2015)]%
        {hovsepian_cstress_2015}
\bibfield{author}{\bibinfo{person}{Karen Hovsepian}, \bibinfo{person}{Mustafa
  al'Absi}, \bibinfo{person}{Emre Ertin}, \bibinfo{person}{Thomas Kamarck},
  \bibinfo{person}{Motohiro Nakajima}, {and} \bibinfo{person}{Santosh Kumar}.}
  \bibinfo{year}{2015}\natexlab{}.
\newblock \showarticletitle{{cStress}: towards a gold standard for continuous
  stress assessment in the mobile environment}. In
  \bibinfo{booktitle}{\emph{Proceedings of the 2015 {ACM} {International}
  {Joint} {Conference} on {Pervasive} and {Ubiquitous} {Computing}}}.
  \bibinfo{publisher}{ACM}, \bibinfo{address}{Osaka Japan},
  \bibinfo{pages}{493--504}.
\newblock
\showISBNx{978-1-4503-3574-4}
\href{https://doi.org/10.1145/2750858.2807526}{doi:\nolinkurl{10.1145/2750858.2807526}}


\bibitem[Intille et~al\mbox{.}(2016)]%
        {intille_ema_2016}
\bibfield{author}{\bibinfo{person}{Stephen Intille}, \bibinfo{person}{Caitlin
  Haynes}, \bibinfo{person}{Dharam Maniar}, \bibinfo{person}{Aditya Ponnada},
  {and} \bibinfo{person}{Justin Manjourides}.} \bibinfo{year}{2016}\natexlab{}.
\newblock \showarticletitle{$\mu${EMA}: {Microinteraction}-based ecological
  momentary assessment ({EMA}) using a smartwatch}. In
  \bibinfo{booktitle}{\emph{Proceedings of the 2016 {ACM} {International}
  {Joint} {Conference} on {Pervasive} and {Ubiquitous} {Computing}}}.
  \bibinfo{publisher}{ACM}, \bibinfo{address}{Heidelberg Germany},
  \bibinfo{pages}{1124--1128}.
\newblock
\showISBNx{978-1-4503-4461-6}
\href{https://doi.org/10.1145/2971648.2971717}{doi:\nolinkurl{10.1145/2971648.2971717}}


\bibitem[Jacobsen et~al\mbox{.}(2025)]%
        {jacobsen_chatbots_2025}
\bibfield{author}{\bibinfo{person}{Rune~Møberg Jacobsen},
  \bibinfo{person}{Samuel~Rhys Cox}, \bibinfo{person}{Carla~F. Griggio}, {and}
  \bibinfo{person}{Niels Van~Berkel}.} \bibinfo{year}{2025}\natexlab{}.
\newblock \showarticletitle{Chatbots for {Data} {Collection} in {Surveys}: {A}
  {Comparison} of {Four} {Theory}-{Based} {Interview} {Probes}}. In
  \bibinfo{booktitle}{\emph{Proceedings of the 2025 {CHI} {Conference} on
  {Human} {Factors} in {Computing} {Systems}}}. \bibinfo{publisher}{ACM},
  \bibinfo{address}{Yokohama Japan}, \bibinfo{pages}{1--21}.
\newblock
\showISBNx{979-8-4007-1394-1}
\href{https://doi.org/10.1145/3706598.3714128}{doi:\nolinkurl{10.1145/3706598.3714128}}


\bibitem[Ji et~al\mbox{.}(2024)]%
        {ji_hargpt_2024}
\bibfield{author}{\bibinfo{person}{Sijie Ji}, \bibinfo{person}{Xinzhe Zheng},
  {and} \bibinfo{person}{Chenshu Wu}.} \bibinfo{year}{2024}\natexlab{}.
\newblock \showarticletitle{{HARGPT}: {Are} {LLMs} {Zero}-{Shot} {Human}
  {Activity} {Recognizers}?}. In \bibinfo{booktitle}{\emph{2024 {IEEE}
  {International} {Workshop} on {Foundation} {Models} for {Cyber}-{Physical}
  {Systems} \& {Internet} of {Things} ({FMSys})}}. \bibinfo{publisher}{IEEE},
  \bibinfo{address}{Hong Kong, Hong Kong}, \bibinfo{pages}{38--43}.
\newblock
\showISBNx{979-8-3503-6345-6}
\href{https://doi.org/10.1109/FMSys62467.2024.00011}{doi:\nolinkurl{10.1109/FMSys62467.2024.00011}}


\bibitem[Kahana(2012)]%
        {kahana2012foundations}
\bibfield{author}{\bibinfo{person}{Michael~Jacob Kahana}.}
  \bibinfo{year}{2012}\natexlab{}.
\newblock \bibinfo{booktitle}{\emph{Foundations of human memory}}.
\newblock \bibinfo{publisher}{OUP USA}.
\newblock


\bibitem[Kahneman et~al\mbox{.}(2004)]%
        {kahneman2004survey}
\bibfield{author}{\bibinfo{person}{Daniel Kahneman}, \bibinfo{person}{Alan~B
  Krueger}, \bibinfo{person}{David~A Schkade}, \bibinfo{person}{Norbert
  Schwarz}, {and} \bibinfo{person}{Arthur~A Stone}.}
  \bibinfo{year}{2004}\natexlab{}.
\newblock \showarticletitle{A survey method for characterizing daily life
  experience: The day reconstruction method}.
\newblock \bibinfo{journal}{\emph{Science}} \bibinfo{volume}{306},
  \bibinfo{number}{5702} (\bibinfo{year}{2004}), \bibinfo{pages}{1776--1780}.
\newblock
\href{https://doi.org/10.1126/science.1103572}{doi:\nolinkurl{10.1126/science.1103572}}


\bibitem[Kim et~al\mbox{.}(2018)]%
        {kim_stress_2018}
\bibfield{author}{\bibinfo{person}{Hye-Geum Kim}, \bibinfo{person}{Eun-Jin
  Cheon}, \bibinfo{person}{Dai-Seg Bai}, \bibinfo{person}{Young~Hwan Lee},
  {and} \bibinfo{person}{Bon-Hoon Koo}.} \bibinfo{year}{2018}\natexlab{}.
\newblock \showarticletitle{Stress and {Heart} {Rate} {Variability}: {A}
  {Meta}-{Analysis} and {Review} of the {Literature}}.
\newblock \bibinfo{journal}{\emph{Psychiatry Investigation}}
  \bibinfo{volume}{15}, \bibinfo{number}{3} (\bibinfo{date}{March}
  \bibinfo{year}{2018}), \bibinfo{pages}{235--245}.
\newblock
\showISSN{1738-3684, 1976-3026}
\href{https://doi.org/10.30773/pi.2017.08.17}{doi:\nolinkurl{10.30773/pi.2017.08.17}}


\bibitem[Kim et~al\mbox{.}(2026)]%
        {kim_when_2026}
\bibfield{author}{\bibinfo{person}{Jeonghyun Kim}, \bibinfo{person}{Yugyeong
  Jung}, \bibinfo{person}{Junmo Lee}, \bibinfo{person}{Kwangyoung Lee},
  \bibinfo{person}{Hwajung Hong}, {and} \bibinfo{person}{Uichin Lee}.}
  \bibinfo{year}{2026}\natexlab{}.
\newblock \showarticletitle{When {Feeling} and {Physiology} {Diverge}:
  {Understanding} {Dual}-{Indicator} {Stress} {Sensemaking} and
  {Micro}-{Interventions} in an {Emotional}-{Labor} {Workplace}}.
\newblock \bibinfo{journal}{\emph{Proceedings of the ACM on Interactive,
  Mobile, Wearable and Ubiquitous Technologies}} \bibinfo{volume}{10},
  \bibinfo{number}{2} (\bibinfo{date}{June} \bibinfo{year}{2026}),
  \bibinfo{pages}{1--46}.
\newblock
\showISSN{2474-9567}
\href{https://doi.org/10.1145/3810198}{doi:\nolinkurl{10.1145/3810198}}


\bibitem[Kim et~al\mbox{.}(2024)]%
        {kim_health-llm_2024}
\bibfield{author}{\bibinfo{person}{Yubin Kim}, \bibinfo{person}{Xuhai Xu},
  \bibinfo{person}{Daniel McDuff}, \bibinfo{person}{Cynthia Breazeal}, {and}
  \bibinfo{person}{Hae~Won Park}.} \bibinfo{year}{2024}\natexlab{}.
\newblock \showarticletitle{Health-LLM: Large Language Models for Health
  Prediction via Wearable Sensor Data}. In
  \bibinfo{booktitle}{\emph{Proceedings of the fifth Conference on Health,
  Inference, and Learning}} \emph{(\bibinfo{series}{Proceedings of Machine
  Learning Research}, Vol.~\bibinfo{volume}{248})}. \bibinfo{publisher}{PMLR},
  \bibinfo{pages}{522--539}.
\newblock
\urldef\tempurl%
\url{https://proceedings.mlr.press/v248/kim24b.html}
\showURL{%
\tempurl}


\bibitem[King et~al\mbox{.}(2025)]%
        {king_machine_2025}
\bibfield{author}{\bibinfo{person}{Zachary~D. King}, \bibinfo{person}{Maryam
  Khalid}, \bibinfo{person}{Han Yu}, \bibinfo{person}{Kei Shibuya},
  \bibinfo{person}{Khadija Zanna}, \bibinfo{person}{Marzieh Majd},
  \bibinfo{person}{Ryan~L. Brown}, \bibinfo{person}{Yufei Shen},
  \bibinfo{person}{Thomas Vaessen}, \bibinfo{person}{George Kypriotakis},
  \bibinfo{person}{Christopher~P. Fagundes}, {and} \bibinfo{person}{Akane
  Sano}.} \bibinfo{year}{2025}\natexlab{}.
\newblock \bibinfo{title}{Machine {Learning}-based {Context}-{Aware} {EMAs}:
  {An} {Offline} {Feasibility} {Study}}.
\newblock
\href{https://doi.org/10.48550/arXiv.2506.15834}{doi:\nolinkurl{10.48550/arXiv.2506.15834}}
\newblock
\shownote{arXiv:2506.15834 [cs]}.


\bibitem[K{\"o}nig et~al\mbox{.}(2022)]%
        {konig2022systematic}
\bibfield{author}{\bibinfo{person}{Laura~M K{\"o}nig}, \bibinfo{person}{Anila
  Allmeta}, \bibinfo{person}{Nora Christlein}, \bibinfo{person}{Miranda
  Van~Emmenis}, {and} \bibinfo{person}{Stephen Sutton}.}
  \bibinfo{year}{2022}\natexlab{}.
\newblock \showarticletitle{A systematic review and meta-analysis of studies of
  reactivity to digital in-the-moment measurement of health behaviour}.
\newblock \bibinfo{journal}{\emph{Health Psychology Review}}
  \bibinfo{volume}{16}, \bibinfo{number}{4} (\bibinfo{year}{2022}),
  \bibinfo{pages}{551--575}.
\newblock
\href{https://doi.org/10.1080/17437199.2022.2047096}{doi:\nolinkurl{10.1080/17437199.2022.2047096}}


\bibitem[Krishnakumar(2007)]%
        {krishnakumar_active_nodate}
\bibfield{author}{\bibinfo{person}{Anita Krishnakumar}.}
  \bibinfo{year}{2007}\natexlab{}.
\newblock \bibinfo{booktitle}{\emph{Active learning literature survey}}.
\newblock \bibinfo{type}{{T}echnical {R}eport}.
  \bibinfo{institution}{University of California, Santa Cruz}.
\newblock


\bibitem[Lazarus and Folkman(1984)]%
        {lazarus1984stress}
\bibfield{author}{\bibinfo{person}{Richard~S Lazarus} {and}
  \bibinfo{person}{Susan Folkman}.} \bibinfo{year}{1984}\natexlab{}.
\newblock \bibinfo{booktitle}{\emph{Stress, Appraisal, and Coping}}.
\newblock \bibinfo{publisher}{Springer}, \bibinfo{address}{New York}.
\newblock


\bibitem[Le et~al\mbox{.}(2026)]%
        {le_multi-agent_2025}
\bibfield{author}{\bibinfo{person}{Ha Le}, \bibinfo{person}{Akshat Choube},
  \bibinfo{person}{Vedant Das~Swain}, \bibinfo{person}{Varun Mishra}, {and}
  \bibinfo{person}{Stephen Intille}.} \bibinfo{year}{2026}\natexlab{}.
\newblock \showarticletitle{A Multi-Agent LLM Network for Suggesting and
  Correcting Human Activity and Posture Annotations}. In
  \bibinfo{booktitle}{\emph{Companion of the 2025 ACM International Joint
  Conference on Pervasive and Ubiquitous Computing}} (Espoo, Finland)
  \emph{(\bibinfo{series}{UbiComp Companion '25})}.
  \bibinfo{publisher}{Association for Computing Machinery},
  \bibinfo{address}{New York, NY, USA}, \bibinfo{pages}{877--884}.
\newblock
\showISBNx{9798400714771}
\href{https://doi.org/10.1145/3714394.3756185}{doi:\nolinkurl{10.1145/3714394.3756185}}


\bibitem[Le et~al\mbox{.}(2025)]%
        {le_context-assisted_2025}
\bibfield{author}{\bibinfo{person}{Ha Le}, \bibinfo{person}{Veronika Potter},
  \bibinfo{person}{Akshat Choube}, \bibinfo{person}{Rithika Lakshminarayanan},
  \bibinfo{person}{Varun Mishra}, {and} \bibinfo{person}{Stephen Intille}.}
  \bibinfo{year}{2025}\natexlab{}.
\newblock \showarticletitle{A {Context}-{Assisted}, {Semi}-{Automated}
  {Activity} {Recall} {Interface} {Allowing} {Uncertainty}}.
\newblock \bibinfo{journal}{\emph{Proceedings of the ACM on Interactive,
  Mobile, Wearable and Ubiquitous Technologies}} \bibinfo{volume}{9},
  \bibinfo{number}{4} (\bibinfo{date}{Dec.} \bibinfo{year}{2025}),
  \bibinfo{pages}{1--34}.
\newblock
\showISSN{2474-9567}
\href{https://doi.org/10.1145/3770710}{doi:\nolinkurl{10.1145/3770710}}


\bibitem[Lee et~al\mbox{.}(2020)]%
        {lee_i_2020}
\bibfield{author}{\bibinfo{person}{Yi-Chieh Lee}, \bibinfo{person}{Naomi
  Yamashita}, \bibinfo{person}{Yun Huang}, {and} \bibinfo{person}{Wai Fu}.}
  \bibinfo{year}{2020}\natexlab{}.
\newblock \showarticletitle{"{I} {Hear} {You}, {I} {Feel} {You}": {Encouraging}
  {Deep} {Self}-disclosure through a {Chatbot}}. In
  \bibinfo{booktitle}{\emph{Proceedings of the 2020 {CHI} {Conference} on
  {Human} {Factors} in {Computing} {Systems}}}. \bibinfo{publisher}{ACM},
  \bibinfo{address}{Honolulu HI USA}, \bibinfo{pages}{1--12}.
\newblock
\showISBNx{978-1-4503-6708-0}
\href{https://doi.org/10.1145/3313831.3376175}{doi:\nolinkurl{10.1145/3313831.3376175}}


\bibitem[Li et~al\mbox{.}(2024)]%
        {li_beyond_2024}
\bibfield{author}{\bibinfo{person}{Brenna Li}, \bibinfo{person}{Ofek Gross},
  \bibinfo{person}{Noah Crampton}, \bibinfo{person}{Mamta Kapoor},
  \bibinfo{person}{Saba Tauseef}, \bibinfo{person}{Mohit Jain},
  \bibinfo{person}{Khai~N. Truong}, {and} \bibinfo{person}{Alex Mariakakis}.}
  \bibinfo{year}{2024}\natexlab{}.
\newblock \showarticletitle{Beyond the {Waiting} {Room}: {Patient}'s
  {Perspectives} on the {Conversational} {Nuances} of {Pre}-{Consultation}
  {Chatbots}}. In \bibinfo{booktitle}{\emph{Proceedings of the {CHI}
  {Conference} on {Human} {Factors} in {Computing} {Systems}}}.
  \bibinfo{publisher}{ACM}, \bibinfo{address}{Honolulu HI USA},
  \bibinfo{pages}{1--24}.
\newblock
\showISBNx{979-8-4007-0330-0}
\href{https://doi.org/10.1145/3613904.3641913}{doi:\nolinkurl{10.1145/3613904.3641913}}


\bibitem[Li et~al\mbox{.}(2025)]%
        {li_comparative_2025}
\bibfield{author}{\bibinfo{person}{Brenna Li}, \bibinfo{person}{Saba Tauseef},
  \bibinfo{person}{Khai~N. Truong}, {and} \bibinfo{person}{Alex Mariakakis}.}
  \bibinfo{year}{2025}\natexlab{}.
\newblock \showarticletitle{A {Comparative} {Analysis} of {Information}
  {Gathering} by {Chatbots}, {Questionnaires}, and {Humans} in {Clinical}
  {Pre}-{Consultation}}. In \bibinfo{booktitle}{\emph{Proceedings of the 2025
  {CHI} {Conference} on {Human} {Factors} in {Computing} {Systems}}}.
  \bibinfo{publisher}{ACM}, \bibinfo{address}{Yokohama Japan},
  \bibinfo{pages}{1--17}.
\newblock
\showISBNx{979-8-4007-1394-1}
\href{https://doi.org/10.1145/3706598.3713613}{doi:\nolinkurl{10.1145/3706598.3713613}}


\bibitem[Li et~al\mbox{.}(2010)]%
        {li_stage-based_2010}
\bibfield{author}{\bibinfo{person}{Ian Li}, \bibinfo{person}{Anind Dey}, {and}
  \bibinfo{person}{Jodi Forlizzi}.} \bibinfo{year}{2010}\natexlab{}.
\newblock \showarticletitle{A stage-based model of personal informatics
  systems}. In \bibinfo{booktitle}{\emph{Proceedings of the SIGCHI Conference
  on Human Factors in Computing Systems}} (Atlanta, Georgia, USA)
  \emph{(\bibinfo{series}{CHI '10})}. \bibinfo{publisher}{Association for
  Computing Machinery}, \bibinfo{address}{New York, NY, USA},
  \bibinfo{pages}{557--566}.
\newblock
\showISBNx{9781605589299}
\href{https://doi.org/10.1145/1753326.1753409}{doi:\nolinkurl{10.1145/1753326.1753409}}


\bibitem[Lim et~al\mbox{.}(2024)]%
        {lim_exploring_2024}
\bibfield{author}{\bibinfo{person}{Jieun Lim}, \bibinfo{person}{Youngji Koh},
  \bibinfo{person}{Auk Kim}, {and} \bibinfo{person}{Uichin Lee}.}
  \bibinfo{year}{2024}\natexlab{}.
\newblock \showarticletitle{Exploring {Context}-{Aware} {Mental} {Health}
  {Self}-{Tracking} {Using} {Multimodal} {Smart} {Speakers} in {Home}
  {Environments}}. In \bibinfo{booktitle}{\emph{Proceedings of the {CHI}
  {Conference} on {Human} {Factors} in {Computing} {Systems}}}.
  \bibinfo{publisher}{ACM}, \bibinfo{address}{Honolulu HI USA},
  \bibinfo{pages}{1--18}.
\newblock
\showISBNx{9798400703300}
\href{https://doi.org/10.1145/3613904.3642846}{doi:\nolinkurl{10.1145/3613904.3642846}}


\bibitem[Luger and Sellen(2016)]%
        {luger_like_2016}
\bibfield{author}{\bibinfo{person}{Ewa Luger} {and} \bibinfo{person}{Abigail
  Sellen}.} \bibinfo{year}{2016}\natexlab{}.
\newblock \showarticletitle{"{Like} {Having} a {Really} {Bad} {PA}": {The}
  {Gulf} between {User} {Expectation} and {Experience} of {Conversational}
  {Agents}}. In \bibinfo{booktitle}{\emph{Proceedings of the 2016 {CHI}
  {Conference} on {Human} {Factors} in {Computing} {Systems}}}.
  \bibinfo{publisher}{ACM}, \bibinfo{address}{San Jose California USA},
  \bibinfo{pages}{5286--5297}.
\newblock
\showISBNx{978-1-4503-3362-7}
\href{https://doi.org/10.1145/2858036.2858288}{doi:\nolinkurl{10.1145/2858036.2858288}}


\bibitem[Luo et~al\mbox{.}(2024)]%
        {luo_dynamic_2024}
\bibfield{author}{\bibinfo{person}{Yunfei Luo}, \bibinfo{person}{Iman Deznabi},
  \bibinfo{person}{Abhinav Shaw}, \bibinfo{person}{Natcha Simsiri},
  \bibinfo{person}{Tauhidur Rahman}, {and} \bibinfo{person}{Madalina Fiterau}.}
  \bibinfo{year}{2024}\natexlab{}.
\newblock \showarticletitle{Dynamic clustering via branched deep learning
  enhances personalization of stress prediction from mobile sensor data}.
\newblock \bibinfo{journal}{\emph{Scientific Reports}} \bibinfo{volume}{14},
  \bibinfo{number}{1} (\bibinfo{date}{March} \bibinfo{year}{2024}),
  \bibinfo{pages}{6631}.
\newblock
\showISSN{2045-2322}
\href{https://doi.org/10.1038/s41598-024-56674-2}{doi:\nolinkurl{10.1038/s41598-024-56674-2}}


\bibitem[Meegahapola et~al\mbox{.}(2026)]%
        {meegahapola_stress_2026}
\bibfield{author}{\bibinfo{person}{Lakmal Meegahapola}, \bibinfo{person}{Marios
  Constantinides}, \bibinfo{person}{Zoran Radivojevic},
  \bibinfo{person}{Hongwei Li}, \bibinfo{person}{Michael Eggleston}, {and}
  \bibinfo{person}{Daniele Quercia}.} \bibinfo{year}{2026}\natexlab{}.
\newblock \showarticletitle{Stress {Mindset} {Matters}: {Rethinking} {Mental}
  {Stress} {Detection} with {Multimodal} {Wearable} {Sensors}}. In
  \bibinfo{booktitle}{\emph{Proceedings of the 2026 {CHI} {Conference} on
  {Human} {Factors} in {Computing} {Systems}}}. \bibinfo{publisher}{ACM},
  \bibinfo{address}{Barcelona Spain}, \bibinfo{pages}{1--26}.
\newblock
\showISBNx{979-8-4007-2278-3}
\href{https://doi.org/10.1145/3772318.3791340}{doi:\nolinkurl{10.1145/3772318.3791340}}


\bibitem[Mengelkoch et~al\mbox{.}(2023)]%
        {mengelkoch_using_2023}
\bibfield{author}{\bibinfo{person}{Summer Mengelkoch},
  \bibinfo{person}{Daniel~P. Moriarity}, \bibinfo{person}{Anne~Marie Novak},
  \bibinfo{person}{Michael~P. Snyder}, \bibinfo{person}{George~M. Slavich},
  {and} \bibinfo{person}{Shahar Lev-Ari}.} \bibinfo{year}{2023}\natexlab{}.
\newblock \showarticletitle{Using {Ecological} {Momentary} {Assessments} to
  {Study} {How} {Daily} {Fluctuations} in {Psychological} {States} {Impact}
  {Stress}, {Well}-{Being}, and {Health}}.
\newblock \bibinfo{journal}{\emph{Journal of Clinical Medicine}}
  \bibinfo{volume}{13}, \bibinfo{number}{1} (\bibinfo{date}{Dec.}
  \bibinfo{year}{2023}), \bibinfo{pages}{24}.
\newblock
\showISSN{2077-0383}
\href{https://doi.org/10.3390/jcm13010024}{doi:\nolinkurl{10.3390/jcm13010024}}


\bibitem[Merrill et~al\mbox{.}(2026)]%
        {merrill_transforming_2026}
\bibfield{author}{\bibinfo{person}{Mike~A. Merrill}, \bibinfo{person}{Akshay
  Paruchuri}, \bibinfo{person}{Naghmeh Rezaei}, \bibinfo{person}{Geza Kovacs},
  \bibinfo{person}{Javier Perez}, \bibinfo{person}{Yun Liu},
  \bibinfo{person}{Erik Schenck}, \bibinfo{person}{Nova Hammerquist},
  \bibinfo{person}{Jake Sunshine}, \bibinfo{person}{Shyam Tailor},
  \bibinfo{person}{Kumar Ayush}, \bibinfo{person}{Hao-Wei Su},
  \bibinfo{person}{Qian He}, \bibinfo{person}{Cory~Y. McLean},
  \bibinfo{person}{Mark Malhotra}, \bibinfo{person}{Shwetak Patel},
  \bibinfo{person}{Jiening Zhan}, \bibinfo{person}{Tim Althoff},
  \bibinfo{person}{Daniel McDuff}, {and} \bibinfo{person}{Xin Liu}.}
  \bibinfo{year}{2026}\natexlab{}.
\newblock \showarticletitle{Transforming wearable data into personal health
  insights using large language model agents}.
\newblock \bibinfo{journal}{\emph{Nature Communications}} \bibinfo{volume}{17},
  \bibinfo{number}{1} (\bibinfo{date}{Jan.} \bibinfo{year}{2026}),
  \bibinfo{pages}{1143}.
\newblock
\showISSN{2041-1723}
\href{https://doi.org/10.1038/s41467-025-67922-y}{doi:\nolinkurl{10.1038/s41467-025-67922-y}}


\bibitem[Mishra et~al\mbox{.}(2018)]%
        {mishra_investigating_2018}
\bibfield{author}{\bibinfo{person}{Varun Mishra}, \bibinfo{person}{Tian Hao},
  \bibinfo{person}{Si Sun}, \bibinfo{person}{Kimberly~N. Walter},
  \bibinfo{person}{Marion~J. Ball}, \bibinfo{person}{Ching-Hua Chen}, {and}
  \bibinfo{person}{Xinxin Zhu}.} \bibinfo{year}{2018}\natexlab{}.
\newblock \showarticletitle{Investigating the {Role} of {Context} in
  {Perceived} {Stress} {Detection} in the {Wild}}. In
  \bibinfo{booktitle}{\emph{Proceedings of the 2018 {ACM} {International}
  {Joint} {Conference} and 2018 {International} {Symposium} on {Pervasive} and
  {Ubiquitous} {Computing} and {Wearable} {Computers}}}.
  \bibinfo{publisher}{ACM}, \bibinfo{address}{Singapore Singapore},
  \bibinfo{pages}{1708--1716}.
\newblock
\showISBNx{978-1-4503-5966-5}
\href{https://doi.org/10.1145/3267305.3267537}{doi:\nolinkurl{10.1145/3267305.3267537}}


\bibitem[Mishra et~al\mbox{.}(2020a)]%
        {mishra:continuous-stress}
\bibfield{author}{\bibinfo{person}{Varun Mishra}, \bibinfo{person}{Gunnar
  Pope}, \bibinfo{person}{Sarah Lord}, \bibinfo{person}{Stephanie Lewia},
  \bibinfo{person}{Byron Lowens}, \bibinfo{person}{Kelly Caine},
  \bibinfo{person}{Sougata Sen}, \bibinfo{person}{Ryan Halter}, {and}
  \bibinfo{person}{David Kotz}.} \bibinfo{year}{2020}\natexlab{a}.
\newblock \showarticletitle{Continuous {Detection} of {Physiological} {Stress}
  with {Commodity} {Hardware}}.
\newblock \bibinfo{journal}{\emph{ACM Transactions on Computing for Healthcare
  (HEALTH)}} \bibinfo{volume}{1}, \bibinfo{number}{2} (\bibinfo{date}{April}
  \bibinfo{year}{2020}), \bibinfo{pages}{1--30}.
\newblock
\showISSN{2691-1957}
\href{https://doi.org/10.1145/3361562}{doi:\nolinkurl{10.1145/3361562}}


\bibitem[Mishra et~al\mbox{.}(2020b)]%
        {mishra_evaluating_2020}
\bibfield{author}{\bibinfo{person}{Varun Mishra}, \bibinfo{person}{Sougata
  Sen}, \bibinfo{person}{Grace Chen}, \bibinfo{person}{Tian Hao},
  \bibinfo{person}{Jeffrey Rogers}, \bibinfo{person}{Ching-Hua Chen}, {and}
  \bibinfo{person}{David Kotz}.} \bibinfo{year}{2020}\natexlab{b}.
\newblock \showarticletitle{Evaluating the {Reproducibility} of {Physiological}
  {Stress} {Detection} {Models}}.
\newblock \bibinfo{journal}{\emph{Proceedings of the ACM on Interactive,
  Mobile, Wearable and Ubiquitous Technologies}} \bibinfo{volume}{4},
  \bibinfo{number}{4} (\bibinfo{date}{Dec.} \bibinfo{year}{2020}),
  \bibinfo{pages}{1--29}.
\newblock
\showISSN{2474-9567}
\href{https://doi.org/10.1145/3432220}{doi:\nolinkurl{10.1145/3432220}}


\bibitem[Moodithaya and Avadhany(2012)]%
        {moodithaya_gender_2012}
\bibfield{author}{\bibinfo{person}{Shailaja Moodithaya} {and}
  \bibinfo{person}{Sandhya~T. Avadhany}.} \bibinfo{year}{2012}\natexlab{}.
\newblock \showarticletitle{Gender {Differences} in {Age}-{Related} {Changes}
  in {Cardiac} {Autonomic} {Nervous} {Function}}.
\newblock \bibinfo{journal}{\emph{Journal of Aging Research}}
  \bibinfo{volume}{2012} (\bibinfo{year}{2012}), \bibinfo{pages}{1--7}.
\newblock
\showISSN{2090-2204, 2090-2212}
\href{https://doi.org/10.1155/2012/679345}{doi:\nolinkurl{10.1155/2012/679345}}


\bibitem[Murray et~al\mbox{.}(2023a)]%
        {murray_prompt-level_2023}
\bibfield{author}{\bibinfo{person}{Aja~Louise Murray}, \bibinfo{person}{Ruth
  Brown}, \bibinfo{person}{Xinxin Zhu}, \bibinfo{person}{Lydia~Gabriela
  Speyer}, \bibinfo{person}{Yi Yang}, \bibinfo{person}{Zhouni Xiao},
  \bibinfo{person}{Denis Ribeaud}, {and} \bibinfo{person}{Manuel Eisner}.}
  \bibinfo{year}{2023}\natexlab{a}.
\newblock \showarticletitle{Prompt-level predictors of compliance in an
  ecological momentary assessment study of young adults' mental health}.
\newblock \bibinfo{journal}{\emph{Journal of Affective Disorders}}
  \bibinfo{volume}{322} (\bibinfo{date}{Feb.} \bibinfo{year}{2023}),
  \bibinfo{pages}{125--131}.
\newblock
\showISSN{01650327}
\href{https://doi.org/10.1016/j.jad.2022.11.014}{doi:\nolinkurl{10.1016/j.jad.2022.11.014}}


\bibitem[Murray et~al\mbox{.}(2023b)]%
        {murray_psychometric_2023}
\bibfield{author}{\bibinfo{person}{Aja~Louise Murray}, \bibinfo{person}{Zhouni
  Xiao}, \bibinfo{person}{Xinxin Zhu}, \bibinfo{person}{Lydia~Gabriela Speyer},
  \bibinfo{person}{Yi Yang}, \bibinfo{person}{Ruth~Harriet Brown},
  \bibinfo{person}{Laura Katus}, \bibinfo{person}{Manuel Eisner}, {and}
  \bibinfo{person}{Denis Ribeaud}.} \bibinfo{year}{2023}\natexlab{b}.
\newblock \showarticletitle{Psychometric evaluation of an adapted version of
  the perceived stress scale for ecological momentary assessment research}.
\newblock \bibinfo{journal}{\emph{Stress and Health}} \bibinfo{volume}{39},
  \bibinfo{number}{4} (\bibinfo{date}{Oct.} \bibinfo{year}{2023}),
  \bibinfo{pages}{841--853}.
\newblock
\showISSN{1532-3005, 1532-2998}
\href{https://doi.org/10.1002/smi.3229}{doi:\nolinkurl{10.1002/smi.3229}}


\bibitem[Nepal et~al\mbox{.}(2024a)]%
        {nepal_contextual_2024}
\bibfield{author}{\bibinfo{person}{Subigya Nepal}, \bibinfo{person}{Arvind
  Pillai}, \bibinfo{person}{William Campbell}, \bibinfo{person}{Talie
  Massachi}, \bibinfo{person}{Eunsol~Soul Choi}, \bibinfo{person}{Xuhai Xu},
  \bibinfo{person}{Joanna Kuc}, \bibinfo{person}{Jeremy~F Huckins},
  \bibinfo{person}{Jason Holden}, \bibinfo{person}{Colin Depp},
  \bibinfo{person}{Nicholas Jacobson}, \bibinfo{person}{Mary~P Czerwinski},
  \bibinfo{person}{Eric Granholm}, {and} \bibinfo{person}{Andrew Campbell}.}
  \bibinfo{year}{2024}\natexlab{a}.
\newblock \showarticletitle{Contextual {AI} {Journaling}: {Integrating} {LLM}
  and {Time} {Series} {Behavioral} {Sensing} {Technology} to {Promote}
  {Self}-{Reflection} and {Well}-being using the {MindScape} {App}}. In
  \bibinfo{booktitle}{\emph{Extended {Abstracts} of the {CHI} {Conference} on
  {Human} {Factors} in {Computing} {Systems}}}. \bibinfo{publisher}{ACM},
  \bibinfo{address}{Honolulu HI USA}, \bibinfo{pages}{1--8}.
\newblock
\showISBNx{979-8-4007-0331-7}
\href{https://doi.org/10.1145/3613905.3650767}{doi:\nolinkurl{10.1145/3613905.3650767}}


\bibitem[Nepal et~al\mbox{.}(2024b)]%
        {nepal_mindscape_2024}
\bibfield{author}{\bibinfo{person}{Subigya Nepal}, \bibinfo{person}{Arvind
  Pillai}, \bibinfo{person}{William Campbell}, \bibinfo{person}{Talie
  Massachi}, \bibinfo{person}{Michael~V. Heinz}, \bibinfo{person}{Ashmita
  Kunwar}, \bibinfo{person}{Eunsol~Soul Choi}, \bibinfo{person}{Xuhai Xu},
  \bibinfo{person}{Joanna Kuc}, \bibinfo{person}{Jeremy~F. Huckins},
  \bibinfo{person}{Jason Holden}, \bibinfo{person}{Sarah~M. Preum},
  \bibinfo{person}{Colin Depp}, \bibinfo{person}{Nicholas Jacobson},
  \bibinfo{person}{Mary~P. Czerwinski}, \bibinfo{person}{Eric Granholm}, {and}
  \bibinfo{person}{Andrew~T. Campbell}.} \bibinfo{year}{2024}\natexlab{b}.
\newblock \showarticletitle{{MindScape} {Study}: {Integrating} {LLM} and
  {Behavioral} {Sensing} for {Personalized} {AI}-{Driven} {Journaling}
  {Experiences}}.
\newblock \bibinfo{journal}{\emph{Proceedings of the ACM on Interactive,
  Mobile, Wearable and Ubiquitous Technologies}} \bibinfo{volume}{8},
  \bibinfo{number}{4} (\bibinfo{date}{Nov.} \bibinfo{year}{2024}),
  \bibinfo{pages}{1--44}.
\newblock
\showISSN{2474-9567}
\href{https://doi.org/10.1145/3699761}{doi:\nolinkurl{10.1145/3699761}}


\bibitem[Neupane et~al\mbox{.}(2025)]%
        {neupane_wearable_2025}
\bibfield{author}{\bibinfo{person}{Sameer Neupane}, \bibinfo{person}{Poorvesh
  Dongre}, \bibinfo{person}{Denis Gracanin}, {and} \bibinfo{person}{Santosh
  Kumar}.} \bibinfo{year}{2025}\natexlab{}.
\newblock \showarticletitle{Wearable Meets LLM for Stress Management: A
  Duoethnographic Study Integrating Wearable-Triggered Stressors and LLM
  Chatbots for Personalized Interventions}. In
  \bibinfo{booktitle}{\emph{Proceedings of the Extended Abstracts of the CHI
  Conference on Human Factors in Computing Systems}} (Yokohama, Japan)
  \emph{(\bibinfo{series}{CHI EA '25})}. \bibinfo{publisher}{Association for
  Computing Machinery}, \bibinfo{address}{New York, NY, USA}, Article
  \bibinfo{articleno}{588}, \bibinfo{numpages}{8}~pages.
\newblock
\showISBNx{9798400713958}
\href{https://doi.org/10.1145/3706599.3720197}{doi:\nolinkurl{10.1145/3706599.3720197}}


\bibitem[Neupane et~al\mbox{.}(2024)]%
        {neupane_momentary_2024}
\bibfield{author}{\bibinfo{person}{Sameer Neupane}, \bibinfo{person}{Mithun
  Saha}, \bibinfo{person}{Nasir Ali}, \bibinfo{person}{Timothy Hnat},
  \bibinfo{person}{Shahin~Alan Samiei}, \bibinfo{person}{Anandatirtha
  Nandugudi}, \bibinfo{person}{David~M. Almeida}, {and}
  \bibinfo{person}{Santosh Kumar}.} \bibinfo{year}{2024}\natexlab{}.
\newblock \showarticletitle{Momentary {Stressor} {Logging} and {Reflective}
  {Visualizations}: {Implications} for {Stress} {Management} with {Wearables}}.
  In \bibinfo{booktitle}{\emph{Proceedings of the {CHI} {Conference} on {Human}
  {Factors} in {Computing} {Systems}}}. \bibinfo{publisher}{ACM},
  \bibinfo{address}{Honolulu HI USA}, \bibinfo{pages}{1--19}.
\newblock
\showISBNx{979-8-4007-0330-0}
\href{https://doi.org/10.1145/3613904.3642662}{doi:\nolinkurl{10.1145/3613904.3642662}}


\bibitem[Noy(2008)]%
        {noy_sampling_2008}
\bibfield{author}{\bibinfo{person}{Chaim Noy}.}
  \bibinfo{year}{2008}\natexlab{}.
\newblock \showarticletitle{Sampling {Knowledge}: {The} {Hermeneutics} of
  {Snowball} {Sampling} in {Qualitative} {Research}}.
\newblock \bibinfo{journal}{\emph{International Journal of Social Research
  Methodology}} \bibinfo{volume}{11}, \bibinfo{number}{4} (\bibinfo{date}{Oct.}
  \bibinfo{year}{2008}), \bibinfo{pages}{327--344}.
\newblock
\showISSN{1364-5579, 1464-5300}
\href{https://doi.org/10.1080/13645570701401305}{doi:\nolinkurl{10.1080/13645570701401305}}


\bibitem[Ouyang and Srivastava(2024)]%
        {ouyang_llmsense_2024}
\bibfield{author}{\bibinfo{person}{Xiaomin Ouyang} {and} \bibinfo{person}{Mani
  Srivastava}.} \bibinfo{year}{2024}\natexlab{}.
\newblock \showarticletitle{{LLMSense}: {Harnessing} {LLMs} for {High}-level
  {Reasoning} {Over} {Spatiotemporal} {Sensor} {Traces}}. In
  \bibinfo{booktitle}{\emph{2024 {IEEE} 3rd {Workshop} on {Machine} {Learning}
  on {Edge} in {Sensor} {Systems} ({SenSys}-{ML})}}. \bibinfo{publisher}{IEEE},
  \bibinfo{address}{Hong Kong, Hong Kong}, \bibinfo{pages}{9--14}.
\newblock
\showISBNx{979-8-3503-6336-4}
\href{https://doi.org/10.1109/SenSys-ML62579.2024.00007}{doi:\nolinkurl{10.1109/SenSys-ML62579.2024.00007}}


\bibitem[Pihlajam{\"a}ki et~al\mbox{.}(2025)]%
        {pihlajamaki_investigation_2025}
\bibfield{author}{\bibinfo{person}{Milla Pihlajam{\"a}ki},
  \bibinfo{person}{Gudrun Eisele}, \bibinfo{person}{Lisa Peeters},
  \bibinfo{person}{Olivia~J Kirtley}, \bibinfo{person}{Inez Myin-Germeys},
  {and} \bibinfo{person}{Ginette Lafit}.} \bibinfo{year}{2025}\natexlab{}.
\newblock \showarticletitle{An investigation of the temporal dynamics of
  careless responding across different populations in experience sampling
  data}.
\newblock \bibinfo{journal}{\emph{Assessment}} (\bibinfo{year}{2025}).
\newblock
\href{https://doi.org/10.1177/10731911251410340}{doi:\nolinkurl{10.1177/10731911251410340}}


\bibitem[Ponnada et~al\mbox{.}(2022)]%
        {ponnada_intensive_2022}
\bibfield{author}{\bibinfo{person}{Aditya Ponnada}, \bibinfo{person}{Shirlene
  Wang}, \bibinfo{person}{Daniel Chu}, \bibinfo{person}{Bridgette Do},
  \bibinfo{person}{Genevieve Dunton}, {and} \bibinfo{person}{Stephen Intille}.}
  \bibinfo{year}{2022}\natexlab{}.
\newblock \showarticletitle{Intensive {Longitudinal} {Data} {Collection}
  {Using} {Microinteraction} {Ecological} {Momentary} {Assessment}: {Pilot} and
  {Preliminary} {Results}}.
\newblock \bibinfo{journal}{\emph{JMIR Formative Research}}
  \bibinfo{volume}{6}, \bibinfo{number}{2} (\bibinfo{date}{Feb.}
  \bibinfo{year}{2022}), \bibinfo{pages}{e32772}.
\newblock
\showISSN{2561-326X}
\href{https://doi.org/10.2196/32772}{doi:\nolinkurl{10.2196/32772}}


\bibitem[Preston et~al\mbox{.}(2018)]%
        {preston_end--day_2018}
\bibfield{author}{\bibinfo{person}{Kenzie~L. Preston},
  \bibinfo{person}{Jennifer~R. Schroeder}, \bibinfo{person}{William~J.
  Kowalczyk}, \bibinfo{person}{Karran~A. Phillips},
  \bibinfo{person}{Michelle~L. Jobes}, \bibinfo{person}{Megan Dwyer},
  \bibinfo{person}{Massoud Vahabzadeh}, \bibinfo{person}{Jia-Ling Lin},
  \bibinfo{person}{Mustapha Mezghanni}, {and} \bibinfo{person}{David~H.
  Epstein}.} \bibinfo{year}{2018}\natexlab{}.
\newblock \showarticletitle{End-of-day reports of daily hassles and stress in
  men and women with opioid-use disorder: {Relationship} to momentary reports
  of opioid and cocaine use and stress}.
\newblock \bibinfo{journal}{\emph{Drug and Alcohol Dependence}}
  \bibinfo{volume}{193} (\bibinfo{date}{Dec.} \bibinfo{year}{2018}),
  \bibinfo{pages}{21--28}.
\newblock
\showISSN{03768716}
\href{https://doi.org/10.1016/j.drugalcdep.2018.08.023}{doi:\nolinkurl{10.1016/j.drugalcdep.2018.08.023}}


\bibitem[Pryss et~al\mbox{.}(2019)]%
        {pryss_exploring_2019}
\bibfield{author}{\bibinfo{person}{Rüdiger Pryss}, \bibinfo{person}{Dennis
  John}, \bibinfo{person}{Winfried Schlee}, \bibinfo{person}{Wolff Schlotz},
  \bibinfo{person}{Johannes Schobel}, \bibinfo{person}{Robin Kraft},
  \bibinfo{person}{Myra Spiliopoulou}, \bibinfo{person}{Berthold Langguth},
  \bibinfo{person}{Manfred Reichert}, \bibinfo{person}{Teresa O'Rourke},
  \bibinfo{person}{Henning Peters}, \bibinfo{person}{Christoph Pieh},
  \bibinfo{person}{Claas Lahmann}, {and} \bibinfo{person}{Thomas Probst}.}
  \bibinfo{year}{2019}\natexlab{}.
\newblock \showarticletitle{Exploring the {Time} {Trend} of {Stress} {Levels}
  {While} {Using} the {Crowdsensing} {Mobile} {Health} {Platform},
  {TrackYourStress}, and the {Influence} of {Perceived} {Stress} {Reactivity}:
  {Ecological} {Momentary} {Assessment} {Pilot} {Study}}.
\newblock \bibinfo{journal}{\emph{JMIR mHealth and uHealth}}
  \bibinfo{volume}{7}, \bibinfo{number}{10} (\bibinfo{date}{Oct.}
  \bibinfo{year}{2019}), \bibinfo{pages}{e13978}.
\newblock
\showISSN{2291-5222}
\href{https://doi.org/10.2196/13978}{doi:\nolinkurl{10.2196/13978}}


\bibitem[Rabbi et~al\mbox{.}(2019)]%
        {rabbi_revibe_2019}
\bibfield{author}{\bibinfo{person}{Mashfiqui Rabbi}, \bibinfo{person}{Katherine
  Li}, \bibinfo{person}{H.~Yanna Yan}, \bibinfo{person}{Kelly Hall},
  \bibinfo{person}{Predrag Klasnja}, {and} \bibinfo{person}{Susan Murphy}.}
  \bibinfo{year}{2019}\natexlab{}.
\newblock \showarticletitle{{ReVibe}: {A} {Context}-assisted {Evening} {Recall}
  {Approach} to {Improve} {Self}-report {Adherence}}.
\newblock \bibinfo{journal}{\emph{Proceedings of the ACM on Interactive,
  Mobile, Wearable and Ubiquitous Technologies}} \bibinfo{volume}{3},
  \bibinfo{number}{4} (\bibinfo{date}{Dec.} \bibinfo{year}{2019}),
  \bibinfo{pages}{1--27}.
\newblock
\showISSN{2474-9567}
\href{https://doi.org/10.1145/3369806}{doi:\nolinkurl{10.1145/3369806}}


\bibitem[Rahman et~al\mbox{.}(2014)]%
        {rahman_towards_2014}
\bibfield{author}{\bibinfo{person}{Tauhidur Rahman}, \bibinfo{person}{Mi
  Zhang}, \bibinfo{person}{Stephen Voida}, {and} \bibinfo{person}{Tanzeem
  Choudhury}.} \bibinfo{year}{2014}\natexlab{}.
\newblock \showarticletitle{Towards {Accurate} {Non}-{Intrusive} {Recollection}
  of {Stress} {Levels} {Using} {Mobile} {Sensing} and {Contextual} {Recall}}.
  In \bibinfo{booktitle}{\emph{Proceedings of the 8th {International}
  {Conference} on {Pervasive} {Computing} {Technologies} for {Healthcare}}}.
  \bibinfo{publisher}{ICST}, \bibinfo{address}{Oldenburg, Germany}.
\newblock
\showISBNx{978-1-63190-011-2}
\href{https://doi.org/10.4108/icst.pervasivehealth.2014.254957}{doi:\nolinkurl{10.4108/icst.pervasivehealth.2014.254957}}


\bibitem[Rehman et~al\mbox{.}(2014)]%
        {rehman_dbscan_2014}
\bibfield{author}{\bibinfo{person}{Saif~Ur Rehman}, \bibinfo{person}{Sohail
  Asghar}, \bibinfo{person}{Simon Fong}, {and} \bibinfo{person}{S. Sarasvady}.}
  \bibinfo{year}{2014}\natexlab{}.
\newblock \showarticletitle{{DBSCAN}: {Past}, present and future}. In
  \bibinfo{booktitle}{\emph{The {Fifth} {International} {Conference} on the
  {Applications} of {Digital} {Information} and {Web} {Technologies} ({ICADIWT}
  2014)}}. \bibinfo{publisher}{IEEE}, \bibinfo{address}{Bangalore, India},
  \bibinfo{pages}{232--238}.
\newblock
\showISBNx{978-1-4799-2259-8 978-1-4799-2258-1}
\href{https://doi.org/10.1109/ICADIWT.2014.6814687}{doi:\nolinkurl{10.1109/ICADIWT.2014.6814687}}


\bibitem[Ringwald et~al\mbox{.}(2024)]%
        {ringwald_characterizing_2024}
\bibfield{author}{\bibinfo{person}{Whitney~R. Ringwald},
  \bibinfo{person}{Sienna~R. Nielsen}, \bibinfo{person}{Janan Mostajabi},
  \bibinfo{person}{Colin~E. Vize}, \bibinfo{person}{Tessa Van Den~Berg},
  \bibinfo{person}{Stephen~B. Manuck}, \bibinfo{person}{Anna~L. Marsland},
  {and} \bibinfo{person}{Aidan~G.C. Wright}.} \bibinfo{year}{2024}\natexlab{}.
\newblock \showarticletitle{Characterizing stress processes by linking big five
  personality states, traits, and day-to-day stressors}.
\newblock \bibinfo{journal}{\emph{Journal of Research in Personality}}
  \bibinfo{volume}{110} (\bibinfo{date}{June} \bibinfo{year}{2024}),
  \bibinfo{pages}{104487}.
\newblock
\showISSN{00926566}
\href{https://doi.org/10.1016/j.jrp.2024.104487}{doi:\nolinkurl{10.1016/j.jrp.2024.104487}}


\bibitem[Saha(2026)]%
        {saha2026wearable}
\bibfield{author}{\bibinfo{person}{Mithun Saha}.}
  \bibinfo{year}{2026}\natexlab{}.
\newblock \emph{\bibinfo{title}{Wearable Physiological AI: Turning Real-World
  Noise into Robustness in the Age of General-Purpose Foundation Models}}.
\newblock \bibinfo{thesistype}{Ph.\,D. Dissertation}. \bibinfo{school}{The
  University of Memphis}.
\newblock


\bibitem[Sano and Picard(2013)]%
        {sano_stress_2013}
\bibfield{author}{\bibinfo{person}{Akane Sano} {and}
  \bibinfo{person}{Rosalind~W. Picard}.} \bibinfo{year}{2013}\natexlab{}.
\newblock \showarticletitle{Stress {Recognition} {Using} {Wearable} {Sensors}
  and {Mobile} {Phones}}. In \bibinfo{booktitle}{\emph{2013 {Humaine}
  {Association} {Conference} on {Affective} {Computing} and {Intelligent}
  {Interaction}}}. \bibinfo{publisher}{IEEE}, \bibinfo{address}{Geneva,
  Switzerland}, \bibinfo{pages}{671--676}.
\newblock
\showISBNx{978-0-7695-5048-0}
\href{https://doi.org/10.1109/ACII.2013.117}{doi:\nolinkurl{10.1109/ACII.2013.117}}


\bibitem[Sarker et~al\mbox{.}(2016)]%
        {sarker_finding_2016}
\bibfield{author}{\bibinfo{person}{Hillol Sarker}, \bibinfo{person}{Matthew
  Tyburski}, \bibinfo{person}{Md~Mahbubur Rahman}, \bibinfo{person}{Karen
  Hovsepian}, \bibinfo{person}{Moushumi Sharmin}, \bibinfo{person}{David~H.
  Epstein}, \bibinfo{person}{Kenzie~L. Preston}, \bibinfo{person}{C.~Debra
  Furr-Holden}, \bibinfo{person}{Adam Milam}, \bibinfo{person}{Inbal
  Nahum-Shani}, \bibinfo{person}{Mustafa al'Absi}, {and}
  \bibinfo{person}{Santosh Kumar}.} \bibinfo{year}{2016}\natexlab{}.
\newblock \showarticletitle{Finding {Significant} {Stress} {Episodes} in a
  {Discontinuous} {Time} {Series} of {Rapidly} {Varying} {Mobile} {Sensor}
  {Data}}. In \bibinfo{booktitle}{\emph{Proceedings of the 2016 {CHI}
  {Conference} on {Human} {Factors} in {Computing} {Systems}}}.
  \bibinfo{publisher}{ACM}, \bibinfo{address}{San Jose California USA},
  \bibinfo{pages}{4489--4501}.
\newblock
\showISBNx{978-1-4503-3362-7}
\href{https://doi.org/10.1145/2858036.2858218}{doi:\nolinkurl{10.1145/2858036.2858218}}


\bibitem[Schmidt et~al\mbox{.}(2018)]%
        {schmidt_introducing_2018}
\bibfield{author}{\bibinfo{person}{Philip Schmidt}, \bibinfo{person}{Attila
  Reiss}, \bibinfo{person}{Robert Duerichen}, \bibinfo{person}{Claus
  Marberger}, {and} \bibinfo{person}{Kristof Van~Laerhoven}.}
  \bibinfo{year}{2018}\natexlab{}.
\newblock \showarticletitle{Introducing {WESAD}, a {Multimodal} {Dataset} for
  {Wearable} {Stress} and {Affect} {Detection}}. In
  \bibinfo{booktitle}{\emph{Proceedings of the 20th {ACM} {International}
  {Conference} on {Multimodal} {Interaction}}}. \bibinfo{publisher}{ACM},
  \bibinfo{address}{Boulder CO USA}, \bibinfo{pages}{400--408}.
\newblock
\showISBNx{978-1-4503-5692-3}
\href{https://doi.org/10.1145/3242969.3242985}{doi:\nolinkurl{10.1145/3242969.3242985}}


\bibitem[Schwarz(1999)]%
        {schwarz1999self}
\bibfield{author}{\bibinfo{person}{Norbert Schwarz}.}
  \bibinfo{year}{1999}\natexlab{}.
\newblock \showarticletitle{Self-reports: How the questions shape the answers}.
\newblock \bibinfo{journal}{\emph{American Psychologist}} \bibinfo{volume}{54},
  \bibinfo{number}{2} (\bibinfo{year}{1999}), \bibinfo{pages}{93--105}.
\newblock
\href{https://doi.org/10.1037/0003-066X.54.2.93}{doi:\nolinkurl{10.1037/0003-066X.54.2.93}}


\bibitem[Seabold and Perktold(2010)]%
        {seabold_statsmodels_2010}
\bibfield{author}{\bibinfo{person}{Skipper Seabold} {and}
  \bibinfo{person}{Josef Perktold}.} \bibinfo{year}{2010}\natexlab{}.
\newblock \showarticletitle{Statsmodels: Econometric and Statistical Modeling
  with Python}. In \bibinfo{booktitle}{\emph{Proceedings of the 9th Python in
  Science Conference}}. \bibinfo{address}{Austin, Texas},
  \bibinfo{pages}{92--96}.
\newblock
\href{https://doi.org/10.25080/Majora-92bf1922-011}{doi:\nolinkurl{10.25080/Majora-92bf1922-011}}


\bibitem[Setz et~al\mbox{.}(2010)]%
        {setz_discriminating_2010}
\bibfield{author}{\bibinfo{person}{C. Setz}, \bibinfo{person}{B. Arnrich},
  \bibinfo{person}{J. Schumm}, \bibinfo{person}{R. La~Marca},
  \bibinfo{person}{G. Troster}, {and} \bibinfo{person}{U. Ehlert}.}
  \bibinfo{year}{2010}\natexlab{}.
\newblock \showarticletitle{Discriminating {Stress} {From} {Cognitive} {Load}
  {Using} a {Wearable} {EDA} {Device}}.
\newblock \bibinfo{journal}{\emph{IEEE Transactions on Information Technology
  in Biomedicine}} \bibinfo{volume}{14}, \bibinfo{number}{2}
  (\bibinfo{date}{March} \bibinfo{year}{2010}), \bibinfo{pages}{410--417}.
\newblock
\showISSN{1089-7771}
\href{https://doi.org/10.1109/TITB.2009.2036164}{doi:\nolinkurl{10.1109/TITB.2009.2036164}}


\bibitem[Shiffman et~al\mbox{.}(2008)]%
        {shiffman_ecological_2008}
\bibfield{author}{\bibinfo{person}{Saul Shiffman}, \bibinfo{person}{Arthur~A.
  Stone}, {and} \bibinfo{person}{Michael~R. Hufford}.}
  \bibinfo{year}{2008}\natexlab{}.
\newblock \showarticletitle{Ecological {Momentary} {Assessment}}.
\newblock \bibinfo{journal}{\emph{Annual Review of Clinical Psychology}}
  \bibinfo{volume}{4}, \bibinfo{number}{1} (\bibinfo{date}{April}
  \bibinfo{year}{2008}), \bibinfo{pages}{1--32}.
\newblock
\showISSN{1548-5943, 1548-5951}
\href{https://doi.org/10.1146/annurev.clinpsy.3.022806.091415}{doi:\nolinkurl{10.1146/annurev.clinpsy.3.022806.091415}}


\bibitem[Siegel et~al\mbox{.}(2018)]%
        {siegel_emotion_2018}
\bibfield{author}{\bibinfo{person}{Erika~H. Siegel}, \bibinfo{person}{Molly~K.
  Sands}, \bibinfo{person}{Wim Van Den~Noortgate}, \bibinfo{person}{Paul
  Condon}, \bibinfo{person}{Yale Chang}, \bibinfo{person}{Jennifer Dy},
  \bibinfo{person}{Karen~S. Quigley}, {and} \bibinfo{person}{Lisa~Feldman
  Barrett}.} \bibinfo{year}{2018}\natexlab{}.
\newblock \showarticletitle{Emotion fingerprints or emotion populations? {A}
  meta-analytic investigation of autonomic features of emotion categories.}
\newblock \bibinfo{journal}{\emph{Psychological Bulletin}}
  \bibinfo{volume}{144}, \bibinfo{number}{4} (\bibinfo{date}{April}
  \bibinfo{year}{2018}), \bibinfo{pages}{343--393}.
\newblock
\showISSN{1939-1455, 0033-2909}
\href{https://doi.org/10.1037/bul0000128}{doi:\nolinkurl{10.1037/bul0000128}}


\bibitem[{Task Force of the European Society of Cardiology and the North
  American Society of Pacing and Electrophysiology}(1996)]%
        {electrophysiology1996heart}
\bibfield{author}{\bibinfo{person}{{Task Force of the European Society of
  Cardiology and the North American Society of Pacing and Electrophysiology}}.}
  \bibinfo{year}{1996}\natexlab{}.
\newblock \showarticletitle{Heart rate variability: standards of measurement,
  physiological interpretation, and clinical use}.
\newblock \bibinfo{journal}{\emph{Circulation}} \bibinfo{volume}{93},
  \bibinfo{number}{5} (\bibinfo{year}{1996}), \bibinfo{pages}{1043--1065}.
\newblock
\href{https://doi.org/10.1161/01.CIR.93.5.1043}{doi:\nolinkurl{10.1161/01.CIR.93.5.1043}}


\bibitem[Tate et~al\mbox{.}(2024)]%
        {tate_momentary_2024}
\bibfield{author}{\bibinfo{person}{Allan~D Tate}, \bibinfo{person}{Angela~R
  Fertig}, \bibinfo{person}{Junia~N De~Brito}, \bibinfo{person}{Émilie~M
  Ellis}, \bibinfo{person}{Christopher~Patrick Carr}, \bibinfo{person}{Amanda
  Trofholz}, {and} \bibinfo{person}{Jerica~M Berge}.}
  \bibinfo{year}{2024}\natexlab{}.
\newblock \showarticletitle{Momentary {Factors} and {Study} {Characteristics}
  {Associated} {With} {Participant} {Burden} and {Protocol} {Adherence}:
  {Ecological} {Momentary} {Assessment}}.
\newblock \bibinfo{journal}{\emph{JMIR Formative Research}}
  \bibinfo{volume}{8} (\bibinfo{date}{April} \bibinfo{year}{2024}),
  \bibinfo{pages}{e49512}.
\newblock
\showISSN{2561-326X}
\href{https://doi.org/10.2196/49512}{doi:\nolinkurl{10.2196/49512}}


\bibitem[Toledo et~al\mbox{.}(2024)]%
        {toledo_exploring_2024}
\bibfield{author}{\bibinfo{person}{Meynard John~L. Toledo},
  \bibinfo{person}{Matthew~J. Zawadzki}, \bibinfo{person}{Stacey~B. Scott},
  \bibinfo{person}{Jillian~A. Johnson}, \bibinfo{person}{David
  Marcusson‐Clavertz}, \bibinfo{person}{Jinhyuk Kim},
  \bibinfo{person}{Stephanie Lanza}, \bibinfo{person}{David~M. Almeida},
  \bibinfo{person}{Martin~J. Sliwinski}, {and} \bibinfo{person}{Joshua~M.
  Smyth}.} \bibinfo{year}{2024}\natexlab{}.
\newblock \showarticletitle{Exploring the {Utility} of a {Real}‐{Time}
  {Approach} to {Characterising} {Within}‐{Person} {Fluctuations} in
  {Everyday} {Stress} {Responses}}.
\newblock \bibinfo{journal}{\emph{Stress and Health}} \bibinfo{volume}{40},
  \bibinfo{number}{6} (\bibinfo{date}{Dec.} \bibinfo{year}{2024}),
  \bibinfo{pages}{e3501}.
\newblock
\showISSN{1532-3005, 1532-2998}
\href{https://doi.org/10.1002/smi.3501}{doi:\nolinkurl{10.1002/smi.3501}}


\bibitem[Wang et~al\mbox{.}(2021)]%
        {wang_antecedents_2021}
\bibfield{author}{\bibinfo{person}{Yi‐Ren Wang},
  \bibinfo{person}{Kristen~Jennings Black}, {and} \bibinfo{person}{Alexandra
  Martin}.} \bibinfo{year}{2021}\natexlab{}.
\newblock \showarticletitle{Antecedents and outcomes of daily anticipated
  stress and stress forecasting errors}.
\newblock \bibinfo{journal}{\emph{Stress and Health}} \bibinfo{volume}{37},
  \bibinfo{number}{5} (\bibinfo{date}{Dec.} \bibinfo{year}{2021}),
  \bibinfo{pages}{898--913}.
\newblock
\showISSN{1532-3005, 1532-2998}
\href{https://doi.org/10.1002/smi.3044}{doi:\nolinkurl{10.1002/smi.3044}}


\bibitem[Weber et~al\mbox{.}(2022)]%
        {weber_physiological_2022}
\bibfield{author}{\bibinfo{person}{Jeannette Weber}, \bibinfo{person}{Peter
  Angerer}, {and} \bibinfo{person}{Jennifer Apolinário-Hagen}.}
  \bibinfo{year}{2022}\natexlab{}.
\newblock \showarticletitle{Physiological reactions to acute stressors and
  subjective stress during daily life: {A} systematic review on ecological
  momentary assessment ({EMA}) studies}.
\newblock \bibinfo{journal}{\emph{PLOS ONE}} \bibinfo{volume}{17},
  \bibinfo{number}{7} (\bibinfo{date}{July} \bibinfo{year}{2022}),
  \bibinfo{pages}{e0271996}.
\newblock
\showISSN{1932-6203}
\href{https://doi.org/10.1371/journal.pone.0271996}{doi:\nolinkurl{10.1371/journal.pone.0271996}}


\bibitem[Wei et~al\mbox{.}(2024)]%
        {wei_leveraging_2024}
\bibfield{author}{\bibinfo{person}{Jing Wei}, \bibinfo{person}{Sungdong Kim},
  \bibinfo{person}{Hyunhoon Jung}, {and} \bibinfo{person}{Young-Ho Kim}.}
  \bibinfo{year}{2024}\natexlab{}.
\newblock \showarticletitle{Leveraging {Large} {Language} {Models} to {Power}
  {Chatbots} for {Collecting} {User} {Self}-{Reported} {Data}}.
\newblock \bibinfo{journal}{\emph{Proceedings of the ACM on Human-Computer
  Interaction}} \bibinfo{volume}{8}, \bibinfo{number}{CSCW1}
  (\bibinfo{date}{April} \bibinfo{year}{2024}), \bibinfo{pages}{1--35}.
\newblock
\showISSN{2573-0142}
\href{https://doi.org/10.1145/3637364}{doi:\nolinkurl{10.1145/3637364}}


\bibitem[Wilcoxon(1945)]%
        {wilcoxon_individual_1945}
\bibfield{author}{\bibinfo{person}{Frank Wilcoxon}.}
  \bibinfo{year}{1945}\natexlab{}.
\newblock \showarticletitle{Individual Comparisons by Ranking Methods}.
\newblock \bibinfo{journal}{\emph{Biometrics Bulletin}} \bibinfo{volume}{1},
  \bibinfo{number}{6} (\bibinfo{year}{1945}), \bibinfo{pages}{80--83}.
\newblock
\showISSN{00994987}
\urldef\tempurl%
\url{http://www.jstor.org/stable/3001968}
\showURL{%
\tempurl}


\bibitem[Wright and Kirby(2003)]%
        {wright_cardiovascular_2003}
\bibfield{author}{\bibinfo{person}{Rex~A. Wright} {and}
  \bibinfo{person}{Leslie~D. Kirby}.} \bibinfo{year}{2003}\natexlab{}.
\newblock \showarticletitle{Cardiovascular {Correlates} of {Challenge} and
  {Threat} {Appraisals}: {A} {Critical} {Examination} of the {Biopsychosocial}
  {Analysis}}.
\newblock \bibinfo{journal}{\emph{Personality and Social Psychology Review}}
  \bibinfo{volume}{7}, \bibinfo{number}{3} (\bibinfo{date}{Aug.}
  \bibinfo{year}{2003}), \bibinfo{pages}{216--233}.
\newblock
\showISSN{1088-8683, 1532-7957}
\href{https://doi.org/10.1207/S15327957PSPR0703_02}{doi:\nolinkurl{10.1207/S15327957PSPR0703_02}}


\bibitem[Wu et~al\mbox{.}(2024)]%
        {wu_mindshift_2024}
\bibfield{author}{\bibinfo{person}{Ruolan Wu}, \bibinfo{person}{Chun Yu},
  \bibinfo{person}{Xiaole Pan}, \bibinfo{person}{Yujia Liu},
  \bibinfo{person}{Ningning Zhang}, \bibinfo{person}{Yue Fu},
  \bibinfo{person}{Yuhan Wang}, \bibinfo{person}{Zhi Zheng},
  \bibinfo{person}{Li Chen}, \bibinfo{person}{Qiaolei Jiang},
  \bibinfo{person}{Xuhai Xu}, {and} \bibinfo{person}{Yuanchun Shi}.}
  \bibinfo{year}{2024}\natexlab{}.
\newblock \showarticletitle{MindShift: Leveraging Large Language Models for
  Mental-States-Based Problematic Smartphone Use Intervention}. In
  \bibinfo{booktitle}{\emph{Proceedings of the 2024 CHI Conference on Human
  Factors in Computing Systems}} (Honolulu, HI, USA)
  \emph{(\bibinfo{series}{CHI '24})}. \bibinfo{publisher}{Association for
  Computing Machinery}, \bibinfo{address}{New York, NY, USA}, Article
  \bibinfo{articleno}{248}, \bibinfo{numpages}{24}~pages.
\newblock
\showISBNx{9798400703300}
\href{https://doi.org/10.1145/3613904.3642790}{doi:\nolinkurl{10.1145/3613904.3642790}}


\bibitem[Wuttke et~al\mbox{.}(2025)]%
        {wuttke_ai_nodate}
\bibfield{author}{\bibinfo{person}{Alexander Wuttke}, \bibinfo{person}{Matthias
  A{\ss}enmacher}, \bibinfo{person}{Christopher Klamm}, \bibinfo{person}{Max~M.
  Lang}, \bibinfo{person}{Quirin W{\"u}rschinger}, {and}
  \bibinfo{person}{Frauke Kreuter}.} \bibinfo{year}{2025}\natexlab{}.
\newblock \showarticletitle{{AI} Conversational Interviewing: Transforming
  Surveys with {LLM}s as Adaptive Interviewers}. In
  \bibinfo{booktitle}{\emph{Proceedings of the 9th Joint {SIGHUM} Workshop on
  Computational Linguistics for Cultural Heritage, Social Sciences, Humanities
  and Literature ({L}a{T}e{CH}-{CL}f{L} 2025)}}.
  \bibinfo{publisher}{Association for Computational Linguistics},
  \bibinfo{address}{Albuquerque, New Mexico}, \bibinfo{pages}{179--204}.
\newblock
\showISBNx{979-8-89176-241-1}
\href{https://doi.org/10.18653/v1/2025.latechclfl-1.17}{doi:\nolinkurl{10.18653/v1/2025.latechclfl-1.17}}


\bibitem[Xiao et~al\mbox{.}(2020)]%
        {xiao_tell_2020}
\bibfield{author}{\bibinfo{person}{Ziang Xiao}, \bibinfo{person}{Michelle~X.
  Zhou}, \bibinfo{person}{Q.~Vera Liao}, \bibinfo{person}{Gloria Mark},
  \bibinfo{person}{Changyan Chi}, \bibinfo{person}{Wenxi Chen}, {and}
  \bibinfo{person}{Huahai Yang}.} \bibinfo{year}{2020}\natexlab{}.
\newblock \showarticletitle{Tell {Me} {About} {Yourself}: {Using} an
  {AI}-{Powered} {Chatbot} to {Conduct} {Conversational} {Surveys} with
  {Open}-ended {Questions}}.
\newblock \bibinfo{journal}{\emph{ACM Transactions on Computer-Human
  Interaction}} \bibinfo{volume}{27}, \bibinfo{number}{3} (\bibinfo{date}{June}
  \bibinfo{year}{2020}), \bibinfo{pages}{1--37}.
\newblock
\showISSN{1073-0516, 1557-7325}
\href{https://doi.org/10.1145/3381804}{doi:\nolinkurl{10.1145/3381804}}


\bibitem[Xu et~al\mbox{.}(2021)]%
        {xu_understanding_2021}
\bibfield{author}{\bibinfo{person}{Xuhai Xu}, \bibinfo{person}{Jennifer
  Mankoff}, {and} \bibinfo{person}{Anind~K. Dey}.}
  \bibinfo{year}{2021}\natexlab{}.
\newblock \showarticletitle{Understanding practices and needs of researchers in
  human state modeling by passive mobile sensing}.
\newblock \bibinfo{journal}{\emph{CCF Transactions on Pervasive Computing and
  Interaction}} \bibinfo{volume}{3}, \bibinfo{number}{4} (\bibinfo{date}{Dec.}
  \bibinfo{year}{2021}), \bibinfo{pages}{344--366}.
\newblock
\showISSN{2524-521X, 2524-5228}
\href{https://doi.org/10.1007/s42486-021-00072-4}{doi:\nolinkurl{10.1007/s42486-021-00072-4}}


\bibitem[Yang et~al\mbox{.}(2024)]%
        {yang_drhouse_2024}
\bibfield{author}{\bibinfo{person}{Bufang Yang}, \bibinfo{person}{Siyang
  Jiang}, \bibinfo{person}{Lilin Xu}, \bibinfo{person}{Kaiwei Liu},
  \bibinfo{person}{Hai Li}, \bibinfo{person}{Guoliang Xing},
  \bibinfo{person}{Hongkai Chen}, \bibinfo{person}{Xiaofan Jiang}, {and}
  \bibinfo{person}{Zhenyu Yan}.} \bibinfo{year}{2024}\natexlab{}.
\newblock \showarticletitle{{DrHouse}: {An} {LLM}-empowered {Diagnostic}
  {Reasoning} {System} through {Harnessing} {Outcomes} from {Sensor} {Data} and
  {Expert} {Knowledge}}.
\newblock \bibinfo{journal}{\emph{Proceedings of the ACM on Interactive,
  Mobile, Wearable and Ubiquitous Technologies}} \bibinfo{volume}{8},
  \bibinfo{number}{4} (\bibinfo{date}{Nov.} \bibinfo{year}{2024}),
  \bibinfo{pages}{1--29}.
\newblock
\showISSN{2474-9567}
\href{https://doi.org/10.1145/3699765}{doi:\nolinkurl{10.1145/3699765}}


\bibitem[Yang et~al\mbox{.}(2019)]%
        {yang_methodological_2019}
\bibfield{author}{\bibinfo{person}{Yong~Sook Yang}, \bibinfo{person}{Gi~Wook
  Ryu}, {and} \bibinfo{person}{Mona Choi}.} \bibinfo{year}{2019}\natexlab{}.
\newblock \showarticletitle{Methodological {Strategies} for {Ecological}
  {Momentary} {Assessment} to {Evaluate} {Mood} and {Stress} in {Adult}
  {Patients} {Using} {Mobile} {Phones}: {Systematic} {Review}}.
\newblock \bibinfo{journal}{\emph{JMIR mHealth and uHealth}}
  \bibinfo{volume}{7}, \bibinfo{number}{4} (\bibinfo{date}{April}
  \bibinfo{year}{2019}), \bibinfo{pages}{e11215}.
\newblock
\showISSN{2291-5222}
\href{https://doi.org/10.2196/11215}{doi:\nolinkurl{10.2196/11215}}


\bibitem[Yao et~al\mbox{.}(2024)]%
        {yao_where_2024}
\bibfield{author}{\bibinfo{person}{Xing Yao}, \bibinfo{person}{Erik~J. Nelson},
  \bibinfo{person}{Kostas Stavrianakis}, \bibinfo{person}{Ting‐Yen~(Tim)
  Huang}, \bibinfo{person}{Casey Moran}, \bibinfo{person}{Patrick~C. Shih},
  {and} \bibinfo{person}{Evan~J. Jordan}.} \bibinfo{year}{2024}\natexlab{}.
\newblock \showarticletitle{Where does stress happen? {Ecological} momentary
  assessment of daily stressors using a mobile phone app}.
\newblock \bibinfo{journal}{\emph{Mental Health Science}} \bibinfo{volume}{2},
  \bibinfo{number}{2} (\bibinfo{date}{June} \bibinfo{year}{2024}),
  \bibinfo{pages}{e54}.
\newblock
\showISSN{2642-3588, 2642-3588}
\href{https://doi.org/10.1002/mhs2.54}{doi:\nolinkurl{10.1002/mhs2.54}}


\bibitem[Yun et~al\mbox{.}(2024)]%
        {yun_keeping_2024}
\bibfield{author}{\bibinfo{person}{Hye~Sun Yun}, \bibinfo{person}{Mehdi
  Arjmand}, \bibinfo{person}{Phillip Sherlock}, \bibinfo{person}{Michael~K
  Paasche-Orlow}, \bibinfo{person}{James~W Griffith}, {and}
  \bibinfo{person}{Timothy Bickmore}.} \bibinfo{year}{2024}\natexlab{}.
\newblock \showarticletitle{Keeping {Users} {Engaged} {During} {Repeated}
  {Interviews} by a {Virtual} {Agent}: {Using} {Large} {Language} {Models} to
  {Reliably} {Diversify} {Questions}}. In \bibinfo{booktitle}{\emph{Proceedings
  of the {ACM} {International} {Conference} on {Intelligent} {Virtual}
  {Agents}}}. \bibinfo{publisher}{ACM}, \bibinfo{address}{GLASGOW United
  Kingdom}, \bibinfo{pages}{1--10}.
\newblock
\showISBNx{979-8-4007-0625-7}
\href{https://doi.org/10.1145/3652988.3673929}{doi:\nolinkurl{10.1145/3652988.3673929}}


\bibitem[Zamfirescu-Pereira et~al\mbox{.}(2023)]%
        {zamfirescu-pereira_why_2023}
\bibfield{author}{\bibinfo{person}{J.D. Zamfirescu-Pereira},
  \bibinfo{person}{Richmond~Y. Wong}, \bibinfo{person}{Bjoern Hartmann}, {and}
  \bibinfo{person}{Qian Yang}.} \bibinfo{year}{2023}\natexlab{}.
\newblock \showarticletitle{Why {Johnny} {Can}’t {Prompt}: {How} {Non}-{AI}
  {Experts} {Try} (and {Fail}) to {Design} {LLM} {Prompts}}. In
  \bibinfo{booktitle}{\emph{Proceedings of the 2023 {CHI} {Conference} on
  {Human} {Factors} in {Computing} {Systems}}}. \bibinfo{publisher}{ACM},
  \bibinfo{address}{Hamburg Germany}, \bibinfo{pages}{1--21}.
\newblock
\showISBNx{978-1-4503-9421-5}
\href{https://doi.org/10.1145/3544548.3581388}{doi:\nolinkurl{10.1145/3544548.3581388}}


\end{thebibliography}

\end{document}